\pdfoutput=1
\documentclass[letterpaper,11pt]{article}
\usepackage{graphicx}
\usepackage[margin=1in]{geometry}
\usepackage{microtype}
\usepackage{authblk}
\usepackage{amsmath,amssymb,amsthm}
\usepackage{etoolbox}
\usepackage[final,colorlinks=true, allcolors=blue]{hyperref}
\usepackage[capitalize]{cleveref}
\usepackage[ruled]{algorithm2e}
\usepackage{mathtools}
\usepackage{mathrsfs}
\usepackage{bm,xcolor}
\usepackage[inline]{enumitem}
\usepackage{xspace}
\usepackage{thmtools}
\usepackage{thm-restate}

\makeatletter
\renewcommand\thmt@autorefsetup{\@xa\def\csname\thmt@envname autorefname\@xa\endcsname\@xa{\thmt@thmname}}
\makeatother

\newtheorem{theorem}{Theorem}[section]
\newtheorem{lemma}[theorem]{Lemma}
\newtheorem{claim}[theorem]{Claim}
\crefname{claim}{claim}{claims}
\newtheorem{corollary}[theorem]{Corollary}
\newtheorem{proposition}[theorem]{Proposition}

\newtheorem{fact}[theorem]{Fact}
\newtheorem{definition}[theorem]{Definition}
\newtheorem{problem}[theorem]{Problem}
\newtheorem*{definition*}{Definition}

\newtheorem{observation}[theorem]{Observation}
\theoremstyle{definition}
\newtheorem{example}[theorem]{Example}
\theoremstyle{remark}

\newtheorem*{note*}{Note}
\newtheorem{remark}[theorem]{Remark}
\newtheorem*{remark*}{Remark}

\crefname{fact}{Fact}{Facts}
\crefname{problem}{Problem}{Problems}
\crefname{exercise}{Exercise}{Exercises}
\Crefname{exercise}{Exercise}{Exercises}
\crefname{conjecture}{Conjecture}{Conjectures}
\Crefname{conjecture}{Conjecture}{Conjectures}
\crefname{observation}{Observation}{Observations}
\Crefname{observation}{Observation}{Observations}

\newtheorem*{claim*}{Claim}
\crefname{claim}{Claim}{Claims}
\newenvironment{claimproof}
  {\begingroup
   \begin{proof}[Proof of Claim]}
  {\end{proof}
   \endgroup}

\setlist[itemize]{itemsep=.5pt, parsep=.5pt, topsep=3pt}
\setlist[enumerate]{itemsep=.5pt, parsep=.5pt, topsep=3pt}

\AddToHook{env/theorem/begin}{\crefalias{section}{theorem}}
\AddToHook{env/corollary/begin}{\crefalias{theorem}{corollary}}
\AddToHook{env/lemma/begin}{\crefalias{theorem}{lemma}}
\AddToHook{env/fact/begin}{\crefalias{theorem}{fact}}
\AddToHook{env/observation/begin}{\crefalias{theorem}{observation}}
\AddToHook{env/proposition/begin}{\crefalias{theorem}{proposition}}
\AddToHook{env/definition/begin}{\crefalias{theorem}{definition}}
\AddToHook{env/claim/begin}{\crefalias{theorem}{claim}}
\AddToHook{env/exercise/begin}{\crefalias{theorem}{exercise}}
\AddToHook{env/problem/begin}{\crefalias{theorem}{problem}}
\AddToHook{env/conjecture/begin}{\crefalias{theorem}{conjecture}}
\AddToHook{env/remark/begin}{\crefalias{theorem}{remark}}
\AddToHook{env/example/begin}{\crefalias{theorem}{example}}
\AddToHook{env/note/begin}{\crefalias{theorem}{note}}

\makeatletter
\let\paper@cref@resetby\cref@resetby
\renewcommand*\cref@resetby[2]{%
  \@ifundefined{alias@ctr@#1}{%
    \paper@cref@resetby{#1}{#2}%
  }{%
    \edef\paper@cref@next{%
      \noexpand\cref@resetby{\csname alias@ctr@#1\endcsname}}%
    \paper@cref@next{#2}%
  }%
}
\makeatother

\makeatletter
\@ifundefined{if@skiphyperref}
  {\PackageError{paper}{Hyperref target suppression is unavailable}{}}
  {}
\newcommand{\paper@refstepcounterwithouttarget}[2]{%
  \let\paper@saved@skiphyperref\if@skiphyperref
  \@skiphyperreftrue
  #2%
  \let\if@skiphyperref\paper@saved@skiphyperref
  \hyper@makecurrent{#1}%
}
\newcommand{\thm@deferanchor}[2]{%
  \paper@refstepcounterwithouttarget{#1}{#2}%
  \edef\thm@anchor{%
    \noexpand\Hy@raisedlink{%
      \noexpand\hyper@anchorstart{\@currentHref}\noexpand\hyper@anchorend}}%
}
\let\thm@anchor\@empty
\patchcmd{\cref@thmnoarg}
  {\refstepcounter{#2}}
  {\thm@deferanchor{#2}{\refstepcounter{#2}}}
  {}{\PackageError{paper}{Cannot patch theorem destinations}{}}
\patchcmd{\cref@thmoptarg}
  {\refstepcounter[#1]{#3}}
  {\thm@deferanchor{#3}{\refstepcounter[#1]{#3}}}
  {}{\PackageError{paper}{Cannot patch shared-counter theorem destinations}{}}
\let\thm@original@deferredhead\deferred@thm@head
\def\deferred@thm@head#1{%
  \thm@original@deferredhead{\thm@anchor#1}%
  \let\thm@anchor\@empty
}
\makeatother

\def\dd{\mathinner{.\,.}}
\newcommand{\fragmentco}[2]{[#1\dd #2)}
\newcommand{\fragmentoc}[2]{(#1\dd #2]}
\newcommand{\fragmentoo}[2]{(#1\dd #2)}
\newcommand{\fragmentcc}[2]{[#1\dd #2]}
\newcommand{\position}[1]{[#1]}
\newcommand{\row}[3]{#1_{#2},\ldots,#1_{#3}}
\newcommand{\set}[1]{\{#1\}}
\newcommand{\setof}[2]{\set{#1\colon\,#2}}
\newcommand{\cO}{\mathcal{O}}
\newcommand{\Oh}{\cO}
\newcommand{\Ohtilde}{\widetilde{\Oh}}
\newcommand{\nm}{\mathsf{id}}
\newcommand{\rk}{\mathsf{rk}_S}
\newcommand{\rsk}{\mathsf{rk}_{S_k}}
\newcommand{\hnm}{\widehat{\nm}}

\renewcommand{\emptyset}{\varnothing}
\newcommand{\per}{\mathrm{per}}
\newcommand{\occ}{\mathsf{occ}}
\newcommand{\R}{\mathsf{R}}
\newcommand{\Q}{\mathsf{Q}}
\renewcommand{\S}{\mathsf{S}}
\newcommand{\B}{\mathsf{B}}
\renewcommand{\P}{\mathsf{P}}
\newcommand{\Mem}{\mathsf{M}}
\newcommand{\Tot}{\mathsf{N}}
\newcommand{\id}{\mathsf{id}}
\newcommand{\Exp}{\mathbb{E}}
\newcommand{\floor}[1]{\lfloor{#1}\rfloor}
\newcommand{\ceil}[1]{\lceil{#1}\rceil}

\newcommand{\len}{\mathsf{len}}

\newcommand{\Zp}{\mathbb{Z}_{>0}}
\newcommand{\Zz}{\mathbb{Z}_{\ge 0}}
\newcommand{\suc}[2]{\mathsf{succ}_{#1}(#2)}
\newcommand{\Dl}[3]{\Delta_{#1}^{#2}(#3)}
\newcommand{\erun}[3]{e_{#1}^{#2}(#3)}
\newcommand{\qper}[2]{q^{#1}(#2)}
\newcommand{\plen}[3]{d_{#1}^{#2}(#3)}
\newcommand{\desc}[3]{C_{#1}^{#2}(#3)}
\newcommand{\Trec}[1]{T^{\mathrm{rec}}_{#1}}
\newcommand{\leoh}{=}
\newcommand{\AuSS}{\textsc{AugmentedStringSorting}\xspace}
\newcommand{\LOS}{\textsc{LargeObjectSorting}\xspace}

\title{Stringology in MPC: Suffix Array and Applications in $\mathcal{O}(1)$ Rounds}

\newcommand{\affiliationcontact}[3]{%
  \affil[#1]{#2}%
  \affil[ ]{\footnotesize\href{mailto:#3}{\texttt{#3}}}%
}
\author[1]{Panagiotis Charalampopoulos}
\author[2]{Egor Gorbachev}
\author[3]{Tomasz Kociumaka}
\author[4]{Solon P.\ Pissis}
\affiliationcontact{1}{King's College London, London, UK}{pcharalampo@gmail.com}
\affiliationcontact{2}{ETH Zürich, Zürich, Switzerland}{peltorator@pm.me}
\affiliationcontact{3}
  {Max Planck Institute for Informatics, Saarland Informatics Campus, Saarbrücken, Germany}
  {tomasz.kociumaka@mpi-inf.mpg.de}
\affiliationcontact{4}{The Cyprus Institute, Nicosia, Cyprus}{s.pissis@cyi.ac.cy}
\date{\vspace{-1cm}}

\hypersetup{
  pdftitle={Stringology in MPC: Suffix Array and Applications in O(1) Rounds},
  pdfauthor={Panagiotis Charalampopoulos, Egor Gorbachev, Tomasz Kociumaka, Solon P. Pissis}
}

\begin{document}
\pagenumbering{roman}

\maketitle
\begingroup
\renewcommand{\thefootnote}{}%
\footnotetext{A conference version of this paper was accepted to SODA 2027.}%
\endgroup

\begin{abstract} The \emph{suffix tree} [Weiner; SWAT 1973] and its more space-efficient counterpart, the \emph{suffix array} [Manber and Myers; SIAM J. Comput., 1993], are the two most fundamental data structures for string processing.
Constructible in the time needed to sort the text's characters, these data structures are central to a plethora of fundamental string-processing problems, such as pattern matching, rendering many tasks simple or even trivial.
Unfortunately, the complexity of constructing them in the \emph{massively parallel computation} (MPC) model [Karloff, Suri, Vassilvitskii; SODA 2010], which has become the standard theoretical model for studying massively parallel algorithms, remains open.
Gilbert, Hajiaghayi, Saleh, and Seddighin [SPAA 2023] construct the suffix array of a length-$n$ string in $\Oh(1)$ MPC rounds using $\Ohtilde(n^{1+\epsilon})$ total space and $\Ohtilde(n^{1-\epsilon})$ local memory, for every constant $\epsilon\in(0,1)$. For $\epsilon\in(0,0.5]$, Golan and Kraus [CPM 2025] give a deterministic construction in $\Oh(\log\log n)$ rounds using $\Oh(n)$ total space and $\Oh(n^{1-\epsilon})$ local memory.
These bounds fall short of the typically desired bounds of $\cO(1)$ rounds and $\Ohtilde(n)$ total space.
Furthermore, the $\Oh(n)$-space algorithm is not fully scalable as it strongly relies on the \(\epsilon\leq 0.5\) assumption, which limits its applicability.

In this paper, we essentially settle the complexity of constructing the suffix array and the suffix tree in the MPC model.
Specifically, we present a round-space trade-off whose two extremes give \emph{fully scalable deterministic} MPC algorithms that, respectively, achieve:
\begin{itemize}
\item $\cO(1)$ rounds and $\cO(n \log^{*} n)$ total space, where $\log^*$ is the iterated logarithm function;
\item $\cO(\alpha(n))$ rounds and $\cO(n)$ total space, where $\alpha$ is the inverse Ackermann function.
\end{itemize}
We obtain our results by devising an optimal MPC algorithm for constructing the string synchronizing sets of Kempa and Kociumaka [STOC 2019] and building several such sets in parallel to design a recursion of small depth and low communication per recursive step.
Similarly to the case for the word RAM model more than fifty years ago, our main result enables us to essentially close numerous string-processing problems in the MPC model, generally improving the state of the art (in some cases in terms of all of efficiency, scalability, and determinism).
In particular, in one of the extremes of our trade-off, we obtain new MPC algorithms requiring $\cO(1)$ rounds and $\cO(n \log^{*} n)$ total space (and, in some cases, $\Oh(n)$ total space) for many of the most well-studied problems in string algorithms: pattern matching, dictionary matching, string compression (construction of the Burrows--Wheeler transform and the Lempel--Ziv (LZ77) factorization), longest common substring, and computing maximal palindromes. All these algorithms are fully scalable except the one for LZ77, which requires $\epsilon<0.5$.
\end{abstract}

\clearpage

\thispagestyle{empty}
\tableofcontents
\clearpage

\pagenumbering{arabic}
\setcounter{page}{1}

\section{Introduction}\label{sec:intro}
The suffix tree~\cite{DBLP:conf/focs/Weiner73} and its more space-efficient counterpart, the suffix array~\cite{DBLP:journals/siamcomp/ManberM93}, are the two most fundamental data structures for string processing.
Given a text $T[0\dd n)$ of length $n$, the \emph{suffix array} of $T$, denoted by $\textsf{SA}[0 \dd n)$, stores a permutation of the indices $\{0, \dots, n-1\}$ such that $T[\textsf{SA}[i] \dd n)$ is the $i$-th lexicographically smallest suffix of $T$.
The \emph{longest common prefix array} (LCP array) of $T$, denoted by $\textsf{LCP}[0 \dd n)$, stores the lengths of the longest common prefixes between successive suffixes of $T$ in lexicographic order.
Manber and Myers~\cite{DBLP:journals/siamcomp/ManberM93} originally introduced the suffix array to address the fundamental \emph{text indexing} problem: design a data structure that can efficiently count or report (the starting positions of) all exact occurrences of a given nonempty pattern $P[0\dd m)$ in the text $T$.
The occurrences of $P$ in $T$ form a contiguous block $\textsf{SA}[s \dd e)$ of $\textsf{SA}$, for some $s,e\in[0\dd n]$.
For an arbitrary index $j \in [0 \dd n)$, we can determine in $\cO(m)$ time whether $T[\textsf{SA}[j] \dd n)$ has $P$ as a prefix, or, otherwise, whether it is lexicographically smaller or greater than $P$.
Consequently, the boundaries $s$ and~$e$ can be located in $\cO(m \log n)$ time using binary search or in $\Oh(m+\log n)$ time using the LCP array~\cite{DBLP:journals/siamcomp/ManberM93}.
If $s<e$, we can report all $\occ=(e-s)$ occurrences of $P$ in $T$ in $\cO(\occ)$ time; otherwise, we report that no occurrences of $P$ exist in $T$.

Shortly after its introduction, it became apparent that the suffix array, especially when augmented with the LCP array~\cite{DBLP:journals/siamcomp/ManberM93,DBLP:conf/cpm/KasaiLAAP01}, renders many central string-processing problems essentially solved or significantly more tractable.
Such applications include:
\begin{itemize}
    \item string comparison (e.g., \emph{longest common substring}~\cite{DBLP:conf/focs/Weiner73}, \emph{maximal unique matches}~\cite{DBLP:journals/jda/AbouelhodaKO04});
    \item data compression (e.g., \emph{Burrows--Wheeler transform}~\cite{burrows1994block}, \emph{LZ77 factorization}~\cite{DBLP:journals/tit/ZivL77});
    \item computing repeats (e.g., \emph{maximal repeats}~\cite{DBLP:journals/jda/AbouelhodaKO04}, \emph{tandem repeats}~\cite{DBLP:journals/tcs/StoyeG02});
    \item computing regularities (e.g., \emph{maximal palindromes}~\cite{DBLP:books/cu/Gusfield1997}, \emph{minimal absent words}~\cite{DBLP:journals/bmcbi/BartonHMP14}).
\end{itemize}

These applications are listed in classical textbooks~\cite{DBLP:books/cu/Gusfield1997,DBLP:books/cu/CrochemoreHL2007} and in more recent ones~\cite{DBLP:books/oldenbusch/2013,MBCT2015GenomeScaleAlgorithmDesign,Navarro2016CompactDataStructures}, sometimes using modern suffix-array representations~\cite{DBLP:journals/siamcomp/GrossiV05,DBLP:journals/jacm/FerraginaM05,DBLP:journals/jacm/GagieNP20}.

The suffix-array construction in the word RAM model is by now very well understood.
Suffix arrays can be constructed in the time needed to sort the text's characters~\cite{DBLP:journals/jacm/Farach-ColtonFM00,DBLP:conf/cpm/KimSPP03,DBLP:journals/jda/KoA05,DBLP:journals/jacm/KarkkainenSB06}.
Over an integer alphabet $[0\dd\sigma)$ with every symbol occurring in the text, linear-time construction is possible even with $\cO(1)$ extra space~\cite{DBLP:conf/stringology/Goto19}.
The situation is quite different in other models of computation.

Here, we work in the \emph{massively parallel computation} (MPC) model~\cite{DBLP:conf/soda/KarloffSV10}, which over time has become the standard theoretical model for studying massively parallel algorithms~\cite{DBLP:conf/isaac/GoodrichSZ11,DBLP:conf/stoc/AndoniNOY14,DBLP:journals/jacm/BeameKS17}. Let us start by introducing the model~\cite{DBLP:journals/ftopt/ImKLMV23}.
Consider an input of size \(n\).
We have \(\mathsf{P}\) machines to process it, each with \(\Mem\) words of memory.
Initially, the input is distributed arbitrarily among $\Oh(\ceil{n/\Mem})$ of these machines.
The computation proceeds in rounds.
In each round, every machine reads the \(\Mem\) words in its memory, performs an arbitrary computation on them, and, based on the computation's output, sends messages to other machines.
In each round, each machine sends and receives messages of total size at most $\Mem$.
After the final round, the machines write their result to the final output location.
In order to store the whole input for the initial round, we must have \(\mathsf{P} \geq n/\Mem\) machines.
Most often, we require that \(\Mem = n^{1-\epsilon}\), for some constant \(\epsilon\in (0,1)\).
In this case, in any round, each machine may have access only to a small portion of the input.
The main metric for evaluating the efficiency of an MPC algorithm is the number of \emph{(communication) rounds} it takes.
A second important metric is the \emph{total space} usage measured by~$\mathsf{P}\cdot \Mem$.

In the literature, it is commonly assumed that \(\epsilon\in(0, 0.5]\), which gives \(\Mem\geq\sqrt{n}\).
The input then occupies $\Oh(\ceil{n/\Mem})=\Oh(\Mem)$ machines, so a designated leader can receive a constant-size message from each of them in a single round; see for example~\cite{DBLP:conf/spaa/GilbertHSS23,Pissis2026}.
In the more challenging regime, called \emph{fully scalable} MPC, the local-memory size is an arbitrarily small polynomial, i.e., $\Mem=n^{1-\epsilon}$, for any \emph{constant} \(\epsilon\in(0, 1)\); see for example~\cite{DBLP:conf/focs/BehnezhadCMT22,DBLP:conf/icalp/CzumajGJK024}.
Unless noted otherwise, we state our results for the fully scalable regime.
Most of our algorithms extend to any $\Mem=\Omega(\log n)$, with the number of rounds multiplied by a factor polynomial in $\log_{\Mem} n$; see~\cref{sec:sa,sec:sss,sec:sorting} for these general bounds.

\subsection{Our Results and Previous Work}
Let us start with the fundamental problem of suffix-array construction.
For every constant $\epsilon\in(0,1)$, Gilbert, Hajiaghayi, Saleh, and Seddighin~\cite[Theorem~2.2]{DBLP:conf/spaa/GilbertHSS23} gave an MPC algorithm that constructs the suffix array of a length-$n$ string in $\Oh(1/\epsilon)=\Oh(1)$ rounds using $\Ohtilde(n^{1-\epsilon})$ space per machine\footnote{The $\Ohtilde(\cdot)$ notation suppresses $\operatorname{polylog} n$ factors.} and $\Ohtilde(n^{1+\epsilon})$ total space; see also~\cite[Section~6.11]{Gilbert2025}.
In~\cite[Problem 8.2]{DBLP:conf/spaa/GilbertHSS23}, they asked the following question:

\begin{center}
    \emph{Is there an MPC algorithm that computes the suffix tree of a string of length~$n$\\ using $\cO(1)$ rounds and $\Ohtilde(n)$ total space?}
\end{center}

Golan and Kraus~\cite{DBLP:conf/cpm/0001K25} made progress toward this goal, showing that, for $\epsilon\in(0,0.5]$, there is a deterministic MPC algorithm
that computes the suffix array and the LCP array of a length-$n$ string, using machines with local memory $\cO(n^{1-\epsilon})$, in $\cO(\log\log n)$ rounds and $\cO(n)$ total space.

In this work, we essentially settle the construction of the suffix array and the LCP array in the MPC model. The technical overview (\Cref{sec:tech_over}) sketches our main ideas.
Detailed algorithms and proofs are given in \renewcommand{\crefrangeconjunction}{--}\crefrange{sec:primitives}{sec:pals}.
Our main result can be summarized as follows.

\begin{theorem}[Simplified version of~\cref{thm:sa}]\label{the:main-informal}
There is a fully scalable deterministic MPC algorithm
that computes the suffix array and the LCP array of a string of length $n$
offering the following trade-offs:
\begin{itemize}
    \item $\cO(1)$ rounds and $\cO(n \log^{*} n)$ total space;\footnote{Here, $\log^*$ is the iterated logarithm function.}
    \item $\cO(\alpha(n))$ rounds and $\cO(n)$ total space.\footnote{Here, $\alpha$ is the single-argument inverse Ackermann function.}
\end{itemize}
\end{theorem}

We further show in \cref{thm:suffix-tree} that, having constructed the suffix array and the LCP array of text $T$, we can construct the suffix tree of $T$ in $\Oh(1)$ extra communication rounds using $\cO(n)$ total space. This improves upon the bounds of~\cite{DBLP:conf/spaa/GilbertHSS23} and answers the above question affirmatively.

As in the word RAM model, the implications of \Cref{the:main-informal} are far-reaching. We next state a few headline applications, starting with the construction of the \emph{Burrows--Wheeler Transform} (BWT)~\cite{burrows1994block}, a ubiquitous tool for data compression and compressed indexing~\cite{DBLP:journals/jacm/FerraginaM05,DBLP:journals/jacm/GagieNP20}.

\begin{theorem}[Simplified version of~\cref{thm:BWT}]
There is a fully scalable deterministic MPC algorithm
that computes the BWT of a string of length $n$
offering the following trade-offs:
$\cO(1)$ rounds and $\cO(n \log^{*} n)$ total space; or
$\cO(\alpha(n))$ rounds and $\cO(n)$ total space.
\end{theorem}

The next application concerns the
construction of the \emph{Lempel--Ziv (LZ77) factorization}~\cite{DBLP:journals/tit/ZivL77}---the most widely used compression method, which is employed, for example, in \texttt{png}, \texttt{pdf}, \texttt{zip}, \texttt{xz}, \texttt{7z}, \texttt{gz}, and \texttt{arj} formats, and in virtually all modern web browsers and web servers~\cite{DBLP:journals/tois/AlakuijalaFFKOS19}.

\begin{theorem}[Simplified version of~\cref{thm:LZ77}]
For every constant $\epsilon\in(0,0.5)$,
there is a deterministic MPC algorithm
that computes the LZ77 factorization of a string of length $n$, with $\Oh(n^{1-\epsilon})$ space per machine, offering the following trade-offs:
$\cO(1)$ rounds and $\cO(n \log^{*} n)$ total space; or
$\cO(\alpha(n))$ rounds and $\cO(n)$ total space.
\end{theorem}

We proceed with computing the \emph{longest common substring} of two strings, the main motivating application behind the discovery of suffix trees~\cite{DBLP:conf/focs/Weiner73}. For two strings, each of length at most $n$, the suffix-array and LCP-array construction of Golan and Kraus~\cite{DBLP:conf/cpm/0001K25} yields a deterministic MPC algorithm using $\Oh(\log\log n)$ rounds, $\Oh(n)$ total space, and $\Oh(n^{1-\epsilon})$ local memory, for every $\epsilon\in(0,0.5]$. Gilbert, Hajiaghayi, Saleh, and Seddighin~\cite{DBLP:conf/spaa/GilbertHSS23} give a randomized constant-round algorithm (correct with high probability) using $\Ohtilde(n^{1+\epsilon})$ total space and $\Ohtilde(n^{1-\epsilon})$ local memory.
We consider the following strengthening of their question~\cite[Problem 8.3]{DBLP:conf/spaa/GilbertHSS23}:

\begin{center}
    \emph{Is there an MPC algorithm that computes the longest common substring of two strings,\\ each of length at most $n$, using $\cO(1)$ rounds and $\Ohtilde(n)$ total space?}
\end{center}

We prove the following result answering this question affirmatively.

\begin{theorem}[Simplified version of~\cref{thm:lcs}]\label{the:lcs-informal}
There is a fully scalable deterministic MPC algorithm
that computes the longest common substring of two strings, each of length at most~$n$, offering the following trade-offs:
$\cO(1)$ rounds and $\cO(n \log^{*} n)$ total space; or
$\cO(\alpha(n))$ rounds and $\cO(n)$ total space.
\end{theorem}

Many string-processing tasks (e.g.,~\cite{DBLP:books/cu/Gusfield1997,DBLP:conf/cpm/Charalampopoulos22,DBLP:conf/esa/BannaiE23}) reduce to answering one or more \emph{batches} of \emph{longest common extension} (LCE) queries (also known as LCP queries)~\cite{DBLP:journals/tcs/LandauV86}.
An LCE query specifies two indices $i,j\in[0\dd |T|]$ in a string $T$, asking for the length of the longest common prefix of the suffixes $T[i\dd |T|)$ and $T[j\dd |T|)$.

Gilbert, Hajiaghayi, Saleh, and Seddighin~\cite{DBLP:conf/spaa/GilbertHSS23} showed that, for every $\epsilon\in(0,0.5]$, there is a randomized MPC algorithm (correct with high probability)
that answers a batch of
$b$ LCE queries on a length-$n$ string
using either
$\cO(\log\log n)$ rounds and $\Ohtilde(n+b)$ total space or
$\cO(1)$ rounds and $\Ohtilde(n + b + \min\{n,b\}\, n^{\epsilon})$ total space, with $\Ohtilde(n^{1-\epsilon})$ space per machine. Their question on LCE oracles~\cite[Problem 8.1]{DBLP:conf/spaa/GilbertHSS23} motivates the following batched version:

\begin{center}
    \emph{Is there an MPC algorithm that answers a batch of
$b=\Oh(n)$ LCE queries on a string\\ of length $n$ using $\cO(1)$ rounds and $\Ohtilde(n)$ total space?}
\end{center}

We prove the following result answering this question affirmatively.

\begin{theorem}[Simplified version of~\cref{thm:batch-lce}]\label{the:LCE-informal}
There is a fully scalable deterministic MPC algorithm
that answers a batch of
$b$ LCE queries on a string of length $n$, offering the following trade-offs: $\cO(1)$ rounds and $\cO(n + b + \min\{n,b\}\log^{*} n)$ total space; or
$\cO(\alpha(n))$ rounds and $\cO(n+b)$ total space.
When $b=\Oh(n / \log^{*} n)$, our algorithm uses $\cO(1)$ rounds and $\cO(n)$ total space.
\end{theorem}

One well-known string-processing task that benefits from batched LCE queries is computing \emph{maximal palindromes}~\cite{DBLP:journals/jacm/Manacher75,DBLP:journals/algorithmica/Jeuring94,DBLP:books/cu/Gusfield1997}. Pissis~\cite{Pissis2026} showed that,
for every $\epsilon\in(0,0.5]$, there is a randomized MPC algorithm (correct with high probability) that computes all maximal palindromes of a length-$n$ string, with $\Oh(n^{1-\epsilon})$ space per machine, using $\cO(1)$ rounds and $\cO(n)$ total space. We ask the following question, which strengthens the analogous questions of Pissis~\cite[Concluding Remarks]{Pissis2026} for the longest palindromic substring:

\begin{center}
    \emph{Is there a fully scalable or deterministic MPC algorithm that computes the maximal palindromes\\ of a length-$n$ string using $\cO(1)$ rounds and $\cO(n)$ total space?}
\end{center}

We plug \Cref{the:LCE-informal} into the algorithm of~\cite{Pissis2026}, thereby answering this question affirmatively.

\begin{theorem}[Simplified version of~\cref{thm:pals}]\label{the:pals-informal}
There is a fully scalable deterministic MPC algorithm
that computes all maximal palindromes of a string of length $n$
using $\cO(1)$ rounds and $\cO(n)$ total space.
\end{theorem}

We next consider the fundamental \emph{exact pattern matching} problem~\cite{DBLP:journals/siamcomp/KnuthMP77,DBLP:journals/ibmrd/KarpR87,DBLP:journals/tcs/CrochemoreP94}.
Hajiaghayi, Saleh, Seddighin, and Sun~\cite{DBLP:conf/spaa/HajiaghayiSSS21}
showed that, for every $\epsilon\in(0,0.5]$,
there is a randomized MPC algorithm
that finds all occurrences of a string $P$ of length $m$ (the \emph{pattern})
in a string $T$ of length $n\geq m$ (the \emph{text}), with $\Oh(n^{1-\epsilon})$ space per machine, using $\cO(1)$ rounds and $\cO(n)$ total space.
Golan and Kraus~\cite{DBLP:conf/cpm/0001K25} achieved the same bounds using a deterministic algorithm. These results are round-optimal for $\epsilon\in(0,0.5]$ but are not fully scalable.
We generalize them by showing the following result.

\begin{theorem}[Simplified version of~\cref{thm:single-pattern-matching}]\label{the:single-pm-informal}
There is a fully scalable deterministic MPC algorithm
that, given a text $T$ of length $n$
and a pattern $P$ of length $m\leq n$,
reports all occurrences of $P$ in $T$ using
$\cO(1)$ rounds and $\cO(n)$ total space.
\end{theorem}

Finally, we present an algorithm for the \emph{dictionary matching} problem~\cite{aho1975efficient}.

\begin{theorem}[Simplified version of~\cref{thm:pattern-matching}]\label{the:pm-informal}
There is a fully scalable deterministic MPC algorithm
that, given a text $T$
and a set $\{P_0,P_1,\dots,P_{b-1}\}$ of nonempty patterns with $N\coloneqq|T|+|P_0|+|P_1|+\dots +|P_{b-1}|\mathrel{\ge}1$,
reports the occurrences of $P_i$ in $T$, for all $i\in[0\dd b)$, offering the following trade-offs: $\cO(1)$ rounds and $\cO(N \log^{*} N)$ total space; or $\cO(\alpha(N))$ rounds and $\cO(N)$ total space.

To ensure that the reported occurrences are represented in $\cO(N)$ total space,
the algorithm outputs
the suffix array of $T$ and the occurrences of
each $P_i$ as a range over the suffix array of $T$.
\end{theorem}

\paragraph{Other related work} Suffix array, LCP array, and suffix tree constructions have been studied in several other parallel and distributed models, both from a theoretical perspective~\cite{DBLP:journals/algorithmica/ApostolicoILSV88,DBLP:journals/jacm/KarkkainenSB06,DBLP:conf/stringology/PaceT13} and in practical settings~\cite{DBLP:journals/pc/KullaS07,DBLP:conf/cpm/KarkkainenKP15a,DBLP:conf/sc/FlickA19,DBLP:conf/esa/HaagK0S25}, motivated by their wide applicability.

Space-efficient suffix-array representations have been studied for the past two decades, improving upon the plain array taking $\Theta(n \log n)$ bits. Grossi and Vitter~\cite{DBLP:journals/siamcomp/GrossiV05} showed that the suffix array of a text $T \in [0\dd\sigma)^n$ can be stored in $\Oh(n \log \sigma)$ bits
while supporting $\textsf{SA}[i]$ queries in $\cO(\log^{\epsilon} n)$ time, for any fixed $\epsilon>0$.
Ferragina and Manzini~\cite{DBLP:journals/jacm/FerraginaM05} independently developed the FM-index. These breakthrough data structures are \emph{compact}: they match the asymptotic space required for storing $T$.
Following these results, researchers turned their attention to optimizing the remaining aspects of suffix arrays, with the most pressing issues being the time and space needed to construct suffix-array representations~\cite{DBLP:journals/siamcomp/HonSS09,DBLP:conf/stoc/Belazzougui14,DBLP:conf/soda/MunroNN17,DBLP:conf/soda/KempaK23}. For general texts, suffix-array space--query trade-offs are exactly equivalent to those of prefix-select queries~\cite{KempaKociumaka2027}. Other works bound the space of suffix arrays and suffix trees in terms of repetitiveness~\cite{BelazzouguiCunial2017CDAWG,DBLP:journals/jacm/GagieNP20,KempaKociumaka2023OptimalSpace}; see~\cite{DBLP:journals/csur/Navarro21} for a survey. Maintaining suffix arrays, or compressed counterparts thereof, under text updates has also been studied~\cite{DBLP:conf/stoc/KempaK22,DBLP:journals/corr/abs-2404-07510}.

\subsection{Techniques}
Most previous parallel suffix-array constructions, including the previous work in the MPC model~\cite{DBLP:conf/cpm/0001K25} and the bulk synchronous parallel (BSP) model~\cite{DBLP:journals/jacm/KarkkainenSB06,DBLP:conf/stringology/PaceT13}, are variants of the DC algorithm by Kärkkäinen and Sanders~\cite{KS03}.
It is named after \emph{difference covers}, which have since seen other applications, including sparse suffix sorting and LCE data structures~\cite{BFGKSW16,DBLP:conf/stacs/IKK14,DBLP:conf/soda/GawrychowskiK17}.
In these applications, improved (and often optimal) trade-offs have subsequently been obtained using synchronizing sets~\cite{KK19} and closely related notions~\cite{DBLP:journals/siamcomp/BirenzwigeGP25,DBLP:conf/cpm/KosolobovS24}.

Unfortunately, although a modification of the DC algorithm using synchronizing sets in place of difference covers does result in recursive calls of significantly smaller size, this brings no asymptotic improvements in the round complexity of suffix-array construction.
We circumvent this obstacle through a novel recursive scheme that simulates multiple levels of recursion at once, ensuring that the most expensive parts of the computation at each of these levels are executed in parallel.
This yields an algorithm with $\Oh(\log^* n)$ levels of recursion and $\Oh(n)$ total space, or $\Oh(1)$ levels of recursion and $\Oh(n \log n)$ space.
To turn this scheme into an MPC algorithm, we also provide an efficient construction of synchronizing sets, which requires many new ideas on top of the sequential constructions~\cite{KK19,KRRW24,EK26}, including alternative derandomization methods.

Toward obtaining our $\cO(\alpha(n))$-rounds $\cO(n)$-space algorithm, we solve a more general problem of sorting substrings of $T$ that enables us to make multiple recursive calls in parallel at each level of the recursion.
Auxiliary subroutines of this recursion also allow sorting any $b\le n$ suffixes of $T$ in $\Oh(1)$ rounds of communication and $\Oh(n+b\log^* n)$ total space.
This \emph{sparse suffix-array construction} is crucial for some of our applications, including answering LCE queries and, in turn, exact pattern matching and finding maximal palindromes.

Among other applications, the most technically interesting is the LZ77 construction.
Here, it is fairly easy to build the \emph{longest previous factor} table of $T$, denoted by $\mathsf{LPF}[0\dd n)$ (for each position $i$, the entry $\mathsf{LPF}[i]$ stores the length~$\ell$ of the longest substring $T[i\dd i+\ell)$ with an earlier occurrence in $T$), from the suffix array and the LCP array, but chaining the transitions $(i,i+\max\{1,\mathsf{LPF}[i]\})$ to derive the LZ77 factorization resembles problems known to be hard in the MPC model~\cite{NS22}, even if each machine has $\cO(n^{1-\epsilon})$ words of memory for an arbitrarily small constant $\epsilon>0$.
Still, we provide an $\Oh(1)$-round solution for $\epsilon < 0.5$ using structural properties recently derived for dynamic LZ77 maintenance~\cite{BCR24,BGK26}.

\subsection{MPC Primitives}
We make extensive use of several MPC primitives that allow us to focus on high-level ideas rather than low-level implementation details.
For instance, the classic prefix-sums algorithm~\cite{DBLP:conf/isaac/GoodrichSZ11} implements linear scans of arrays in a constant number of communication rounds.
Another fundamental tool is what we call \emph{routing}.
It is inspired by a similar procedure in the \emph{congested clique} model~\cite{CFGGLO22}.
The idea is that $\Oh(n)$ different computations can be performed in parallel in a constant number of communication rounds even if
\begin{enumerate*}[label=(\alph*)]
\item many of the computations require the same chunks of memory, and
\item the extra memory a machine with in-demand data would need to receive and send messages and to perform computations exceeds $\Mem$.
\end{enumerate*}
Informally, we achieve this by adaptively replicating ``hot'' machines and rerouting messages so that the load is balanced among the available machines.
Finally, an important tool we develop is string sorting in the MPC model.
Goodrich~\cite{Goodrich99} showed that an array of constant-sized objects can be sorted in a constant number of communication rounds.
We show how to sort objects of \emph{variable sizes} bounded by $\sqrt{\Mem}$ in a constant number of rounds.
We believe that this sorting algorithm is simpler than its counterparts in other parallel models, as it recursively sorts a small sample of the objects and then uses distributed B-tree searches to place each object between two consecutive sampled ones; this simplified abstraction is enabled by our routing primitive.
We then use our algorithm for sorting variable-size objects to describe a simple algorithm (based on the renaming technique) for lexicographically sorting an arbitrary collection of strings.
Algorithms for these sorting problems in the congested clique model were given in~\cite{DBLP:conf/cpm/0001K25}.
See~\cref{sec:primitives} for the MPC primitives and~\cref{sec:sorting} for the sorting algorithms.

\subsection{Open Questions} While our work makes substantial progress on constructing suffix arrays and on a broad range of string-processing tasks in the MPC setting, several questions remain open:
\begin{enumerate}
    \item Is there an MPC algorithm that constructs the suffix array in $\cO(1)$ rounds using $\Oh(n)$ total space?
    Our reductions indicate that the only obstacle is sorting substrings of length $\Oh(\log^* n)$.
    \item Is there a \emph{fully scalable} MPC algorithm that, given the suffix array, constructs the LZ77 factorization in $\cO(1)$ rounds using $\Ohtilde(n)$ total space?
\end{enumerate}

Let us remark that we see no obstacle to achieving near-linear total work while retaining the round-space guarantees of our main result (\Cref{the:main-informal}), but we leave settling the exact work complexity as an open problem.

\section{Technical Overview}\label{sec:tech_over}
We outline the algorithm behind \cref{the:main-informal} in four steps.
We start from the shared approach of almost all previous distributed suffix-array construction algorithms~\cite{DBLP:journals/jacm/KarkkainenSB06,DBLP:conf/stringology/PaceT13,DBLP:conf/cpm/0001K25} and gradually transform it into our final algorithm.
The first transformation switches the underlying toolkit, replacing the classic difference covers~\cite{Mae85} with the more powerful string synchronizing sets~\cite{KK19}; the subsequent two changes improve the round- and space-complexity trade-off using a more carefully designed recursive algorithm.
As in the introduction, we
assume here that $\Mem\ge n^{1-\epsilon}$ for a constant
$\epsilon\in (0,1)$, so that the $(\lg_\Mem n)^{\Oh(1)}$ round-complexity of standard MPC primitives is $\Oh(1)$.\footnote{We use the notation $\lg_b n$ to denote $\log_b \max\set{n, b}$ for all $b \ge 2$ and $n$. We also write $\lg n$ for $\lg_2 n$.}
As the overview progresses, we also make other simplifying assumptions, which are all lifted in~\cref{sec:sa,sec:sss}.

\subsection*{Classic Recursion via Difference Covers}
Previous parallel and distributed suffix-array constructions, going back
to~\cite{DBLP:journals/jacm/KarkkainenSB06}, use difference covers, defined, for a parameter $\tau\in \Zp$, as sets $D\subseteq\fragmentco{0}{\tau}$ such that $\{(d-d')\bmod \tau : d,d'\in D\}=\fragmentco{0}{\tau}$.
For a text $T$ of length $n$, the construction algorithm picks $\tau\in \fragmentcc{1}{n}$ and a $\tau$-difference cover $D$ of size $\Oh(\sqrt{\tau})$.
It selects positions
$S=\{i\in\fragmentcc{0}{n}:i\bmod \tau\in D\}$ so that $|S|=\Oh(n/\sqrt{\tau})$ and, for any two positions $i,i'\in \fragmentcc{0}{n-\tau}$, there exists an offset $\delta\in \fragmentco{0}{\tau}$ such that $i+\delta,i'+\delta\in S$.

The recursion has three steps:
\begin{enumerate}[noitemsep]
    \item\label{step:sort} Sort all fragments $T\fragmentco{i}{i+\tau}$ for
    $i\in \fragmentcc{0}{n}$, using sentinel padding beyond the end of $T$.
    \item\label{step:recurse} Compute the lexicographic order of suffixes
    $T[i\dd n)$ with $i\in S$ by recursively constructing the suffix array of a certain text of length $|S|$, called the \emph{recursive text}.
    \item\label{step:derive} Derive the lexicographic order of all suffixes of $T$.
\end{enumerate}

Step~\ref{step:sort} assigns small integer names $\nm_\tau[i]$ preserving the order of
$T[i\dd i+\tau)$.  If two names differ, they decide the lexicographic order of the corresponding suffixes;
if the names are equal, the first $\tau$ characters agree and the comparison can
be shifted by any offset $\delta\in \fragmentco{0}{\tau}$.

Step~\ref{step:recurse} constructs
a recursive text listing $\nm_\tau[i]$ for $i\in S$ in the order
$(i\bmod \tau,i)$, and obtains, for each $i\in S$, the rank $\rk[i]$ of $T[i\dd n)$ among the suffixes starting in $S$ (for $i\notin S$, we set $\rk[i]=\bot$).
Equivalently, for every position $i\in S$, the corresponding suffix
$T[i\dd n)$ is represented by the sequence
$\nm_\tau[i],\nm_\tau[i+\tau],\nm_\tau[i+2\tau],\ldots$.
The recursive text is the concatenation of these sequences for $i \in D$, and its suffix array therefore gives the order of all suffixes starting in $S$.

In Step~\ref{step:derive}, we assign each position $i\in [0\dd n)$ a composite key
\[
    K(i)\coloneqq (\nm_\tau[i], \rk[i],\rk[i+1],\ldots,\rk[i+\tau-1]).
\]
The lexicographic order of two suffixes $T[i \dd n)$ and $T[i' \dd n)$ can be inferred from $K(i)$ and $K(i')$ as follows.
If the length-$\tau$ prefixes of $T[i \dd n)$ and $T[i' \dd n)$ differ, the order can be decided by comparing $\nm_\tau[i]$ and $\nm_\tau[i']$.
Otherwise, the
difference cover provides an offset $\delta\in [0\dd \tau)$ such that $\rk[i+\delta]$ and $\rk[i'+\delta]$ are both not $\bot$, and the order can be decided by comparing these ranks.
Thus, the difference cover converts an arbitrary comparison into a
comparison of two selected suffixes, but it pays for this by storing an entire window of selected ranks in every key.\footnote{Skipping $\bot$ entries gives $\Oh(\sqrt{\tau})$-word keys but no better round--space trade-off: Step~\ref{step:sort} still uses $\Oh(n\tau)$ space.
Fetching ranks on demand allows constant-size keys, with each comparison batch taking $\Oh(1)$ rounds via routing.
However, for $\tau\le n^{o(1)}$, the space budget allows only $n^{1+o(1)}$ routed comparisons per batch, and generic sorting with such nonadaptive batches needs $\omega(1)$ batches~\cite{AlonAzar88}.}
The bottleneck of this approach is sorting $n$ objects of size $\Oh(\tau)$,
which costs $\Oh(n\tau)$ space and requires $\tau\leoh \Oh(\sqrt{\Mem})$.

Fix a space parameter $p\ge2$ and give the initial call a budget of $Bnp$ words, for a large enough constant~$B$.
At depth~$t$, let $n_t$ be the text length and write the budget as $Bn_tp_t$, where $p_t$ is the effective \emph{space ratio}.
Choose $\tau_t=\Theta(\min\{p_t,\sqrt{\Mem}\})$.
Each call keeps half of its budget for its own data and temporary storage and passes the other half to the recursive call.
Outside the recursive call, the work takes $\Oh(n_t\tau_t)=\Oh(n_tp_t)$ space, which fits in the reserved half if $B$ is large enough.
By induction, the whole computation stays within the initial budget of $Bnp$ words.
Since the recursive text has length $n_{t+1}=\Oh(n_t/\sqrt{\tau_t})$, its effective space ratio satisfies
\[
    p_{t+1}=\frac{n_t p_t}{2n_{t+1}}
    =\Omega\!\left(p_t\sqrt{\min\{p_t,\sqrt{\Mem}\}}\right).
\]
As long as $p_t<\sqrt{\Mem}$, this simplifies to
$p_{t+1}=\Omega(p_t^{3/2})$, so $\lg p_t$ grows by a constant factor in every
recursive call.
Hence, starting from $p_0=p$, the cap
$p_t\ge\sqrt{\Mem}$ is reached after
$\Oh(\max\{1,\lg\lg\Mem-\lg\lg p\})$ calls. Once the cap is reached, we keep
$\tau_t=\Theta(\sqrt{\Mem})$, and each further recursive call shrinks the text
by a factor $\Omega(\Mem^{1/4})$.
The terminal case of $n_t \le \Mem$, when the suffix array can be constructed on a single machine, is thus reached in $\Oh(1)$ additional calls since $\Mem$ is polynomial in $n$.

\subsection*{How Synchronizing Sets Help and How They Do Not}
Synchronizing sets, introduced by Kempa and Kociumaka~\cite{KK19}, have
replaced difference covers in several recent string algorithms, including small-space sparse suffix sorting. They provide
a text-dependent sample: the positions are selected based on local contexts rather than on their absolute coordinates.

For a text $T$ of length $n$ and a parameter $\tau\in [1\dd \floor{n/2}]$, a
$\tau$-synchronizing set $S$ is a subset of $[0\dd n-2\tau]$ satisfying two properties.
The first is \emph{local consistency}: if
$T\fragmentco{i}{i+2\tau}=T\fragmentco{i'}{i'+2\tau}$, then
$i\in S$ if and only if $i'\in S$. The second is \emph{density} outside periodic
regions: every length-$\tau$ interval contains a synchronizing position unless
it lies in a highly periodic region.  Formally, the exceptional set is
\[
    \R_\tau =
    \setof{i\in[0\dd n-3\tau+1]}
    {\per(T\fragmentco{i}{i+3\tau-1})\le \tfrac13\tau},
\]
where $\per(X)$ denotes the smallest period of a string $X$,
and the definition requires
$S\cap\fragmentco{i}{i+\tau}\neq\emptyset$ exactly for
$i\in[0\dd n-3\tau+1]\setminus\R_\tau$.
In this high-level overview, we assume that no substring of $T$ consists of eight or more copies of the same string, which implies that
$\R_\tau=\emptyset$ holds for every $\tau$.
Then, every length-$\tau$ interval starting in $[0\dd n-3\tau+1]$
contains a synchronizing position, while the total number of synchronizing
positions can be bounded by $\Oh(n/\tau)$~\cite{KK19}.
Constructing a small synchronizing set efficiently comes with its own challenges and is discussed at the end of this section.

Let $\suc{S}{x}$ be the first synchronizing position strictly to the right of
$x$, with the terminal position $n$ used if there is none.
Under our assumption, density gives $\suc{S}{x}-x\le\tau$ for $x\in [0\dd n-3\tau]$, and $\suc{S}{x}-x\le n-x<3\tau$ for larger $x$; thus, $\suc{S}{x}-x\le3\tau$ for all $x\in[0\dd n]$.
If $T\fragmentco{x}{x+3\tau}=T\fragmentco{y}{y+3\tau}$ for $x,y\in [0\dd n]$,\footnote{Recall that positions beyond $T$ hold the sentinel $\$$, smaller than every alphabet symbol.} then either $x=y$ or both fragments lie inside $T$; in the latter case, both successor distances are at most $\tau$.
Local consistency thus gives
\[
    \suc{S}{x}-x=\suc{S}{y}-y
    \quad\text{and}\quad
    T\fragmentco{x}{\suc{S}{x}}
    =
    T\fragmentco{y}{\suc{S}{y}},
\]
so the order of $T\fragmentco{x}{n}$ and $T\fragmentco{y}{n}$ coincides with the order of
$T\fragmentco{\suc{S}{x}}{n}$ and $T\fragmentco{\suc{S}{y}}{n}$.
We call this the \emph{comparison property}.
If the
length-$3\tau$ fragments differ, their order already decides the order of the
suffixes.

Thus, a $\tau$-synchronizing set yields a simpler analog of the three-step
difference-cover algorithm. In Step~\ref{step:sort}, we give names
$\nm_{3\tau}[i]$ to all fragments $T[i\dd i+3\tau)$.  In
Step~\ref{step:recurse}, let
$s_0<s_1<\cdots<s_{r-1}$ be the positions of the $\tau$-synchronizing set $S$, and construct the recursive
text $\Trec{S}$ of length $r$ by setting
$\Trec{S}[j]=\nm_{3\tau}[s_j]$.  By the comparison property, the (inverse) suffix
array of $\Trec{S}$ gives the ranks $\rk[s_j]$ of all suffixes
$T[s_j\dd n)$ with $s_j\in S$; the terminal position $n$ is handled as the
sentinel suffix.  In Step~\ref{step:derive}, we sort all positions
$i\in [0\dd n)$ by the constant-size key $K(i)\coloneqq (\nm_{3\tau}[i], \rk[\suc{S}{i}])$.
The comparison property above yields that these keys determine the suffix
order.
In the full algorithm, where periodic regions may exist in $T$, the
fragment name $\nm_{3\tau}[i]$ is replaced by the descriptor
$\desc{S}{\tau}{i}$, which adds a periodic tie-breaker needed for positions $x$ and $y$ with $\suc{S}{x}>x+\tau$ and $\suc{S}{y}>y+\tau$.

Compared with difference covers, the recursive instance has size
$\Oh(n/\tau)$ rather than $\Oh(n/\sqrt{\tau})$, and the final keys are
of constant size.
The remaining bottleneck is
naming all $n$ length-$3\tau$ fragments, which can be performed in $\Oh(1)$ rounds using $\Oh(n\tau)$ space.
Due to the limitations of our synchronizing-set construction, we require $\tau=\Oh(\Mem)$.  Hence, with an $\Oh(np)$
space budget, we choose $\tau=\Theta(\min\{p,\Mem\})$.
More precisely, at depth~$t$, we choose $\tau_t=\Theta(\min\{p_t,\Mem\})$ and use the same budget split.
As the recursive text now has length $\Oh(n_t/\tau_t)$, the effective space ratios satisfy
\[
    p_{t+1}=\Omega\!\left(p_t\cdot \min\{p_t,\Mem\}\right).
\]
This is a cleaner recurrence, but it still gives the same asymptotic
trade-off: $\Oh(\lg\lg n)$ rounds using linear space and $\Oh(1)$ rounds using
$\cO(n^{1+\epsilon})$ space.
The reason is that a single synchronizing set removes
the large final keys and improves the shrinkage from $\sqrt{\tau}$ to $\tau$,
but it does not remove the need to sort a set consisting of one length-$\Theta(\tau)$ string for each text position.

\subsection*{The Iterated-Logarithm Recursion}
The bottleneck of the above approach is sorting $\Theta(n)$ strings, each of length~$3\tau$.
The names of these substrings can be used to either decide the order of any two suffixes $T\fragmentco{x}{n}$ and $T\fragmentco{y}{n}$ or reduce its computation to comparing the suffixes
$T\fragmentco{\suc{S}{x}}{n}$ and $T\fragmentco{\suc{S}{y}}{n}$, whose order is known from recursion.

The main idea that allows us to improve the number of rounds to $\cO(\lg^* n)$ is to avoid jumping directly from a position $x$ to $\suc{S}{x}$ by using several more synchronizing sets as stepping stones.
Specifically, set $\tau_i=2^i$ for $i\in [0 \dd k]$, for some parameter $k$,
construct a $\tau_i$-synchronizing set $S_i$ for each $i\in [1 \dd k]$ in parallel, and set
$S_0 \coloneqq \fragmentco{0}{n}$.
Then, for each $i\in [1 \dd k]$,
give names
$\nm_{3\tau_i}[j]$ only to fragments $T[j\dd j+3\tau_i)$ with
$j\in S_{i-1} \cup \{n\}$.
In particular, for each $i\in [1 \dd k]$, we have to sort $\cO(n/2^i)$ strings of length $3\cdot 2^{i}$.
This can be done in parallel in $\cO(1)$ rounds using $\cO(nk)$ total space, which should be compared with the $\Oh(n2^k)$ space that would be needed to sort all length-$3\tau_k$ fragments of $T$.
The recursive call is
made on $\Trec{S_k}$ and yields ranks $\rsk[s]$ for $s\in S_k\cup\{n\}$.
Note that $\Trec{S_k}$ is defined as before using the names $\nm_{3\tau_k}[s]$ of the fragments $T[s\dd s+3\tau_k)$ with $s\in S_k$.

Then, for a suffix $T[x \dd n)$, we define the synchronizing chain
$x_0=x$ and $x_i=\suc{S_i}{x_{i-1}}$ for $i\in [1\dd k]$.
Under our simplifying assumption that $T$ does not contain highly periodic substrings, the fragments $T[x_i \dd x_i+3\tau_{i+1})$ for $i\in [0 \dd k)$ together with $T[x_k \dd n)$ fully cover $T[x \dd n)$, so we assign $x$ a key
\[
    K(x)=\bigl(\nm_{3\tau_1}[x_0],\nm_{3\tau_2}[x_1],\ldots,\nm_{3\tau_k}[x_{k-1}],\rsk[x_k]\bigr).
\]
The proof that it suffices to sort these keys follows by a repeated application of the comparison property:
for any two suffixes $T\fragmentco{x}{n}$ and $T\fragmentco{y}{n}$,
the leftmost
differing names in $K(x)$ and $K(y)$ decide the order, and, if all names agree, the comparison reduces to comparing $\rsk[x_k]$ and $\rsk[y_k]$.
Moreover, under our simplifying assumption, we have $x_k \le x + 3\sum_{i=1}^k \tau_i \le x+6\tau_k$, which means that the key $K(x)$ can be assembled locally if $\tau_k = \Oh(\Mem)$.

Before turning to the general trade-off, let us note that this scheme already yields a simple algorithm using $\Oh(1)$ rounds and $\Oh(n\lg n)$ total space.
Since constructing a single synchronizing set takes $\Oh(n)$ space, an $\Oh(n\lg n)$ space budget suffices for constructing $\Theta(\lg\Mem)$ synchronizing sets in parallel.
In particular,
we can set $k=\floor{\tfrac12\lg\Mem}-2$, so that every substring that is to be named has length at most $3\tau_k\le\sqrt{\Mem}$.
We sort such substrings using the subroutine for sorting variable-size objects.
Then, the names at all $k$ levels and the recursive text $\Trec{S_k}$ are computed in $\Oh(1)$ rounds using $\Oh(nk)=\Oh(n\lg\Mem)$ space, and $\Trec{S_k}$ has length $\Oh(n/\sqrt{\Mem})$; once the recursive call returns the ranks $\rsk$, the keys $K(\cdot)$ are assembled and sorted in $\Oh(1)$ further rounds.
Applying the same procedure recursively (with the same choice of $k$), the text shrinks by a factor of $\Omega(\sqrt{\Mem})$ in every call, so it fits into a single machine after $\Oh(\lg_\Mem n)=\Oh(1)$ calls.
Below, we show how to reduce the space to $\Oh(n)$ at the cost of increasing the round complexity to $\Oh(\lg^* n)$.

The recursive text has length $\Oh(n/\tau_k)$, so, with the same budget split, the effective space ratio grows by a factor of $\Omega(\tau_k)$ in the recursive call.
At recursion depth $t$, we take $k=\Theta(\min\{p_t,\lg\Mem\})$ so that the effective ratios satisfy
$p_{t+1}=\Omega(p_t\min\{2^{p_t},\Mem\})$.
We recurse at most a constant number of times with $k=\Theta(\lg\Mem)$ as in each such step the length of the recursive text decreases by a factor of $\Mem^{\Omega(1)}$.
The remainder of the recursion has depth $\Oh(\max\{1,\lg^* n-\lg^* p\})$ because, in each such step, we have $p_{t+1} \geq 2^{p_t}$.
The full algorithm and its analysis are given in~\cref{ssec:sa-logstar}.

\subsection*{The Inverse-Ackermann Recursion}
For the inverse-Ackermann bound, we solve the level-$i$ naming task recursively.
For this, we devise a generalized problem that, for a length parameter $\lambda$, asks for \emph{relaxed names} $\hnm_\lambda[x]$ assigned to all positions $x\in [0\dd n]$ so that
\begin{align*}
    \hnm_\lambda[x] &< \hnm_\lambda[y] &
    \text{implies}&&
    T[x\dd n) &< T[y\dd n),\\
    \hnm_\lambda[x] &= \hnm_\lambda[y] &
    \text{implies}&&
    T[x\dd x+\lambda)&=T[y\dd y+\lambda).
\end{align*}
Thus, different relaxed names reveal the suffix order, while equal relaxed names certify a common prefix long enough to move along the synchronizing chain. Setting
$\lambda=n$ recovers the original task.
The names are \emph{relaxed} in the sense that equal fragments may receive different names.

Our recursive algorithm uses a hierarchy $1=\tau_0<\tau_1<\cdots<\tau_k<\tau_{k+1}$ with
$\tau_{k+1}\ge \lambda/3$.
It picks $S_0=\fragmentco{0}{n}$ and, for $i\in [1\dd k]$, a $\tau_i$-synchronizing set $S_i$ of size $\Oh(n/\tau_i)$.
For a starting position
$x=x_0$, as before, we define the chain
$x_{i}=\suc{S_{i}}{x_{i-1}}$ for $i\in [1\dd k]$.
If, for every
$i\in\fragmentcc{0}{k}$, we have relaxed names $\hnm_{3\tau_{i+1}}[s]$ for positions $s$
with $s\in S_i\cup\{n\}$, then the key
\[
    K(x)=
    \bigl(\hnm_{3\tau_1}[x_0],\hnm_{3\tau_2}[x_1],
    \ldots,\hnm_{3\tau_{k+1}}[x_k]\bigr)
\]
orders the length-$\lambda$ fragments in the sense needed to assign relaxed names $\hnm_{\lambda}[x]$ to $x\in [0\dd n]$.  Indeed, consider two positions $x$ and $y$, with respective chains $x_0,\ldots,x_k$ and $y_0,\ldots,y_k$. The first differing coordinate decides the order of $T\fragmentco{x}{n}$ and $T\fragmentco{y}{n}$; if the two keys are
equal, then $x_k-x=y_k-y$ and $T[x\dd x_k+3\tau_{k+1})=T[y\dd y_k+3\tau_{k+1})$, so the length-$\lambda$ prefixes of $T[x\dd n)$ and $T[y\dd n)$ agree (recall that, by construction, we have $3\tau_{k+1}\ge\lambda$).

The new idea is to obtain, for each $i\in [1\dd k]$, the relaxed level-$i$ names (for positions in $S_i\cup\{n\}$) from the recursive text $\Trec{S_i}$, constructed according to the original definition based on (non-relaxed) names $\nm_{3\tau_i}[s]$ given to $s\in S_i$ only, in $\Oh(n)$ space and $\Oh(1)$ rounds of communication.
The text $\Trec{S_i}$ has length $\Oh(n/\tau_i)$, and its suffix order
coincides with the order of the original suffixes starting at positions of
$S_i$.
Therefore, we run the relaxed naming procedure on $\Trec{S_i}$ with
length parameter $\lambda_i \coloneqq 3\tau_{i+1}$ and use the resulting relaxed name of the position representing $s\in S_i$ as the relaxed name of $T[s\dd s+3\tau_{i+1})$.
If two such
recursive-text names differ, the order of the corresponding suffixes of
$\Trec{S_i}$ is the order of the original suffixes.  If the names are equal,
then the first $3\tau_{i+1}$ recursive symbols agree.
Each pair of equal recursive symbols shifts the comparison by at least one original text position, so this certifies
the equality of the original prefixes of length $3\tau_{i+1}$.
This may substantially overestimate the total size of fragments considered in the recursive call, but the Ackermann recursion tolerates it.

For $a,x\in\mathbb{Z}_{\ge 0}$, the Ackermann function is defined by
\[
    A(0,x)=x+1, \qquad
    A(a+1,0)=A(a,1), \qquad
    A(a+1,x+1)=A(a,A(a+1,x)).
\]
For positive integers $M,N$, we define the two-parameter inverse
Ackermann function by
\[
    \alpha(M,N)\coloneqq
    \min\setof{a\ge 1}{A(a,\floor{M/N})\ge \lg N}.
\]
This is the usual normalization used, for example, in the analysis of
disjoint-set union.
We write $\alpha(N)\coloneqq\alpha(N,N)$.

We now choose the parameters $1=\tau_0 < \tau_1 < \cdots < \tau_k <\tau_{k+1}$ based on $A$ and sufficiently large integer constants $B,C>0$.
For simplicity, in this overview, we disregard the constraint $\tau_k = \Oh(\Mem)$ needed for constructing the synchronizing sets efficiently.

Our main claim, proved inductively, is that, for all $a,p\in \mathbb{Z}_{> 0}$, we can compute the relaxed names for all fragments of length $\lambda\le 3C A(a,p)$ using $Bnp$ space and $a$ levels of recursion.
For $a=1$, this is achieved by string sorting, since the total length of sorted fragments is $\Oh(nC\cdot A(1,p))=\Oh(np)$.

For $a>1$, we set $k\coloneqq p+1$, $\tau_0\coloneqq 1$, $\tau_1 \coloneqq C$, and, for each $i\in\fragmentcc{1}{k}$,
\[
    \tau_{i+1}
    \coloneqq C\cdot A(a, i-1) = C\cdot A(a-1,\tau_i/C).
\]
In particular, $\tau_{k+1}=C A(a,p) \ge \frac13\lambda$ holds as required.

For $i=0$, the fragments $T[x\dd x+3C)$ are sorted directly.
For $i\in\fragmentcc{1}{k}$, a recursive call asks to give relaxed names to fragments of length $\lambda_i \coloneqq 3\tau_{i+1}=3C A(a-1,\tau_i/C)$ of the recursive text $\Trec{S_i}$, whose length is $n_i \le cn/\tau_i$ for some constant $c$. Hence, the level-$(a-1)$
induction applies with local space ratio $p_i=\tau_i/C$.
The space budget assigned to this call is at most $B cn/C$.
There are $k\le 2p$ recursive calls, so their total budget is at most $2Bnpc/C$,
which does not exceed $B np/2$ for $C\ge 4c$.

The current level stores the directly computed length-$3C$ names, all
synchronizing sets, recursive texts, returned names, final keys, and all auxiliary data of non-recursive subroutine calls in $\Oh(nk+Cn)$ space.
Since $k\le 2p$, choosing $B$ large enough bounds this non-recursive space by $Bnp/2$, so that the total space constraint is obeyed.
Since the subcalls run in parallel, the round complexity is proportional to the recursion depth, which is $\min\setof{a \ge 1}{A(a,p) \ge \frac{\lambda}{3C}}=\Oh(\alpha(p\lambda,\lambda))$.
To enforce the constraint $\tau_k=\Oh(\Mem)$ disregarded above, set $L=\floor{\Mem^{1/3}}$. Each outer stage runs two calls in parallel: the main recursion for length-$L$ fragments and the next outer stage on a text shorter by a factor of $\Omega(L)$. After $\Oh(\lg_\Mem n)=\Oh(1)$ outer stages, the remaining text fits on one machine.

Our approach in~\cref{ssec:sa-alpha} uses essentially the same recursion, but it is more complicated because it outputs non-relaxed names and the lengths of the longest common prefixes between consecutive length-$\lambda$ fragments, so that it can derive the LCP array along with the suffix array.

\subsection*{Synchronizing Sets in MPC}
We now discuss how to construct the $\tau$-synchronizing sets of Kempa and Kociumaka~\cite{KK19} in the MPC model.
Recall that a $\tau$-synchronizing set $S$ of a string~$T$ that does not have any highly periodic substrings is a subset of $[0\dd n-2\tau]$ satisfying two properties.
The first property is \emph{local consistency}: if $T\fragmentco{i}{i+2\tau}=T\fragmentco{j}{j+2\tau}$, then $i \in S$ if and only if $j \in S$.
The second property is \emph{density}: every interval $\fragmentco{i}{i+\tau}$ of $\tau$ positions with $i\in[0\dd n-3\tau+1]$ contains at least one synchronizing position.
Note that the density condition automatically implies that $|S| = \Omega(n / \tau)$ when $\tau\le n/3$.
Our task is to construct a $\tau$-synchronizing set matching this lower bound, that is, a $\tau$-synchronizing set of size $\Oh(n / \tau)$.

Kempa and Kociumaka~\cite{KK19} gave two algorithms for synchronizing set construction: one randomized and one deterministic.
The randomized algorithm assigns to each position $i$ a random identifier $\id(i)$ such that $\id(i) = \id(j)$ if and only if $T\fragmentco{i}{i+\tau} = T\fragmentco{j}{j+\tau}$.
Then, the $\tau$-synchronizing set is defined as the set of positions $i$ for which the minimum identifier among $\fragmentcc{i}{i+\tau}$ is either $\id(i)$ or $\id(i+\tau)$.
The consistency property holds trivially and the density property is easy to verify.
Furthermore, if the identifier function $\id$ is chosen uniformly at random, the bound $|S| = \Oh(n / \tau)$ holds in expectation (as long as no substrings of $T$ are highly periodic).

Adapting this algorithm to the MPC model runs into multiple roadblocks.
First, we cannot choose an identifier function $\id$ so that $\id(i) = \id(j)$ holds if and only if $T\fragmentco{i}{\allowbreak i+\tau} = T\fragmentco{j}{j+\tau}$ because it is hard to identify collisions for far-away positions $i$ and $j$.
Therefore, we relax the requirements on the $\id$ function and allow far-away positions to have the same identifier even if the corresponding substrings do not match.
Another challenge is that the construction above requires many random bits that all machines have to agree on.
We use fingerprinting and \emph{approximately min-wise independent hash functions}~\cite{Indyk01} (see~\cref{lm:min-wise-hash}) to reduce the number of random bits needed so that they can be shared by all the machines.
Finally, the randomized construction of~\cite{KK19} only guarantees that the resulting set is small in expectation.
We run multiple instances of the algorithm in parallel and pick the one with the smallest synchronizing set to achieve the desired size with high probability.

We remark that the randomized construction described above is much easier to understand than the deterministic one presented below.
In the sequential setting, the randomized construction's engineered version produces small synchronizing sets~\cite{DBLP:conf/esa/Dinklage0HKK20}.
Hence, while our deterministic algorithm is unlikely to be efficient in practice, we hope to see parallel or distributed randomized implementations of synchronizing sets in the future.

Let us now sketch the main ideas of our deterministic algorithm.
The deterministic algorithm of~\cite{KK19} can be seen as a careful derandomization of their randomized algorithm: it iteratively assigns values to the identifier function $\id$.
We did not succeed in adapting this algorithm because the process seems to be inherently sequential.

Instead, we draw from a later synchronizing-set construction algorithm of Kociumaka, Radoszewski, Rytter, and Wale\'n~\cite{KRRW24} based on locally consistent parsing.
They iteratively partition the string into larger and larger phrases starting from individual characters of the string.
After a certain number of iterations, the number of phrases drops to $\Oh(n / \tau)$, whereas the lengths of the phrases are bounded by $\tau$.
At this point, the synchronizing set is constructed based on the phrase boundaries. The density property of the $\tau$-synchronizing set follows from the bound on the phrase length.
Furthermore, the decision on how to merge contiguous phrases depends on a constant-size context of neighboring phrases, so the consistency property is also satisfied.

Each parsing step first merges all consecutive runs of equal phrases and then merges some pairs of neighboring distinct phrases.
To this end, we partition all distinct phrases into two groups and merge two neighboring phrases if the first phrase belongs to the first group and the second phrase belongs to the second group.
Note that this process guarantees that a phrase cannot be merged with both its left and right neighbor.
This idea is known as \emph{recompression}~\cite{Jez2015}.

Our task is to maximize the number of phrase pairs that get merged, so the problem can be seen as a variation of the Max-Cut problem, which is NP-hard~\cite{Garey1976} but admits efficient approximate solutions.
The solution to this problem most compatible with the MPC setting considers a certain number of partitions of phrases and picks the best one.
The number of partitions to consider can be chosen to be $n^{o(1)}$, so the machines can compute all partitions, aggregate the cut size for each one of them, and then choose the partition maximizing the cut size.
However, this has to be done on each of $\Theta(\lg \tau)$ parsing levels, which makes the number of partition sequences that need to be considered $n^{\omega(1)}$, preventing the aggregation of results.

We circumvent this issue by combining two different locally consistent parsing approaches.
The first one is deterministic coin tossing~\cite{CV86}.
This approach lets us choose which phrases to merge completely locally, at the cost of increasing the number of neighboring phrases on which this decision is based from constant to $\Theta(\lg^* n)$.
Hence, the total context size in the consistency property of synchronizing sets would become $\Theta(\tau \lg^* n)$ rather than $\Theta(\tau)$.

However, if phrase lengths are bounded by $o(\tau / \lg^* n)$, a context of $\Theta(\lg^* n)$ phrases falls inside an $\Oh(\tau)$-character context window.
Therefore, our final deterministic algorithm works as follows.
First, while phrases are short, we use a purely local deterministic coin-tossing compression procedure.
When the phrase lengths become $\Omega(\tau / \lg^* n)$, we switch to recompression.
As the number of remaining recursion levels at this point is bounded by $\Oh(\lg \lg^* n)$, the machines need to consider only $n^{o(1)}$ partition sequences, and they can efficiently agree on the best such sequence.
This leads to our deterministic MPC algorithm for constructing $\tau$-synchronizing sets in a constant number of communication rounds using $\cO(n)$ total space.
We note that a different way to combine recompression and deterministic coin tossing has already been presented in~\cite{DBLP:conf/cpm/KosolobovS24}.

\section{Preliminaries}\label{sec:primitives}

Let $\lg_b n \coloneqq \log_b \max\set{n, b}$ for all $b \ge 2$ and $n$.
We also write $\lg n$ for $\lg_2 n$.

Let $\fragmentco{\ell}{r} \coloneqq \setof{i \in \mathbb{Z}}{\ell \le i < r}$ and $\fragmentcc{\ell}{r} \coloneqq \setof{i \in \mathbb{Z}}{\ell \le i \le r}$ for arbitrary real values $\ell$ and $r$.
Define $\fragmentoo{\ell}{r}$ and $\fragmentoc{\ell}{r}$ analogously.

For a function $f \colon \Zz \to \Zz$, set $f^{(0)}(n) \coloneqq n$ and let $f^{(c)}(n)$ be the application of $f$ to $n$ repeated $c$ times for $c \in \Zp$.
For a nondecreasing function $f \colon \Zz \to \Zz$ with $f(n) < n$ for all $n \ge 2$, define
\[f^* (n) \coloneqq \min\setof{c \in \Zz}{f^{(c)}(n) \le 1}.\]

\subsection*{Strings}

A \emph{string} is a finite sequence of characters over an alphabet.
(Depending on the context, we use \emph{text} and \emph{pattern} as synonyms of the term string.)
In this work, we consider strings over a totally ordered alphabet $\Sigma$.
We denote the length of a string $T$ by $|T|$.
For any index $i \in [0\dd |T|-1]$, we denote the $i$-th character of $T$ by $T[i]$.
A string of the form $T[i\dd j) = T[i]T[i+1]\cdots T[j-1]$,
where $0 \le i \le j \le |T|$, is called a \emph{fragment} of $T$.
If $T$ is known, we will encode $T[i\dd j)$ in $\Oh(1)$ space as the pair $(i,j)$.
A fragment of the form $T\fragmentco{0}{j}$ is called a \emph{prefix} of $T$, and a fragment of the form $T\fragmentco{i}{|T|}$ is called a \emph{suffix} of $T$.
By $T^R$ we denote the \emph{reverse} of $T$, that is,
\(
T^R = T[|T|-1]\cdots T[1]T[0].
\)
The \emph{concatenation} of two strings $S$ and $T$ is denoted by $ST$ or $S \cdot T$.
An integer $p \in [1\dd |T|]$ is called a \emph{period} of $T$ if
\(
T[0\dd |T|-p) = T[p\dd |T|).
\)
We denote the smallest period of $T$ by $\mathrm{per}(T)$.

Given a string $T$ of length $n$, the \emph{suffix array} of $T$, denoted by $\textsf{SA}[0 \dd n)$, stores a permutation of the indices $\{0, \dots, n-1\}$ such that $T[\textsf{SA}[i] \dd n)$ is the $i$-th lexicographically smallest suffix of~$T$.
The \emph{LCP array} of $T$, denoted by $\textsf{LCP}[0\dd n)$, is defined as follows: it is empty if $n=0$; otherwise $\textsf{LCP}[0]=0$, and for every $i\in[1\dd n)$, \(
\textsf{LCP}[i] = \operatorname{lcp}\bigl(T[\textsf{SA}[i-1]\dd n),\, T[\textsf{SA}[i]\dd n)\bigr),
\)
where $\operatorname{lcp}(X,Y)$ denotes the length of the \emph{longest common prefix} of the strings $X$ and $Y$. The \emph{inverse suffix array} of $T$, denoted by $\textsf{ISA}[0 \dd
n)$, is the inverse permutation of $\textsf{SA}[0 \dd n)$, that is,
$\textsf{ISA}[j]=i$ if and only if $\textsf{SA}[i]=j$. We set $\operatorname{LCE}_T(i,j)\coloneqq\operatorname{lcp}(T[i\dd n),T[j\dd n))$ for all $i,j\in\fragmentcc{0}{n}$, allowing the empty suffix $T[n\dd n)$; in particular, an LCE involving this suffix is zero.

We use the following combinatorial fact about string periods.

\begin{lemma}[Periodicity Lemma, \cite{FW65}]\label{lm:periodicity}
    If two distinct periods $p$ and $q$ of a string $T$ satisfy $p + q - \gcd(p, q) \le |T|$, then $\gcd(p, q)$ is also a period of $T$.
\end{lemma}

\subsection*{MPC Primitives}

\paragraph{Model of computation}

In the \emph{$\Mem$-MPC model}, we fix an integer parameter $\Mem \geq 2$ and design MPC algorithms for a cluster of machines with $\Oh(\Mem)$ memory per machine; the memory is measured in machine words of $\Omega(\log n)$ bits each, where $n$ is the size of the input.
We always assume that an input of size $n$ is initially distributed among
$\cO(\ceil{n/\Mem})$ machines.  An array or string $a\fragmentco{0}{n}$ of constant-size entries
is represented by the pairs $(i,a_i)$, which may be distributed arbitrarily.
Sending each pair $(i,a_i)$ to the $\floor{i/\Mem}$-th of $\ceil{n/\Mem}$
machines allocated to $a$ takes one round, so we may assume that $a$ is stored
in this order.

Our algorithms might use more machines, so, in addition to the
number of communication rounds, we also analyze the space usage.
When we say that an algorithm uses $\cO(\Tot)$ space, where $n \leq \Tot$, we mean that it utilizes $\cO(\ceil{\Tot/ \Mem})$ machines.
We assume that each machine knows its identifier as well as the range of machine identifiers (e.g., $[0 \dd \ceil{\Tot/\Mem})$).
We make no polynomial relation assumption between $\Mem$ and $n$, but factors
polynomial in $\log_\Mem n$ are treated as secondary overheads and are not
optimized.
In the standard setting of $\Mem = n^{1 - \epsilon}$, such factors are constant.
There is no assumption on the communication bandwidth other than the one imposed by the local memory bound: each machine can send and receive messages of total size $\cO(\Mem)$ in each round.

Next, we list some basic MPC primitives we use in our results.

\begin{lemma}[Sorting, \cite{Goodrich99}]\label{lm:simple-sorting}
    There is an algorithm in the $\Mem$-MPC model that, in $\Oh(\lg_\Mem n)$ communication rounds and $\Oh(n)$ space, sorts an array of $n$ constant-sized comparable objects.
\end{lemma}

\begin{lemma}[Prefix Sums]\label{lm:pref-sums}
    Let $\Mem$ and $s$ be positive integers such that $s=\Oh(\Mem^{1-\eta})$ for a fixed constant $\eta\in(0,1)$.
    Consider a semigroup $(\mathcal{S}, \oplus)$ in which every element can be encoded in $\Oh(s)$ space and $\oplus$ for two arbitrary semigroup elements can be computed in $\Oh(\Mem)$ space.
    There is an algorithm in the $\Mem$-MPC model that, in $\Oh(\lg_\Mem n)$ communication rounds and $\Oh(n s + \Mem)$ space, given an array $a\fragmentco{0}{n}$ of semigroup elements, computes an array $b\fragmentco{0}{n}$ satisfying $b_i = \bigoplus_{j \le i} a_j$ for every $i \in \fragmentco{0}{n}$.
\end{lemma}
\begin{proof}
Use the ordered aggregation-tree scan of~\cite{DBLP:conf/isaac/GoodrichSZ11}
with branching factor $d\coloneqq\max\{2,\floor{\Mem/s}\}$: compute subtree products
bottom-up and preceding products top-down.
We store the sums of all children subtrees in every node.
Each node needs
$\Oh(ds)=\Oh(\Mem)$ local space and communicates $\Oh(ds)$ words; the tree has
$\Oh(\lg_d n)=\Oh(\lg_\Mem n)$ levels, and total space usage is $\Oh(ns+\Mem)$.
\end{proof}

As an example, \cref{lm:simple-sorting,lm:pref-sums} allow us to reduce the alphabet size of the input text.
Given a text $T$, sort pairs $(T\position{i}, i)$ lexicographically.
After that, use the prefix sums algorithm to rename the characters used in $T$ into contiguous integers without changing the relative order of characters.
Finally, sort the character pairs by the second coordinate to bring the string back into the original form.
Hence, in our algorithms we may always assume that the alphabet size $|\Sigma|$ is bounded by the input size $n$.

We now show another primitive that allows us to perform parallel computations with intersecting memory requirements.

\begin{lemma}[Routing] \label{lm:routing}
    Let $f(\cdot, \cdot)$ be an arbitrary $\Oh(\Mem)$-space-computable function with constant-sized output.
    There is an algorithm in the $\Mem$-MPC model that in $\Oh(\lg_\Mem n)$ communication rounds and $\Oh(n + \Mem)$ space solves the following problem.
    There is a collection of messages $\{M_j\}_j$ and a collection of queries of the form $(j, k)$ where $j$ is a message index and $k$ is a key.
    Each message and query occupies $\Oh(\Mem)$ space, and the total size of all messages and queries is $\Oh(n)$.
    The task is to compute for every query the value $f(M_j, k)$ and send it to the machine that initially stored the query.
\end{lemma}

\begin{proof}
    A similar procedure is known in the congested clique model \cite[Lemma 9]{CFGGLO22}.
    Use prefix sums (\cref{lm:pref-sums}) to compute for every message $M_j$ the sum $p_j \coloneqq \sum_{i < j} |M_i|$.
    Allocate $\Oh(n / \Mem)$ representative machines and send message $M_j$ to representative machine $\floor{p_j / \Mem}$.
    Note that each representative machine receives messages of total size $\Oh(\Mem)$.
    Say that the messages sent to representative machine $g$ form group $g$, and let $T_g$ be the concatenation of all these messages.
    Apply sorting and prefix sums (\cref{lm:simple-sorting,lm:pref-sums}) on the query headers to compute for every representative machine $g$ the total size $w_g$ of queries in which the messages from group $g$ are required.
    Furthermore, in the same procedure extend each query $(j, k)$ with the group index $g$ that $j$ belongs to.
    Skip groups with no queries. Then, allocate $h_g \coloneqq \ceil{w_g / \Mem}$ helper machines to each remaining representative machine $g$.
    This amounts to $\Oh(n / \Mem)$ helper machines in total.
    Order the queries involving the messages from group $g$ arbitrarily and for every query $(j, k, g)$, compute the sum $s$ of sizes of all queries before $(j, k, g)$ in the order using prefix sums (\cref{lm:pref-sums}).
    Send query $(j, k, g)$ to helper machine $\floor{s / \Mem}$ of group $g$.
    We use prefix sums (\cref{lm:pref-sums}) to compute the indices of the helper machines for each representative machine $g$.
    Every helper machine receives queries of total size $\Oh(\Mem)$.
    Send $T_g$ to all the $h_g$ helper machines and compute answers to all queries.
    Finally, send the answers to the query recipients.

    The only non-trivial part of the algorithm is to send $T_g$ to all the helper machines.
    First, assume that $h_g \le \Mem$.
    In this case, distribute $T_g$ evenly across the helper machines in the first round, and in the second round let the helper machines share their part of $T_g$ with all the other helper machines.
    If $h_g > \Mem$, repeat the above process $\ceil{\lg_\Mem h_g} = \Oh(\lg_\Mem n)$ times to spread $T_g$ exponentially to the helper machines.
\end{proof}

The \emph{previous smaller value} of position $i$ in an array $a$ is the
rightmost $a_j<a_i$ with $j<i$~\cite{BerkmanSV93}.  The next lemma generalizes it: each query asks
for the rightmost entry below a given threshold in a given prefix of $a$.  This
yields all previous smaller values and range minima.

\begin{lemma}\label{lm:generalized-ansv}
    There is an algorithm in the $\Mem$-MPC model that, in
    $\Oh(\lg_\Mem n\cdot\lg_\Mem(n+q))$ communication rounds and
    $\Oh(n+q)$ space, given an integer array $a\fragmentco{0}{n}$ and
    $q$ pairs $(i_k,x_k)$ with $i_k\in\fragmentcc{0}{n}$, computes
    an array $b\fragmentco{0}{q}$ where
    $b_k=\max\setof{j\in\fragmentco{0}{i_k}}{a_j<x_k}$ for all $k$
    (or $-1$ if no such $j$ exists).
\end{lemma}

\begin{proof}
    We develop a recursive procedure whose base case is $n=0$, where
    every answer is $-1$.  For $n>0$, split $a$ into blocks of $\Mem$
    consecutive entries, each stored on a single machine, and consider the array $a'$ of the minima of the
    $\floor{n/\Mem}$ complete blocks.  For each query $(i_k,x_k)$, routing
    (\cref{lm:routing}), with the blocks as messages, finds the rightmost entry
    below $x_k$ in $a\fragmentco{\Mem\floor{i_k/\Mem}}{i_k}$, which lies within
    a single block.  If there is no such entry, the answer lies before block
    $\floor{i_k/\Mem}$.  A block contains an entry below $x_k$ if and only if
    its minimum is below $x_k$, so we process the query
    $(\floor{i_k/\Mem},x_k)$ on $a'$ recursively, returning the rightmost such
    block or $-1$ if there is none.  In a returned block, another application of routing finds
    the rightmost entry below $x_k$.

    The array shrinks by a factor of $\Mem$ at every level, so the recursion
    has depth $\Oh(\lg_\Mem n)$.  We keep the geometrically shrinking arrays
    and one record per query, holding $i_k$, $x_k$, the current answer, and
    the depth at which it was found.  Each level uses $\Oh(n+q)$ routing input
    and $\Oh(\lg_\Mem(n+q))$ rounds, and the arrays and records occupy
    $\Oh(n+q)$ space.
\end{proof}

\begin{lemma}[All Nearest Smaller Values]\label{lm:ansv}
    There is an algorithm in the $\Mem$-MPC model that, in $\Oh(\lg^2_\Mem n)$ communication rounds and $\Oh(n)$ space, given an integer array $a\fragmentco{0}{n}$, computes an array $b\fragmentco{0}{n}$, where $b_i=\max\setof{j\in\fragmentco{0}{i}}{a_j<a_i}$ for all $i$ (or $-1$ if no such $j$ exists).
\end{lemma}

\begin{proof}
    Apply \cref{lm:generalized-ansv} with queries $(i, a_i)$.
\end{proof}

\begin{lemma}[RMQ]\label{lm:rmq}
    There is an algorithm in the $\Mem$-MPC model that, in
    $\Oh(\lg_\Mem n\cdot\lg_\Mem(n+q))$ communication rounds and
    $\Oh(n+q)$ space, given an integer array $a\fragmentco{0}{n}$ and
    $q$ non-empty ranges $\fragmentco{\ell_j}{r_j}\subseteq\fragmentco{0}{n}$,
    computes $\min_{k\in\fragmentco{\ell_j}{r_j}}a_k$ for every $j$.
\end{lemma}
\begin{proof}
Compute the previous
strictly smaller indices $b_i$ of $a$ using \cref{lm:ansv}. Apply
\cref{lm:generalized-ansv} to $b$ with queries $(r_j,\ell_j)$, obtaining
$p_j=\max\setof{i\in\fragmentco{0}{r_j}}{b_i<\ell_j}$. The rightmost minimum position
$m$ in $a\fragmentco{\ell_j}{r_j}$ satisfies $b_m<\ell_j$, while every
$i\in\fragmentoo{m}{r_j}$ satisfies $b_i\ge m\ge\ell_j$.
Thus, $p_j=m$, and routing (\cref{lm:routing}) retrieves $a_{p_j}$.
\end{proof}

\subparagraph{Large object and string sorting} In \cref{sec:sorting}, we adapt a technique of Goodrich~\cite{Goodrich99}, which underlies \cref{lm:simple-sorting} and is based on a procedure for merging $r$ sorted lists ($r$-way merging), to obtain an efficient algorithm for sorting variable-size objects in the $\Mem$-MPC model.
    We work under the assumption that each object is of size $\cO(\sqrt \Mem)$ as this suffices for our purposes.
    Note that if all objects are of size $\Theta(\sqrt{\Mem})$,
    we can directly apply \Cref{lm:simple-sorting} to sort them; intuitively, we can consider each object to be of size $\cO(1)$ and each machine to have $\cO(\sqrt{\Mem})$ space.
    We assume that the given objects are totally ordered and that any two objects can be compared if they are stored on the same machine.

\begin{problem}[\LOS]
    Given a collection $B_0,\ldots,B_{n-1}$ of objects, compute a collection of tuples $(j,i_j,t_j)_{j=0}^{n-1}$, where
    \begin{itemize}
        \item $(i_j)_{j=0}^{n-1}$ is a permutation of $[0\dd n)$ such that $B_{i_0} \le \cdots \le B_{i_{n-1}}$;
        \item $t_j$ is the number of distinct input objects strictly smaller than $B_{i_j}$.
    \end{itemize}
\end{problem}

\begin{remark}
    Given the output of the \LOS problem, we can augment every input object $B_i$ with its rank (the index $j$ such that $i=i_j$) and its name ($t_j$) in $\Oh(\lg_\Mem n)$ rounds (\cref{lm:routing}).
\end{remark}

\begin{restatable}{theorem}{largeobjectsorting}\label{lem:sort_objects}
An instance of the \LOS problem, where the input objects have total size $\Tot$ and the largest object has size $\cO(\sqrt \Mem)$, can be solved in the $\Mem$-MPC model in $(\lg_{\Mem} \Tot)^{\Oh(1)}$ rounds and $\cO(\Tot)$ space.
\end{restatable}

Additionally, we lift the technique underlying \Cref{lem:sort_objects} to sort \emph{strings} of arbitrary length.

\begin{problem}[\AuSS]\label{problem:stringsort}
    Given a collection $S_0,\ldots,S_{n-1}$ of strings, compute a collection of quadruples $(j, i_j, t_j, \ell_j)_{j=0}^{n-1}$, where
    \begin{itemize}
        \item $(i_j)_{j=0}^{n-1}$ is a permutation of $[0\dd n)$ such that $S_{i_0} \le \cdots \le S_{i_{n-1}}$;
        \item $t_j$ is the number of distinct input strings strictly smaller than $S_{i_j}$;
        \item $\ell_0 = 0$ and $\ell_j = \operatorname{lcp}(S_{i_j},S_{i_{j-1}})$ for $j \ge 1$.
    \end{itemize}
\end{problem}

\begin{remark}\label{rem:auss-ranks}
    Given the output of the \AuSS problem, we can augment every input string $S_i$ with its lexicographic rank (the index $j$ such that $i=i_j$) and its lexicographic name ($t_j$) in $\Oh(\lg_\Mem n)$ rounds (\cref{lm:routing}).
\end{remark}

While \cref{rem:auss-ranks} only reroutes a complete output, the following
observation completes an output that lacks the lexicographic names, as obtained by several
algorithms in \cref{sec:sa}.

\begin{observation}\label{obs:lcp-to-names}
    Consider an instance of the \AuSS problem.  There is an algorithm in the
    $\Mem$-MPC model that, in $\Oh(\lg_\Mem n)$ communication rounds and
    $\Oh(n)$ space, given the lengths $|S_i|$ and the output except for the
    lexicographic names $t_j$, computes these names.
\end{observation}
\begin{proof}
    For $j\ge1$, the inequality $\ell_j\le|S_{i_j}|$ holds with equality if and
    only if $S_{i_j}=S_{i_{j-1}}$, as $S_{i_j}$ cannot be a proper prefix of
    $S_{i_{j-1}}\le S_{i_j}$.  Hence, $t_j$ is the number of indices
    $j'\in\fragmentcc{1}{j}$ with $\ell_{j'}<|S_{i_{j'}}|$, so it suffices to
    route the lengths to the ranks (\cref{lm:routing}) and compute prefix sums
    (\cref{lm:pref-sums}).
\end{proof}

\begin{restatable}{theorem}{augmstringsorting}\label{thm:general_string_sorting}
An instance of the \AuSS problem, where the input consists of $n$ strings of total length at most $\Tot$, can be solved in the $\Mem$-MPC model in $(\lg_{\Mem} (n+\Tot))^{\Oh(1)}$ rounds and $\cO(n+\Tot)$ space.
\end{restatable}

\section{Applications}

The suffix array is a fundamental data structure in string processing, serving as the basis for efficient algorithms across a wide variety of tasks.
In this section, we present several applications of our main result.
We first describe each problem and recall how to solve it in the RAM model using suffix arrays, and then show how to implement these classical RAM algorithms in the MPC model.

\subsection{Burrows--Wheeler Transform in MPC}

The \emph{Burrows--Wheeler Transform} (BWT)~\cite{burrows1994block} lists the last characters of the lexicographically sorted cyclic rotations of a string $T$ of length $n$. Together with the \emph{primary index}, which identifies the row containing the original string, it is invertible.
The BWT is one of the most heavily studied transformations in data compression, with numerous applications in text indexing, sequence analysis, and bioinformatics.
Let $s_0,\ldots,s_{n-1}$ be the entries smaller than $n$ in the suffix array of string $TT$, retaining their order. Then,

\[
\textsf{BWT}(T)[j]=T[(s_j-1)\bmod n],\qquad j\in\fragmentco{0}{n}.
\]

The primary index is the $j$ with $s_j=0$; equal rotations may be ordered by their suffixes in $TT$.

Thus, given the suffix array of $TT$, the BWT and primary index can be constructed in $\Oh(n)$ time.

\paragraph{MPC implementation}

\begin{theorem}[BWT in MPC]\label{thm:BWT}
    There is an algorithm in the $\Mem$-MPC model that, given a string $T$ of length $n$ and the suffix array $\textsf{SA}$ of $TT$, computes the Burrows--Wheeler Transform of $T$ and its primary index in $\Oh(\lg_\Mem n)$ communication rounds and $\cO(n)$ total space.
\end{theorem}

\begin{proof}
    For $i<n$, the first $n$ characters of $TT\fragmentco{i}{2n}$ form the cyclic rotation starting at $i$. Distinct rotations are therefore ordered correctly by the suffix array of $TT$. Equal rotations have the same last character, so their tie order does not affect the BWT. Filter $\textsf{SA}$ to entries below $n$, and use prefix sums (\cref{lm:pref-sums}) to number the retained entries. Route $T[(s_j-1)\bmod n]$ using \cref{lm:routing}, and report the index $j$ of the entry $s_j=0$. These operations have the stated bounds.
\end{proof}
Constructing the suffix array of $TT$ uses our main result on a string of length $2n$, preserving the headline round--space bounds.

\subsection{Sparse Suffix Array in MPC}

In the \emph{Sparse Suffix Array} problem, we are given a string $T$ and a subset $P \subseteq \fragmentco{0}{|T|}$ of positions.
The goal is to compute the sparse suffix array $\textsf{SSA}_P$ which represents the lexicographic order of all suffixes starting at positions in $P$.
That is, the restriction of $\textsf{SA}$ in which only positions belonging to $P$ are left.
Furthermore, define the sparse $\textsf{LCP}$ array $\textsf{SLCP}_P$ as follows: $\textsf{SLCP}_P[0] = 0$, and for every $i \in \fragmentco{1}{|P|}$, set \(
\textsf{SLCP}_P[i] = \operatorname{lcp}\bigl(T[\textsf{SSA}_P[i-1]\dd |T|),\, T[\textsf{SSA}_P[i]\dd |T|)\bigr)\).

The problem is trivial when $\textsf{SA}$ of $T$ is given.
It becomes challenging, in the word RAM model, when $|P|=o(|T|)$ and we have only $\cO(|P|)$ space to use.
Under this regime, the problem has been intensively studied~\cite{DBLP:conf/icalp/BilleFGKSV13,DBLP:conf/stacs/IKK14,DBLP:conf/soda/GawrychowskiK17,DBLP:conf/cpm/KosolobovS24,DBLP:journals/siamcomp/BirenzwigeGP25,DBLP:journals/algorithmica/AyadLPV26}.

\paragraph{MPC implementation}

We prove that if the size of $P$ is slightly sublinear in $n$, the sparse suffix array and the sparse $\textsf{LCP}$ array can be computed in $\Oh(n)$ total space and $(\lg_\Mem n)^{\Oh(1)}$ rounds.

\begin{restatable}[Sparse Suffix Sorting in MPC]{theorem}{sparsesa} \label{thm:sparse-sa}
There is a deterministic algorithm in the $\Mem$-MPC model with $\Mem=\Omega(\lg n)$
that, given a text $T$ of length $n$, a set $P\subseteq\fragmentco{0}{n}$ of size
$m\ge1$, and a space ratio $p\in\Zp$, constructs the sparse suffix
array and the sparse LCP array of $T$ and $P$ in
\[
    \alpha(pn,m)\cdot(\lg_\Mem n)^{\Oh(1)}
\]
communication rounds using $\Oh(pn)$ total space.

In particular, if
$m=\Oh(n/\lg^{**\cdots*}n)$ for an arbitrary constant number of stars, the problem
can be solved in $(\lg_\Mem n)^{\Oh(1)}$ communication rounds using $\Oh(n)$ total space.
\end{restatable}

The proof of \cref{thm:sparse-sa} is deferred to \cref{sec:sa}.

\subsection{Batch LCE Queries in MPC}

In the \emph{Batch LCE Queries} problem, we are given a length-$n$ string $T$ and a sequence $(i_j, i'_j)_{j=0}^{b-1}$ of pairs of indices in $\fragmentcc{0}{n}$.
The goal is to compute
\[\operatorname{LCE}_T(i_j, i'_j) \coloneqq \operatorname{lcp}\bigl(T\fragmentco{i_j}{n},\, T\fragmentco{i'_j}{n}\bigr) \]
for every $j \in \fragmentco{0}{b}$.
A query with an endpoint equal to $n$ has answer $0$. We answer such queries directly, so it suffices to consider nonempty batches of queries with endpoints in $\fragmentco{0}{n}$.

We can answer batch LCE queries in $\cO(n + b)$ time.
To achieve this, we proceed as follows.
We compute the sparse suffix array $\textsf{SSA}_X$ and the sparse LCP array $\textsf{SLCP}_X$ of $T$ where $X$ is the set of distinct positions appearing in the queries.
From $\textsf{SSA}_X$, we compute the inverse suffix array $\textsf{ISSA}_X$ of $T$.
We then construct an $\mathrm{RMQ}$ data
structure supporting $\cO(1)$-time queries over $\textsf{SLCP}_X$ in $\cO(n)$ time~\cite{DBLP:conf/latin/BenderF00}. For any two distinct endpoints, we can compute
\[
\operatorname{LCE}_T(i_j,i'_j)=\min\{\textsf{SLCP}_X[k] : \min\{\textsf{ISSA}_X[i_j],\textsf{ISSA}_X[i'_j]\} < k \leq \max\{\textsf{ISSA}_X[i_j],\textsf{ISSA}_X[i'_j]\}\}
\]
in $\cO(1)$ time~\cite{DBLP:journals/tcs/LandauV86}.

\paragraph{MPC implementation}

\begin{theorem}[Batch LCE Queries in MPC] \label{thm:batch-lce}
    Let $T$ be a string of length $n$, and let $(i_j,i'_j)_{j=0}^{b-1}$ be a nonempty batch of LCE queries with endpoints in $\fragmentco{0}{n}$.
    Let $X\subseteq\fragmentco{0}{n}$ be the set of distinct positions appearing in the queries, and set $m \coloneqq |X|\le 2b$.
    For every parameter $p\in \Zp$, there is an algorithm that answers all LCE queries in $\Oh(np + b)$ space and
    \[
        \alpha(pn,m)
        \cdot
        (\lg_\Mem (n + b))^{\Oh(1)}
    \]
    communication rounds in the $\Mem$-MPC model with $\Mem = \Omega(\lg n)$.

    In particular, if $b = \Oh(n / \lg^{**\cdots*} n)$ for an arbitrary constant number of stars, the problem can be solved in $\Oh(n)$ space and $(\lg_\Mem n)^{\Oh(1)}$ communication rounds.
\end{theorem}

\begin{proof}
    Apply sorting and prefix sums (\cref{lm:simple-sorting,lm:pref-sums}) over the list of query positions to construct $X$.
    Build a sparse suffix array and a sparse LCP array for string $T$ and position set $P \gets X$ with parameter $p$ using \cref{thm:sparse-sa}.
    Compute $\textsf{ISSA}_X$ using sorting (\cref{lm:simple-sorting}).
    Answer each self-query $i_j=i'_j$ directly by $n-i_j$. For every other query, let $r<r'$ be its two sparse suffix ranks and request the minimum of $\textsf{SLCP}_X$ over the nonempty range $\fragmentco{r+1}{r'+1}$. Apply \cref{lm:rmq} to this single batch of at most $b$ ranges over $m$ array entries. Its $\Oh(m+b)$ space and $\Oh(\lg_\Mem m\cdot\lg_\Mem(m+b))$ rounds are within the stated bounds.
\end{proof}

\subsection{Suffix Tree in MPC}

\newcommand{\T}{\mathcal{T}}

The \emph{suffix tree} $\T$ of a length-$n$ string $T$ is a compacted
trie of all suffixes of $T$~\cite{DBLP:conf/focs/Weiner73,DBLP:journals/jacm/Farach-ColtonFM00}.
Each edge $e$ of the tree is represented by a fragment $T\fragmentco{\ell_e}{r_e}$ of $T$.
(The edge does not store the fragment explicitly. Rather, it stores the endpoints $\ell_e$ and $r_e$ of the fragment.)
Each node $v$ of $\T$ can be associated with a string $S_v$ obtained by concatenating the fragments of edges on the path from the root $r$ of the tree to $v$.
Each $S_v$ is a fragment of $T$, and for each suffix $T\fragmentco{i}{n}$ of $T$, there is a node $v$ with $S_v = T\fragmentco{i}{n}$.
Furthermore, if $S_v$ is not a suffix of $T$, then the outdegree of $v$ is at least $2$.
It is easy to see that $\T$ has at most $2n$ nodes.

Iterating over the $\textsf{SA}$ and the $\textsf{LCP}$ arrays from left to right can be seen as a traversal of the suffix tree.
Each suffix represents some terminal node of the tree, while each $\textsf{LCP}$ value represents the string depth of the lowest common ancestor of two adjacent $\textsf{SA}$ suffixes.

Given a suffix array $\textsf{SA}$ and the $\textsf{LCP}$ array of $T$, the suffix tree of $T$ can be constructed in $\cO(n)$ time~\cite{DBLP:conf/cpm/KasaiLAAP01}.
Its nodes correspond to the LCP intervals of~\cite{DBLP:journals/jda/AbouelhodaKO04}, and the parent of each node is found using nearest smaller values; the interleaved array below follows~\cite{ShunB14}.
Create an array $\textsf{DPT}$ by interleaving the values of $\textsf{LCP}$ and the lengths of suffixes in $\textsf{SA}$.
For each $i \in \fragmentco{0}{n}$, let
\[\textsf{DPT}[2i] \coloneqq \textsf{LCP}[i]\]
and
\[\textsf{DPT}[2i + 1] \coloneqq n - \textsf{SA}[i].\]
Furthermore, set $\textsf{DPT}[2n] = 0$.

Array $\textsf{DPT}$ represents the depths of nodes during the traversal of the suffix tree.
Each node is visited at least once but some nodes may be visited multiple times.
To get rid of repetitions, we compute the set $B$ of \emph{interesting indices} defined as
\[B \coloneqq \set{0} \cup \setof{i \in \fragmentco{1}{2n}}{\textsf{DPT}[i] \neq \textsf{DPT}[\max \setof{j \in \fragmentco{0}{i}}{\textsf{DPT}[j] \le \textsf{DPT}[i]}]}.\]

The set $B$ represents the first visit of every tree node.
We now compute for each index $i \in \fragmentcc{0}{2n}$ the representative index $\textsf{REP}[i] \le i$ from set $B$.
We have $\textsf{REP}[i] \in B$ and $\min\setof{\textsf{DPT}[j]}{j \in \fragmentcc{\textsf{REP}[i]}{i}} = \textsf{DPT}[\textsf{REP}[i]] = \textsf{DPT}[i]$.
These conditions uniquely define $\textsf{REP}[i]$.

Furthermore, for each $i \in B \cap \fragmentco{1}{2n}$ compute
\[\textsf{PRV}[i] \coloneqq \textsf{REP}[\max \setof{j \in \fragmentco{0}{i}}{\textsf{DPT}[j] < \textsf{DPT}[i]}],\]
and
\[\textsf{NXT}[i] \coloneqq \textsf{REP}[\min \setof{j \in \fragmentcc{i + 1}{2n}}{\textsf{DPT}[j] < \textsf{DPT}[i]}].\]

For each $i \in B$, create a node $v_i$.
Node $v_0$ is the root, while for each remaining $i \in B \setminus \set{0}$, set its parent $p_i$ as
\[p_i \coloneqq \arg \max \setof{\textsf{DPT}[j]}{j \in \set{\textsf{PRV}[i], \textsf{NXT}[i]}}.\]
Add an edge from $v_{p_i}$ to $v_i$ with fragment $T\fragmentco{\textsf{SA}[\floor{i / 2}] + \textsf{DPT}[p_i]}{\textsf{SA}[\floor{i / 2}] + \textsf{DPT}[i]}$.

\paragraph{MPC implementation}

Gilbert, Hajiaghayi, Saleh, and Seddighin~\cite[Theorem~2.3]{DBLP:conf/spaa/GilbertHSS23} construct the suffix tree directly, with high probability, using superlinear total space. Gilbert~\cite[Corollary~6.11.5]{Gilbert2025} converts the suffix array and the LCP array into the suffix tree in $\Oh(1)$ rounds and $\Oh(n)$ total space when $\Mem\ge\sqrt{n}$; the following theorem extends this conversion to every~$\Mem$.

\begin{theorem}[Suffix Tree in MPC] \label{thm:suffix-tree}
    There is an algorithm in the $\Mem$-MPC model that, given a string $T$ of length $n$, the suffix array $\textsf{SA}$ of $T$, and the LCP array $\textsf{LCP}$ of $T$, computes the suffix tree of $T$ in $\Oh(\lg^2_\Mem n)$ communication rounds and $\cO(n)$ total space.
\end{theorem}

\begin{proof}
    First, use sorting (\cref{lm:simple-sorting}) to build array $\textsf{DPT}$.
    For every $i\in\fragmentco{1}{2n}$, let $\textsf{L}[i]$ and $\textsf{R}[i]$ be the nearest indices of smaller depth on the left and on the right of $i$, and let $\textsf{L}_{\le}[i]$ be the last index before $i$ of depth at most $\textsf{DPT}[i]$.
    Compute them using \cref{lm:generalized-ansv} on $\textsf{DPT}$ and on its reversal.
    Then, the indicator value $\textsf{A}[i]$ deciding whether $i\in B$ equals $1$ exactly when $\textsf{L}_{\le}[i]=\textsf{L}[i]$.
    Sort all tuples $(\textsf{DPT}[i], i, \textsf{A}[i])$ lexicographically.
    Use the prefix scan of \cref{lm:pref-sums} to compute array $\textsf{REP}$.
    For $i\in B\setminus\set{0}$, retrieve $\textsf{PRV}[i]=\textsf{REP}[\textsf{L}[i]]$ and $\textsf{NXT}[i]=\textsf{REP}[\textsf{R}[i]]$, together with their depths $\textsf{DPT}[\textsf{L}[i]]$ and $\textsf{DPT}[\textsf{R}[i]]$, using \cref{lm:routing}.
    Compute the parent array $p$ and the edge fragments.
    Use sorting again to index the tree nodes using contiguous labels.
    Finally, sort the array $(p_i, i)$ to obtain the sorted edge list of the suffix tree and convert it into an adjacency list.
    The calls to \cref{lm:generalized-ansv} take $\Oh(\lg^2_\Mem n)$ rounds, and sorting, prefix sums, and routing take $\Oh(\lg_\Mem n)$ rounds each. Every step uses $\Oh(n)$ space.
\end{proof}

\subsection{Lempel--Ziv Factorization in MPC}

The \emph{Lempel--Ziv factorization} (LZ77)~\cite{DBLP:journals/tit/ZivL77} is a fundamental problem in string
processing. It asks us to greedily partition a string $T$ of length $n$
from left to right into blocks, called \emph{phrases}, so that each phrase is
either the leftmost occurrence of a single letter or the longest prefix of the
unprocessed suffix that has another occurrence earlier in $T$. The central
notion used for achieving this partitioning is the \emph{longest previous factor} (\textsc{LPF}). The
\textsc{LPF} at position $i$ in $T$ is a pair $(p_i,\ell_i)$ such that
$p_i<i$, $T[p_i \dd p_i+\ell_i)=T[i \dd i+\ell_i)$, and $\ell_i>0$ is
maximized. If $T[i]$ is the leftmost occurrence of a symbol in $T$, then such a
pair is not defined. In this case, we set $\ell_i=0$ and let the phrase consist
of only $T[i]$. We call a factor $(p_i,\ell_i)$ \emph{normal} if
$\ell_i>0$ and \emph{special} otherwise. We write $\textsf{LPF}[i]\coloneqq\ell_i$.
From the LPF information, we can immediately derive the LZ77 factorization of $T$.

Given the suffix array $\textsf{SA}$ of $T$,
we can compute the LPF pairs in $\cO(n)$ time~\cite{DBLP:conf/iwoca/CrochemoreIIKRW09,DBLP:conf/dcc/CrochemoreIS08,DBLP:journals/mics/ChenPS08}.
To achieve this, we proceed as follows.
We compute the inverse suffix array $\textsf{ISA}$ of $T$ in $\cO(n)$ time.
From $\textsf{SA}$, we compute the
$\textsf{LCP}$ array of $T$ in $\cO(n)$ time~\cite{DBLP:conf/cpm/KasaiLAAP01}, and construct an $\mathrm{RMQ}$ data
structure over it in $\cO(n)$ time, which supports $\cO(1)$-time queries~\cite{DBLP:conf/latin/BenderF00}. For $i\ne j$, we can compute
\[
\operatorname{LCE}_T(i,j)=\min\{\textsf{LCP}[k] : \min\{\textsf{ISA}[i],\textsf{ISA}[j]\} < k \leq \max\{\textsf{ISA}[i],\textsf{ISA}[j]\}\}
\]
in $\cO(1)$ time~\cite{DBLP:journals/tcs/LandauV86}.

The \textsc{LPF} pairs are then computed using next and previous smaller values defined as
\[
\textsf{NSV}_{\mathrm{lex}}[i] = \min \setof{j \in [i+1 \dd n-1]}{\textsf{SA}[j] < \textsf{SA}[i]},
\]
\[
\textsf{PSV}_{\mathrm{lex}}[i] = \max \setof{j \in [0 \dd i-1]}{\textsf{SA}[j] < \textsf{SA}[i]}.
\]
If the set on the right-hand side is empty, we set the value to $\bot$. All of the above values can be computed in $\cO(n)$ time using a monotonic stack. Further, assuming $\textsf{SA}[\bot]=\bot$, we set
\[
\textsf{NSV}_{\mathrm{text}}[i] \coloneqq \textsf{SA}[\textsf{NSV}_{\mathrm{lex}}[\textsf{ISA}[i]]],
\]
\[
\textsf{PSV}_{\mathrm{text}}[i] \coloneqq \textsf{SA}[\textsf{PSV}_{\mathrm{lex}}[\textsf{ISA}[i]]].
\]
Thus, $\textsf{PSV}_{\mathrm{text}}[i]$ and $\textsf{NSV}_{\mathrm{text}}[i]$ are the starting positions of the lexicographic predecessor and successor of $T\fragmentco{i}{n}$ among the suffixes starting before $i$ (or $\bot$ if there is none), so if $(p_i,\ell_i)$ is a normal factor, then at least one of them can serve as $p_i$.
To choose between the two candidates, and to determine $\ell_i$, we
compute
\[
\operatorname{LCE}_T\bigl(i,\textsf{NSV}_{\mathrm{text}}[i]\bigr)
\quad\text{and}\quad
\operatorname{LCE}_T\bigl(i,\textsf{PSV}_{\mathrm{text}}[i]\bigr),
\]
only for valid candidates. An absent candidate has length zero. Choose the larger length, retaining its source when positive; if both lengths are zero, the factor is special. Thus, given $\textsf{SA}$ of $T$, the LZ77 factorization of $T$ can be computed in $\Oh(n)$ time.

\paragraph{MPC implementation}

\begin{theorem}[LZ77 in MPC]\label{thm:LZ77}
    Consider positive integers $\Mem$ and $n$ such that $\Mem \ge n^{1/2 + \delta}$ for some parameter $\delta \in (0,1)$.
    There is an algorithm in the $\Mem$-MPC model that, given a string $T$ of length $n$, the suffix array $\textsf{SA}$ of $T$, and the $\textsf{LCP}$ array of $T$, computes the LZ77 factorization of $T$ in $\Oh(\delta^{-1})$ communication rounds and $\Oh(n)$ space.
\end{theorem}

\begin{proof}
    Compute $\textsf{ISA}$ using sorting (\cref{lm:simple-sorting}).
    Use \cref{lm:ansv} on $\textsf{SA}$ and on its reversal to compute arrays $\textsf{NSV}_{\mathrm{lex}}$ and $\textsf{PSV}_{\mathrm{lex}}$.
    Route valid suffix-array ranks to compute $\textsf{NSV}_{\mathrm{text}}$ and $\textsf{PSV}_{\mathrm{text}}$.
    Use \cref{lm:rmq} on the $\textsf{LCP}$ array for the at most $2n$ valid candidate queries. Retain a source for each positive LPF.
    In the rest of the proof, we redefine $\ell_i \coloneqq \max\set{\textsf{LPF}[i], 1}$ for each $i \in \fragmentco{0}{n}$; this is the length of a phrase starting at $i$.
    Consider a directed tree on indices $i \in \fragmentcc{0}{n}$ with arcs $i \to i + \ell_i$ for $i \in \fragmentco{0}{n}$.
    Computing the LZ77 factorization of $T$ is essentially finding all arcs on the $0\to n$ path in the tree.
    Distribute the array $\ell$ between the first $\ceil{n / \Mem}$ machines in contiguous blocks.
    That is, send $\ell_i$ to machine $\floor{i / \Mem}$ for each $i \in \fragmentco{0}{n}$.
    We say that machine $j$ \emph{is responsible} for fragment $\fragmentco{j\Mem}{(j+1)\Mem}$.
    Computing paths that stay within a single machine is a trivial task.
    The challenge lies in handling arcs that cross the boundary positions of the form $j \Mem$ between machines.
    The following structural lemma helps us handle such arcs.
    For a position $t \in \fragmentcc{0}{n}$, let $C_t \coloneqq \setof{i + \ell_i}{i < t \le i + \ell_i}$ be the set of right endpoints of all arcs crossing $t$.

    \begin{claim*}
        For every $t \in \fragmentcc{0}{n}$, we have $|C_t| = \Oh(\sqrt n)$.
    \end{claim*}

    \begin{claimproof}
        The proof is inspired by \cite[Lemma 15]{BCR24}.
        Consider all arcs $i \to i + \ell_i$ crossing position $t$.
        Let $k \coloneqq \ceil{\sqrt n}$. If $t<k$, at most $t<k$ arcs cross $t$, so assume $t\ge k$.
        Positions $i$ satisfying $t - k \le i < t$ contribute at most $k$ to the size of~$C_t$.
        We now focus on positions $i \in \fragmentco{0}{t - k}$ with $i + \ell_i \ge t$.
        We call the corresponding positions $i + \ell_i$ \emph{interesting}.
        For each such arc, choose a previous occurrence $s<i$ of its factor and put $d=s-i<0$; this is possible since $\ell_i> k\ge1$. A fixed shift $d$ determines at most one interesting endpoint. Indeed, if two endpoints $e<e'$ had the same shift, maximality of the match ending at $e$ would give $T[e]\ne T[e+d]$, whereas the match ending at $e'$ covers $e$ and gives equality. Both positions exist since $e<e'\le n$ and $e+d\ge0$. Consequently, an aligned occurrence at $u+d$ of any common fragment beginning at $u$ determines at most one interesting endpoint. We use this injection in each occurrence count below.
        We split the proof into two cases depending on the period of $S \coloneqq T\fragmentco{t-k}{t}$.

        First, assume that $\per(S) > k / 2$.
        By the definition of $\textsf{LPF}$, there is a position $s \in \fragmentco{0}{i}$ satisfying $\operatorname{LCE}_T(i, s) = \ell_i$.
        In particular, each interesting position $i + \ell_i$ has a substring $T\fragmentco{t + s - i - k}{t + s - i} = S$ associated with it.
        Two occurrences of $S$ in $T$ are at least $\per(S) > k / 2$ symbols apart, so the number of interesting positions is bounded by $\Oh(n / k)$.

        Now, assume that $\per(S) \le k / 2$.
        Consider the maximal extension $T\fragmentco{a}{b}$ of $T\fragmentco{t-k}{t}$ with period  $\per(S)$.
        For $i < a$, each interesting position $i+\ell_i$ is associated with a substring equal to $T\fragmentco{a-1}{t}$.
        We have $\per(T\fragmentco{a-1}{t}) > k / 2$ due to the Periodicity Lemma (\cref{lm:periodicity}).
        To see this, put $p=\per(S)$. A period $q\le k/2$ of $T\fragmentco{a-1}{t}$ would give period $\gcd(p,q)$ to $T\fragmentco{a}{t}$, whose length is at least $k$. Its suffix $S$ has least period $p$, so $p\mid q$. Then, $T[a-1]=T[a-1+q]=T[a-1+p]$, contradicting the maximality of $a$.
        Similarly to the case of $\per(S) > k / 2$, we conclude that there are $\Oh(n / k)$ interesting positions.
        The case $i + \ell_i > b$ is analogous. When $b<n$, use the common fragment $T\fragmentco{t-k}{b+1}$, which likewise has period greater than $k/2$, and the same injection.
        Finally, assume that $a \le i \le t - k$ and $t \le i + \ell_i \le b$ hold.
        If $i + \ell_i < b$ and $i \ge a + \per(S)$, then $\operatorname{LCE}_T(i, i - \per(S)) > \ell_i$ contradicting the definition of $\textsf{LPF}[i]$.
        Therefore, either $i + \ell_i = b$ or $i \in \fragmentco{a}{a + \per(S)}$ holds.
        Regardless, there are $\Oh(\per(S)) = \Oh(k)$ interesting positions.

        Putting all the cases together, we prove $|C_t| = \Oh(k + n / k) = \Oh(\sqrt n)$.
    \end{claimproof}

    We now use the above claim to find all the arcs on the $0 \to n$ path in the aforementioned directed tree.
    If $n\le\Mem$, compute the path locally; otherwise $n>\Mem$. Group arcs by their endpoint and compute the tag $s(e)=\min\{i:i+\ell_i=e\}$, taking $s(e)=+\infty$ when there is no such arc. Sorting and segmented minima suffice.
    For an interval $I = \fragmentco{a}{b} \subseteq \fragmentco{0}{n}$ let $C_I \coloneqq (C_a \cap I) \cup \set{a}$.
    Furthermore, define a function $\Phi_I \colon C_I \to \fragmentcc{b}{n}$, where $\Phi_I(i)$ is the first index $j \ge b$ we encounter if we start from $i$ and follow the arcs of the tree.
    Note that $\Phi_I$ can be stored in $\Oh(\sqrt n)$ words due to the claim above.
    Equivalently, $C_I=\{a\}\cup\{e\in I:s(e)<a\}$. Retain the true tag $s(e)$ with every entry, including an artificially inserted interval start.
    Our goal is to compute $\Phi_I$ for a hierarchical partitioning of $\fragmentco{0}{n}$ into segments $I$.

    On the $h$-th level of the hierarchy, $\fragmentco{0}{n}$ is partitioned into segments of length $L_h \coloneqq \alpha^h \Mem$ each where $\alpha \coloneqq \ceil{\Mem / \sqrt n}$. The final segment may be shorter, and $\alpha\ge2$.
    Start with level $0$.
    First, send each distinct endpoint $e<n$, with its tag $s(e)$, only to the machine responsible for its containing segment $I=\fragmentco{a}{b}$. Retain it exactly when $s(e)<a$ and insert the entry $a$. This computes all $C_I$ without replicating an arc at the intermediate boundaries it crosses.
    Having computed $C_I$ for every segment $I$ of the partition, computing $\Phi_I$ is a purely local task.

    On the $h$-th level for $h > 0$, allocate one machine for each interval $I$ of the partition.
    Send $C_J$ and $\Phi_J$ from all subintervals $J$ of $I$ from the $(h-1)$-st level and combine them to compute $C_I$ and~$\Phi_I$.
    Recover $C_I$ by retaining entries $e=a$ or $s(e)<a$; every such endpoint is present in its containing child's entry set. Evaluate $\Phi_I$ by following the exit maps of successive children. A child exit inside $I$ belongs to the next visited child's entry set, since it is an actual arc endpoint entering that child from the left. Compute one value at a time, storing only the maps and current vertex.
    Note that storing all $C_J$ and $\Phi_J$ takes $\Oh(\alpha \sqrt n) = \Oh(\Mem)$ space.

    Stop the hierarchy when $L_h \ge n$.
    At this point, $C_I = \set{0}$ and $\Phi_I(0) = n$.
    It remains to backtrack the path $0 \to n$ down the hierarchy to compute all the arcs on the path.
    Retain the maps and each parent's child maps. Activate the root at zero. Each activated parent follows its child maps and sends the corresponding entry to each visited child. The path is increasing, so each child is activated at most once. At level zero, follow local arcs until leaving the segment and report their phrase starts, lengths, and retained LPF sources; prefix sums put the output in text order.

    Retain one machine per interval throughout construction and traceback. The number of intervals over all levels is $\Oh(n/\Mem)$, since their counts decrease geometrically. Each machine stores and exchanges $\Oh(\Mem)$ words, so the total space is $\Oh(n)$ and one level of either traversal takes a constant number of rounds.

    We now analyze the number of communication rounds.
    Computing $\textsf{LPF}$ takes $\Oh(\lg^2_\Mem n) = \Oh(1)$ communication rounds.
    After that, there are $\Oh(\lg_\alpha (n / \Mem)) = \Oh(1 / \delta)$ hierarchy levels, each taking a constant number of communication rounds.
\end{proof}

\subsection{Longest Common Substring in MPC}

In the \emph{Longest Common Substring} problem, we are given two strings
$S=S[0\dd |S|)$ and $T=T[0\dd |T|)$, each of length at most $n$, and the goal is
to locate a longest string that occurs as a substring of both $S$ and~$T$.
Given the suffix array $\textsf{SA}$ and the $\textsf{LCP}$ array of the
string $U\coloneqq S\$T$, where $\$$ is a sentinel symbol that is lexicographically smaller than every alphabet symbol,
we can solve this problem in $\Oh(n)$ time as follows~\cite{DBLP:conf/focs/Weiner73}.

Scan $\textsf{SA}$ and $\textsf{LCP}$ from left to right and consider every adjacent pair of suffixes.
Initialize $\ell=0$. Maintain the maximum value seen so far and a corresponding starting position. More precisely,
for each $1 \leq i < |U|$, check whether $\textsf{SA}[i-1]$ and $\textsf{SA}[i]$ belong to different input strings. If so, and if $\textsf{LCP}[i] > \ell$, set $\ell \coloneqq \textsf{LCP}[i]$ and record $\textsf{SA}[i-1]$ as a witness position. After the scan, return the recorded substring if $\ell>0$ and the empty string otherwise. This also covers empty input strings.

\paragraph{MPC implementation} The following result was recently shown.

\begin{proposition}[{\cite[Theorem~3.4]{DBLP:conf/spaa/GilbertHSS23}}]
For every $\epsilon\in(0,0.5]$, there is a randomized MPC algorithm that, given two strings $S$ and $T$ of length at most $n$, computes a longest common substring in $\Oh(1)$ communication rounds using $\widetilde{\Oh}(n^{1-\epsilon})$ local memory and $\widetilde{\Oh}(n^{1+\epsilon})$ total space. The algorithm succeeds with high probability.
\end{proposition}

We improve on this result by presenting a fully scalable deterministic algorithm.

\begin{theorem}[Longest Common Substring in MPC]\label{thm:lcs}
    There is an algorithm in the $\Mem$-MPC model that, given two strings $S$ and $T$ of length at most $n$ each and the suffix array $\textsf{SA}$ and the $\textsf{LCP}$ array of $S\$T$, computes a longest common substring of $S$ and $T$ in $\Oh(\lg_\Mem n)$ communication rounds and $\cO(n)$ total space.
\end{theorem}

\begin{proof}
    Use prefix sums (\cref{lm:pref-sums}) to compute the maximum $\textsf{LCP}[i]$ and the underlying position $i$ among all positions $i$ such that $\textsf{SA}[i-1]$ and $\textsf{SA}[i]$ belong to different input strings.
    Include a default candidate of length zero representing the empty string. Return this witness if no positive candidate exists.
\end{proof}

\subsection{Palindromes in MPC}

A string $S$ is called a \emph{palindrome} if $S = S^R$.
Given a string $T$ of length $n$, $T[i \dd j]$ is a \emph{palindromic substring} if $T[i \dd j] = (T[i \dd j])^R$. The number \(\frac{i+j}{2}\) is called the center of \(T[i \dd j]\). A palindromic substring $T[i \dd j]$ is called \emph{maximal} if it cannot be extended by one character on both sides while remaining a palindrome; that is, either $i=0$ or $j=n-1$ or $T[i-1] \neq T[j+1]$. In the \emph{Maximal Palindromes} problem, we are given a string $T$ of length
$n$, and the goal is to compute all maximal
palindromic substrings of $T$.
Given the suffix array and the LCP array of the
string $X \coloneqq T\$T^R$, where $\$$ is a symbol that does not occur in $T$, we can solve the problem using $\operatorname{LCE}$ queries in $\Oh(n)$ time as follows~\cite{DBLP:books/cu/Gusfield1997}.
Computing the maximal palindrome of any center $c$ in $T$
reduces to asking $\operatorname{LCE}_X(c, 2n-c)$ for odd-length palindromes
and $\operatorname{LCE}_X(\lceil c \rceil, 2n + 1-\lceil c \rceil)$ for even-length palindromes.

\paragraph{MPC implementation} The following result was recently shown.

\begin{proposition}[\cite{Pissis2026}]\label{th:pals-pissis}
Consider positive integers $\Mem$ and $n$ such that $\Mem \ge \sqrt{n}$.
There is a randomized algorithm in the $\Mem$-MPC model that, given a string of length $n$, computes all maximal palindromes in $\cO(1)$ communication rounds and $\Oh(n)$ total space. The algorithm succeeds with high probability.
\end{proposition}

We improve on this result by presenting a fully scalable deterministic algorithm. To this end, we restate the algorithm of~\cite[Section~3]{Pissis2026} as a reduction to batches of LCE queries for $\Mem\ge2$.

\begin{lemma}[Reduction of maximal palindromes to LCE batches~\cite{Pissis2026}]\label{lm:pal-reduction}
For $\Mem\ge2$, all maximal palindromes of a length-$n$ string $T$ can be computed using $\Oh(n)$ space, $\Oh(\lg_\Mem n)$ rounds for routing, local computation, and a constant number of adaptive batches of $\Oh(n/\Mem)$ LCE queries on $X=T\$T^R$.
\end{lemma}
\begin{proof}

We follow the algorithm of~\cite[Section~3]{Pissis2026} with block length $B=\Mem$; constant factors in local space are absorbed into the MPC memory bound. If $n\le8B$, solve the problem locally. Otherwise, assign centers $c<3B$ and $c\ge n-3B$ to machines holding the first and last $6B$ symbols. Their palindromes are contained in these fragments. Assign every other center $c$ to the window $F=T\fragmentco{a}{a+4B}$, where $a=(\lfloor c/B\rfloor-1)B$. This window lies within $T$, and $c$ lies in its second block. There are $\Oh(n/B)$ windows, with constant replication of each character.

Compute each window's maximal palindromes locally~\cite{DBLP:journals/jacm/Manacher75}. For a center in its second block, a local palindrome not reaching the left edge is already globally maximal. For the remaining palindromes, apply \cite[Lemma~3.2]{Pissis2026}: its local statement allows arbitrary positive block length and uses $\Oh(|F|)$ space and at most three LCE queries. Its proof issues two extension queries followed, if needed, by one dependent radius query; a window with only one relevant prefix needs just its radius query. Thus, all windows can be processed in two adaptive batches of $\Oh(n/\Mem)$ queries.

In the periodic case, for a window starting at $a$ and the period $p$ defined there, the periodic fragment is $T\fragmentco{L}{E}$, where
\[
 L=a-\operatorname{lcp}\big((T\fragmentco{0}{a})^R,(T\fragmentco{0}{a+p})^R\big)
 \quad\text{and}\quad
 E=a+p+\operatorname{lcp}(T\fragmentco{a}{n},T\fragmentco{a+p}{n}).
\]
Implement the queries on $X=T\$T^R$: the two extension queries are $\operatorname{LCE}_X(2n+1-a-p,\,2n+1-a)$ and $\operatorname{LCE}_X(a,\,a+p)$, and the radius queries use the odd/even positions given above. Since $a\ge 2B$ and $a+p<n$, all these positions lie in $X$. The two positions of each query are distinct and $\$$ occurs once in $X$, so no query extends past the separator or the end of $X$, that is, past an end of $T$.

Route the windows and return each batch's answers using \cref{lm:routing}, in $\Oh(\lg_\Mem n)$ rounds and $\Oh(n)$ space. Keep only the centers assigned to each owner. Local storage, query records, and output have total size $\Oh(n)$.
\end{proof}

\begin{theorem}[Maximal Palindromes in MPC]\label{thm:pals}
    There is an algorithm in the $\Mem$-MPC model with $\Mem = \Omega(\lg n)$ that, given a string $T$ of length $n$, computes all maximal palindromes of $T$ in $(\lg_\Mem n)^{\Oh(1)}$ communication rounds and $\Oh(n)$ total space.
\end{theorem}

\begin{proof}
Apply \cref{lm:pal-reduction}. Answer its constant number of adaptive batches using \cref{thm:batch-lce} with $p=1$. Each batch has $\Oh(n/\Mem)=\Oh(n/\lg n)$ queries on a string of length $\Oh(n)$, so its round complexity is $(\lg_\Mem n)^{\Oh(1)}$ and its total space is $\Oh(n)$. The local computations and routing preserve these bounds.
\end{proof}

In \Cref{sec:pals}, we provide a simple, fully scalable, randomized solution that uses $(\lg_\Mem n)^{\Oh(1)}$ communication rounds and $\Oh(n)$ total space (without relying on \cref{thm:batch-lce}).

\subsection{Pattern Matching in MPC}

In the classical \emph{Pattern Matching} problem~\cite{DBLP:journals/siamcomp/KnuthMP77}, we are given a text $T$ of length $n$
and a nonempty pattern $P$ of length $m$, and the goal is to report all
positions $i$ such that $T\fragmentco{i}{i+m}=P$.

The following results were recently shown in the MPC setting.

\begin{proposition}[\cite{DBLP:conf/spaa/HajiaghayiSSS21}]
Consider positive integers $\Mem$ and $n$ such that $\Mem \ge \sqrt{n}$.
There is a randomized algorithm in the $\Mem$-MPC model that, given a string $T$ of length $n$ and a string $P$ of length $m$,
computes all occurrences of $P$ in $T$ in $\cO(1)$ communication rounds and $\Oh(n)$ total space. The algorithm succeeds with high probability.
\end{proposition}

\begin{proposition}[\cite{DBLP:conf/cpm/0001K25}]
Consider positive integers $\Mem$ and $n$ such that $\Mem \ge \sqrt{n}$.
There is a deterministic algorithm in the $\Mem$-MPC model that, given a string $T$ of length $n$ and a string $P$ of length $m$,
computes all occurrences of $P$ in $T$ in $\cO(1)$ communication rounds and $\Oh(n)$ total space.
\end{proposition}

We present a fully scalable deterministic algorithm for this problem.

\begin{theorem}[Pattern Matching in MPC]\label{thm:single-pattern-matching}
    There is an algorithm in the $\Mem$-MPC model with $\Mem = \Omega(\lg n)$
    that, given a text $T$ of length $n$ and a pattern $P$ of length
    $m\le n$, reports all occurrences of $P$ in $T$ in
    $(\lg_\Mem n)^{\Oh(1)}$ communication rounds and $\Oh(n)$ total space.
\end{theorem}

\begin{proof}
    Distribute both strings between machines in blocks of $\Mem$ symbols.
    Additionally, give each machine access to $\Mem$ symbols before and $\Mem$ symbols after the machine's symbol segment in the corresponding string.
If $\Mem> n$, the computation fits on one machine, so assume $\Mem\le n$.
If $m\le \Mem$, route (\cref{lm:routing}) $P$ to every machine responsible for a block of symbols of $T$ and find all occurrences of $P$ locally.

It remains to consider $m>\Mem$.  Let $Q=P\fragmentco{0}{\Mem}$.  We first
compute a compact representation of all occurrences of $Q$ in $T$.  Partition
the possible starting positions into intervals
\[
    I_h=\fragmentco{h\Mem}{\min\{(h+1)\Mem,n-\Mem+1\}},
    \qquad h=0,1,\ldots,\floor{n/\Mem}-1.
\]

For each interval $I_h$, route $Q$ and the window
$T\fragmentco{h\Mem}{\min\{(h+2)\Mem-1,n\}}$ to one machine. Its length is less than $2|Q|$, so the starts of occurrences of $Q$ form an arithmetic progression by \cite[Fact~2.3]{KRRW24}. Local pattern matching computes it. The window contains every length-$|Q|$ fragment starting in $I_h$; restricting the progression to $I_h$ therefore partitions all candidates into $\Oh(n/\Mem)$ progressions.

Set $Y=P\#T$, where $\#$ is a symbol occurring in neither $P$ nor $T$. For a nonempty progression $x_0<\cdots<x_{k-1}$, let $p_i=m+1+x_i$, $u_i=Y\fragmentco{p_i}{|Y|}$, and $v=Y\fragmentco{0}{m}=P$.
If $k\ge2$, the difference $d$ of the progression is less than $|Q|$, and every fragment $Y\fragmentco{p_i}{p_{i+1}}$ equals $Q\fragmentco{0}{d}$. Thus, $(p_i)$ is a periodic progression, exactly as required by \cite[Lemma~1.14(b), proved as Lemma~9.3]{KRRW24}.
That lemma finds the interval of indices maximizing $\operatorname{lcp}(u_i,v)$ using constantly many LCE queries. One further query evaluates this maximum. If it equals $m$, precisely that interval gives occurrences of $P$; otherwise there are none. A singleton progression needs just its direct comparison. The proof of the cited lemma uses only these queries and constant-size arithmetic, so it requires a constant number of adaptive batches.

The number of progressions is $\Oh(n/\Mem)$, so the filtering step consists of
$\Oh(1)$ batches of $\Oh(n/\Mem) = \Oh(n/\lg n)$ LCE queries on a string of length $\Oh(n)$.
Each batch can be answered in $(\lg_\Mem n)^{\Oh(1)}$ communication rounds and $\Oh(n)$ space using \cref{thm:batch-lce}.

The output of the filtering step is a collection of subprogressions describing
all occurrences of $P$.
To produce an explicit list, we compute the sizes
of these subprogressions, prefix-sum the sizes (\cref{lm:pref-sums}), and route the generated
positions to the resulting output array.  This costs $(\lg_\Mem n)^{\Oh(1)}$
additional rounds and $\Oh(n)$ space because there are at most $n$ occurrences.
\end{proof}

In \Cref{sec:pals}, we provide a simple, fully scalable, randomized solution that uses $(\lg_\Mem n)^{\Oh(1)}$ communication rounds and $\Oh(n)$ total space (without relying on \cref{thm:batch-lce}).

\subsection{Dictionary Matching in MPC}

The most common application of suffix trees~\cite{DBLP:conf/focs/Weiner73} and suffix arrays~\cite{DBLP:journals/siamcomp/ManberM93} is for finding occurrences of multiple patterns in a text.
In the offline counterpart, called \emph{Dictionary Matching}, we are given a set $\{P_0,P_1,\ldots,P_{b-1}\}$ of nonempty patterns and a text~$T$ of length $n$, and the task is to compute the occurrences of $P_i$ in $T$, for all $i\in[0\dd b)$. After constructing the suffix array and the LCP array of $T$, the occurrences of each $P_i$ can be located in $\cO(|P_i| + \operatorname{polylog} n )$ time~\cite{DBLP:journals/siamcomp/ManberM93,DBLP:journals/algorithmica/0001KL15,DBLP:conf/cpm/0001G15}, encoded as a \emph{range} over the suffix array of $T$. Similar bounds can be obtained via the classical Aho--Corasick (AC) machine~\cite{aho1975efficient}: we construct the AC machine of the patterns $\{P_0,P_1,\ldots,P_{b-1}\}$; and then locate their occurrences while feeding $T$ into the machine.

We present a fully scalable deterministic algorithm for this problem.

\begin{theorem}[Dictionary Matching in MPC] \label{thm:pattern-matching}
    Let $T$ be a text and
    $\{P_0,P_1,\ldots,P_{b-1}\}$ be a set of nonempty patterns, with $N\coloneqq|T|+|P_0|+|P_1|+\dots +|P_{b-1}|\ge1$.
    For every parameter $p\in \Zp$, there is an algorithm that reports the occurrences of $P_i$ in $T$, for all $i\in\fragmentco{0}{b}$, in
$\Oh(Np)$ space and
\[
    \alpha(pN,N)
    \cdot
    (\lg_\Mem N)^{\Oh(1)}
\]
communication rounds in the $\Mem$-MPC model with $\Mem = \Omega(\lg N)$.
More formally, the algorithm outputs
the suffix array of $T$ and the occurrences of
each $P_i$ as a range over the suffix array of $T$.
\end{theorem}

\begin{proof}
    Construct the string $X\coloneqq T\#P_0\#P_1\#\ldots\# P_{b-1}$, where $\#$ is a sentinel symbol that does not occur in $P_0, P_1, \ldots, P_{b-1}$, or $T$ and is lexicographically smaller than all alphabet characters, and distribute $X$ contiguously among the machines.

    We construct the suffix array $\textsf{SA}$ and the LCP array $\textsf{LCP}$ of $X$ using our main result (\cref{thm:sa}).

    Obtain the suffix rank $r_k$ of the start of $P_k$ from the inverse suffix array and put $h_k=|P_k|$. Using \cref{lm:generalized-ansv}, compute
    \begin{align*}
       L_k&=\max\bigl(\{j\in\fragmentcc{1}{r_k}:\textsf{LCP}[j]<h_k\}\cup\{0\}\bigr),\\
       R_k&=\min\bigl(\{j\in\fragmentco{r_k+1}{|X|}:\textsf{LCP}[j]<h_k\}\cup\{|X|\}\bigr).
    \end{align*}
    The left query has boundary $r_k+1$ and threshold $h_k$; use the reversed LCP array for the right query. By the LCP interval property, precisely the suffixes of ranks in $\fragmentco{L_k}{R_k}$ begin with $P_k$. Since $P_k$ contains only alphabet symbols, no such match contains a separator; hence the suffixes in this range that start in $T$ are exactly the occurrences of $P_k$ in $T$.

    Let $H \coloneqq [0\dd |T|)$.
    Mark suffixes starting in $H$ and prefix-sum these marks to compact their ranks; routing produces their ordered list. Since the separator is smaller than every alphabet symbol, this list is precisely the suffix array of $T$.
    We then use prefix sums (\Cref{lm:pref-sums}) to map all the ranges of $P_k$ from $\textsf{SA}$ to the corresponding ranges in the suffix array of $T$.

The claimed bounds follow by \cref{thm:sa}, which is the bottleneck.
\end{proof}

\section{Suffix Array Construction}\label{sec:sa}

\newcommand{\eS}{\overline{S}}
\makeatletter\newcommand{\originalonly}[1]{\ifthmt@thisistheone#1\fi}\makeatother
\subsection{Toolbox}\label{ssec:sa-toolbox}
All algorithms in this section use the same local reduction based on
synchronizing sets.  We state the ingredients for a text $T$ of length $n$; when
referring to fragments of $T$, positions outside the text contain copies of a
sentinel character $\$ $ smaller than all alphabet characters.

\begin{restatable}[{\cite[Definition~3.1]{KK19}\originalonly{\protect\footnote{We use 0-based indexing; results of \cite{KK19}, which uses 1-based indexing, are translated accordingly.}}}]{definition}{syncsetdefinition}
\label{def:synchronizing-set}
Let $T$ be a string of length $n$ and let $\tau \le n/2$ be a positive
integer.  We say that a set $\S \subseteq \fragmentcc{0}{n - 2 \tau}$ is a
\emph{$\tau$-synchronizing set} of $T$ if it satisfies the following \emph{consistency} and \emph{density} conditions:
\begin{enumerate}
    \item if $T\fragmentco{i}{i + 2 \tau} = T\fragmentco{j}{j+2\tau}$, then
    $i \in \S$ if and only if $j \in \S$, for all
    $i, j \in \fragmentcc{0}{n - 2 \tau}$, and
    \item $\S \cap \fragmentco{i}{i+\tau} = \emptyset$ if and only if
    $i \in \R$, for all $i \in \fragmentcc{0}{n-3\tau+1}$, where
    \[
        \R \coloneqq
        \setof{i \in \fragmentcc{0}{n-3\tau+1}}
        {\per(T\fragmentco{i}{i+3\tau-1}) \le \tfrac{1}{3}\tau}.
    \]
\end{enumerate}
\end{restatable}

Efficient construction of synchronizing sets in the MPC model is deferred to \cref{sec:sss}.

\begin{restatable}[Synchronizing-set construction]{lemma}{deterministicsynchset}
\label{lm:deterministic-synch-set}
Consider positive integers $\Mem$, $n$, and $\tau$ such that
$\tau \le \frac12 n$, $\tau \leoh \Oh(\Mem)$, and $\Mem = \Omega(\lg n)$.
There is a deterministic algorithm in the $\Mem$-MPC model that, in
$\Oh(\lg_\Mem n)$ communication rounds and $\Oh(n)$ space, given a text $T$ of length $n$
and $\tau$, outputs a $\tau$-synchronizing set $S$ of $T$ of size $|S|\le c\cdot n/\tau$,
where $c\ge1$ is an absolute constant.
\end{restatable}

We often augment a $\tau$-synchronizing set $S$ of $T$ with sentinel positions $n-2\tau+1$ and $n$, defining
\[
    \widehat S\coloneqq S\cup\{n-2\tau+1\}\qquad\text{and}\qquad
    \eS\coloneqq\widehat S\cup\{n\}.
\]
As $S\subseteq\fragmentcc{0}{n-2\tau}$, we have $n-2\tau+1\notin S$, so
$|\widehat S|=|S|+1$; if $S$ is constructed by \cref{lm:deterministic-synch-set}, then $|\widehat S|\le (c+1)n/\tau$ because $\tau\le n$.

\paragraph{A one-level reduction.}
For $n\in\Zp$ and $U\subseteq\fragmentco{0}{n}$, define the strict successor of $x\in \fragmentcc{0}{n}$ as
\[
    \suc{U}{x}\coloneqq
    \min\bigl((U\cap\fragmentoo{x}{n})\cup\{n\}\bigr).
\]
In other words, we define $\suc{U}{x}$ as either the strict successor of $x$ in $U$ (the smallest element of~$U$ strictly larger than $x$) or, if no such element of $U$ exists, as the sentinel value $n$.

\begin{definition}[Descriptor]\label{def:descriptor}
For $x\in\fragmentcc{0}{n}$, the \emph{context} of $x$ is $T\fragmentco{x}{x+3\tau}$; further, denote $\Dl{S}{\tau}{x}\coloneqq\suc{\widehat S}{x}-x$,
$\erun{S}{\tau}{x}\coloneqq\suc{\widehat S}{x}+2\tau-1$, and
$\qper{\tau}{x}\coloneqq\per(T\fragmentco{x+1}{x+3\tau})$.

The \emph{descriptor} of $x$ with respect to $S$ is
\[\desc{S}{\tau}{x}\coloneqq\bigl(T\fragmentco{x}{x+3\tau},\plen{S}{\tau}{x}\bigr),\]
where the \emph{periodic tie-breaker} of $x$ with respect to $S$ is
\[
\plen{S}{\tau}{x}\coloneqq
\begin{cases}
0, & \text{if }\Dl{S}{\tau}{x}\le\tau\text{ or }x+3\tau>n,\\
n-\Dl{S}{\tau}{x}, & \text{otherwise, if }T[\erun{S}{\tau}{x}]>T[\erun{S}{\tau}{x}-\qper{\tau}{x}],\\
\Dl{S}{\tau}{x}-n, & \text{otherwise.}
\end{cases}
\]
\end{definition}
Descriptors and \cref{lm:one-level-sa-reduction} below are adapted from
\cite[Sections~4.2 and~5.2]{KK19}; here, descriptors are defined for every
position $x\in\fragmentcc{0}{n}$ rather than for elements of $S$ only.

Consider the suffixes at positions $x\ne y$.  If their
contexts differ, they decide the comparison.  Otherwise, both contexts
lie inside $T$, and consistency makes $x$ and $y$ agree on which of the next
$\tau$ positions belong to $S$.  If any does, then
$\Dl{S}{\tau}{x}=\Dl{S}{\tau}{y}\le\tau$, and the comparison moves on to the
successors.  If none does, $T\fragmentco{x+1}{n}$ and $T\fragmentco{y+1}{n}$
start with runs of period $\qper{\tau}{x}$ ending just before
$\erun{S}{\tau}{x}$ and $\erun{S}{\tau}{y}$, respectively \cite[Fact~3.2]{KK19};
if no element of $S$ follows, the sentinel $T[n]$ breaks the run, which is why
$n-2\tau+1\in\widehat S$.  The tie-breaker encodes the run length and whether
the breaking character exceeds its periodic continuation.

\begin{lemma}\label{lm:one-level-sa-reduction}
Let $S$ be a $\tau$-synchronizing set of a string $T$ of length $n$, and let $x,y\in \fragmentcc{0}{n}$.
\begin{enumerate}[label=(\alph*)]
    \item\label{it:one-level-diff} If $\desc{S}{\tau}{x}\ne \desc{S}{\tau}{y}$, then the lexicographic order of
    $\desc{S}{\tau}{x}$ and $\desc{S}{\tau}{y}$ coincides with the lexicographic order of the suffixes
    $T\fragmentco{x}{n}$ and $T\fragmentco{y}{n}$.
    Moreover,
    \[
    \operatorname{LCE}_T(x,y)=
    \begin{cases}
    \operatorname{lcp}\bigl(T\fragmentco{x}{x+3\tau},T\fragmentco{y}{y+3\tau}\bigr)
      & \text{if $T\fragmentco{x}{x+3\tau}\ne T\fragmentco{y}{y+3\tau}$,}\\
    n-\max\{|\plen{S}{\tau}{x}|,|\plen{S}{\tau}{y}|\}+2\tau-1 & \text{otherwise.}
    \end{cases}
    \]
    \item\label{it:one-level-eq} If $\desc{S}{\tau}{x}=\desc{S}{\tau}{y}$, then $\Dl{S}{\tau}{x}=\Dl{S}{\tau}{y}$, $T\fragmentco{x}{\suc{\widehat S}{x}}=T\fragmentco{y}{\suc{\widehat S}{y}}$,
    and the lexicographic order of $T\fragmentco{x}{n}$ and $T\fragmentco{y}{n}$ coincides with the lexicographic order of $T\fragmentco{\suc{\widehat S}{x}}{n}$ and
    $T\fragmentco{\suc{\widehat S}{y}}{n}$.
    Moreover,
    \[
    \operatorname{LCE}_T(x,y)=\Dl{S}{\tau}{x}+\operatorname{LCE}_T\bigl(\suc{\widehat S}{x},\suc{\widehat S}{y}\bigr).
    \]
\end{enumerate}
\end{lemma}

\begin{proof}
If $x=y$, the descriptors are equal and all claims of part~\ref{it:one-level-eq} hold
trivially.  Henceforth, assume that $x\ne y$.

First, suppose that the contexts $T\fragmentco{x}{x+3\tau}$ and
$T\fragmentco{y}{y+3\tau}$ differ, so that the descriptors differ in their first
components.  Since all positions beyond $n$ contain the sentinel, the first
mismatch between the two contexts is also the first mismatch between
$T\fragmentco{x}{n}$ and $T\fragmentco{y}{n}$, where a sentinel marks the end of
the shorter suffix.  Hence, the order of the descriptors is the order of the
suffixes, and
$\operatorname{LCE}_T(x,y)=\operatorname{lcp}\bigl(T\fragmentco{x}{x+3\tau},T\fragmentco{y}{y+3\tau}\bigr)$.

Henceforth, assume that the contexts are equal.  They contain no sentinel, since
otherwise their first sentinels would occur at the distinct offsets $n-x$ and
$n-y$.  Thus, $x+3\tau,y+3\tau\le n$.

Next, suppose that $\min\{\Dl{S}{\tau}{x},\Dl{S}{\tau}{y}\}\le\tau$.  By symmetry,
we may assume that $\delta\coloneqq\Dl{S}{\tau}{x}\le\Dl{S}{\tau}{y}$, so
$\delta\le\tau$.  As $x+3\tau\le n$, the successor $x+\delta\le n-2\tau$ of $x$
belongs to $S$.  Since $\delta\le\tau$ and the contexts are equal, we have
$T\fragmentco{x+\delta}{x+\delta+2\tau}=T\fragmentco{y+\delta}{y+\delta+2\tau}$,
so $y+\delta\in S$ by the consistency condition of \cref{def:synchronizing-set}
(note that $y+\delta\le n-2\tau$).  Hence, $\Dl{S}{\tau}{y}\le\delta$, that is,
$\Dl{S}{\tau}{x}=\Dl{S}{\tau}{y}=\delta\le\tau$.  Consequently,
$\plen{S}{\tau}{x}=\plen{S}{\tau}{y}=0$, so the descriptors are equal, and it
remains to verify the claims of part~\ref{it:one-level-eq}.  The fragments
$T\fragmentco{x}{\suc{\widehat S}{x}}$ and $T\fragmentco{y}{\suc{\widehat S}{y}}$
are the length-$\delta$ prefixes of the equal contexts, so they are equal.  Thus,
the comparison of $T\fragmentco{x}{n}$ and $T\fragmentco{y}{n}$ reduces to that of
the successor suffixes, and
$\operatorname{LCE}_T(x,y)=\Dl{S}{\tau}{x}+\operatorname{LCE}_T(\suc{\widehat S}{x},\suc{\widehat S}{y})$.

Finally, suppose that $\Dl{S}{\tau}{x},\Dl{S}{\tau}{y}>\tau$.  Then,
$S\cap\fragmentcc{x+1}{x+\tau}=\emptyset$ and $x+1\le n-3\tau+1$, so
$x+1\in\R$ by the density condition of \cref{def:synchronizing-set}; similarly,
$y+1\in\R$.  Hence, the equal contexts yield a common period
$q\coloneqq\qper{\tau}{x}=\qper{\tau}{y}\le\tau/3$.  By
\cite[Fact~3.2]{KK19}, $T\fragmentco{x+1}{\erun{S}{\tau}{x}}$ has period~$q$,
whereas $T[\erun{S}{\tau}{x}]\ne T[\erun{S}{\tau}{x}-q]$; the same holds for $y$.
In particular, if no element of $S$ follows $x$, then $\erun{S}{\tau}{x}=n$, and the period
is broken by the sentinel $T[n]$.
Since the suffixes share their first $3\tau$ characters and continue with the
same period $q<3\tau$, they agree on their first
$m\coloneqq\min\{\erun{S}{\tau}{x}-x,\erun{S}{\tau}{y}-y\}$ characters, where
$\erun{S}{\tau}{x}-x=\Dl{S}{\tau}{x}+2\tau-1$ and analogously for $y$.

If $\plen{S}{\tau}{x}\ne\plen{S}{\tau}{y}$, then the descriptors differ, and the
comparison is decided at offset $m$.  A suffix whose run ends at offset $m$ has
there a character that is smaller (if its tie-breaker is negative) or larger (if
it is positive) than the periodic continuation; the other suffix continues the
period unless its run ends at offset $m$ as well, in which case the signs of the
tie-breakers differ.  Hence, suffixes with a negative tie-breaker precede those
with a positive one, among negative tie-breakers the shorter run is smaller, and
among positive tie-breakers the longer run is smaller.  These are exactly the
integer orders of $\Dl{S}{\tau}{x}-n<0$ and $n-\Dl{S}{\tau}{x}>0$.  Moreover,
$\operatorname{LCE}_T(x,y)=m=\min\{\Dl{S}{\tau}{x},\Dl{S}{\tau}{y}\}+2\tau-1
=n-\max\{|\plen{S}{\tau}{x}|,|\plen{S}{\tau}{y}|\}+2\tau-1$.

If $\plen{S}{\tau}{x}=\plen{S}{\tau}{y}$, then the descriptors are equal, and
$\Dl{S}{\tau}{x}=\Dl{S}{\tau}{y}$ follows from $|\plen{S}{\tau}{x}|=|\plen{S}{\tau}{y}|$.
As $\Dl{S}{\tau}{x}<m$, the fragments $T\fragmentco{x}{\suc{\widehat S}{x}}$ and
$T\fragmentco{y}{\suc{\widehat S}{y}}$ are equal, and the claims of
part~\ref{it:one-level-eq} follow as in the case $\min\{\Dl{S}{\tau}{x},\Dl{S}{\tau}{y}\}\le\tau$.
\end{proof}

To use \cref{lm:one-level-sa-reduction} algorithmically, we compute, for a
given set $P$ of positions, the successors and the tie-breakers, using only
$\Oh(n+|P|)$ space, and, where needed, the descriptors themselves, which requires
retrieving all the contexts of length $3\tau$ and thus $\Oh(n+|P|\tau)$ space
across all machines.

\begin{lemma}[Descriptor construction]\label{lm:descriptor-construction}
Let $\tau$ and $\Mem$ be positive integers such that $\tau\leoh\Oh(\Mem)$, let $T$
be a string of length $n$, let $S$ be a $\tau$-synchronizing set of $T$, and let
$P\subseteq\fragmentcc{0}{n}$.  Given $T$, $\tau$, $S$, and $P$ in the $\Mem$-MPC
model, one can compute, for every $x\in P$,
\begin{enumerate}[label=(\alph*)]
    \item\label{it:succ-tb} the successor $\suc{\widehat S}{x}$ and the tie-breaker
    $\plen{S}{\tau}{x}$ in $\Oh(\lg_\Mem n)$ communication rounds using
    $\Oh(n+|P|)$ space, and
    \item\label{it:desc} the descriptor $\desc{S}{\tau}{x}$ in $\Oh(\lg_\Mem n)$ communication
    rounds using $\Oh(n+|P|\tau)$ space.
\end{enumerate}
\end{lemma}

\begin{proof}
Let $Z\fragmentcc{0}{n}$ be the array with $Z[z]=z$ for $z\in\widehat S$ and
$Z[z]=n$ otherwise.  Then, $\suc{\widehat S}{x}=\min\{Z[z] : z\in\fragmentoc{x}{n}\}$
for $x<n$, and $\suc{\widehat S}{n}=n$.  Hence, a suffix-minimum computation,
shifted by one position, yields $\suc{\widehat S}{x}$ for all
$x\in\fragmentcc{0}{n}$; this is \cref{lm:pref-sums} applied to the reversed
array with $\min$ as the semigroup operation, in $\Oh(\lg_\Mem n)$ rounds using
$\Oh(n)$ space.

For~\ref{it:succ-tb}, we compute the periods $\qper{\tau}{x}$ without moving
the contexts.  We partition $T$ into blocks of exactly $\Mem$ characters (the last one possibly
shorter) and extend each block by the next $3\tau=\Oh(\Mem)$ characters of $T$, so that the extended
blocks occupy $\Oh(n)$ space.  For each $x\in P$, the machine holding $x$
retrieves $\suc{\widehat S}{x}$ and, if $x+3\tau\le n$, also $\qper{\tau}{x}$, using
\cref{lm:routing} twice: first with the pieces of $\Mem$ successor-array entries
as messages, and then with the extended blocks as messages and
$f(B,x)\coloneqq\per(T\fragmentco{x+1}{x+3\tau})$, which is computable inside the
extended block $B$ containing $x$.  If $\Dl{S}{\tau}{x}>\tau$ and $x+3\tau\le n$, the machine
computes $\erun{S}{\tau}{x}=\suc{\widehat S}{x}+2\tau-1\le n$ and requests the
characters $T[\erun{S}{\tau}{x}]$ and $T[\erun{S}{\tau}{x}-\qper{\tau}{x}]$,
where $T[n]$ is the sentinel.  \Cref{lm:routing} answers these $\Oh(|P|)$
requests in $\Oh(\lg_\Mem n)$ rounds using $\Oh(n+|P|)$ space; then,
$\plen{S}{\tau}{x}$ is computed locally.

For~\ref{it:desc}, we additionally retrieve the contexts.  \Cref{lm:pref-sums}
with addition computes the rank $\mathsf{r}(x)$ of every
$x\in P$ within $P$, and one further round sends each $x\in P$ to machine
$\floor{3\tau\,\mathsf{r}(x)/\Mem}$, so that each of $\Oh(\ceil{|P|\tau/\Mem})$ machines
holds $\Oh(\Mem/\tau)$ positions.
For each of its positions $x$, a machine requests the
$3\tau$ characters of the context $T\fragmentco{x}{x+3\tau}$, where positions
beyond $n-1$ yield the sentinel.  These are $\Oh(|P|\tau)$ constant-size requests,
and the answers received by one machine take $\Oh(\Mem)$ space, so
\cref{lm:routing} handles them in $\Oh(\lg_\Mem(n+|P|\tau))=\Oh(\lg_\Mem n)$
rounds using $\Oh(n+|P|\tau)$ space; here, $|P|\tau\le(n+1)n$. Together with
the tie-breakers, this yields the descriptors.
\end{proof}

\begin{corollary}[Sorting descriptors]\label{cor:sort-descriptors}
Let $\tau$ and $\Mem$ be positive integers such that $\tau\leoh\Oh(\Mem)$, let $T$
be a string of length $n$, let $S$ be a $\tau$-synchronizing set of $T$, and let
$P\subseteq\fragmentcc{0}{n}$.  Given $T$, $\tau$, $S$, and $P$ in the $\Mem$-MPC
model, one can sort the positions $x\in P$ by their descriptors
$\desc{S}{\tau}{x}$ and assign to them order-preserving integer names
$\mathsf{name}(\desc{S}{\tau}{x})$, with equal names for equal descriptors, in
$(\lg_\Mem n)^{\Oh(1)}$ communication rounds using $\Oh(n+|P|\tau)$ space.
\end{corollary}
\begin{proof}
By \cref{lm:descriptor-construction}, we construct the descriptors
$\desc{S}{\tau}{x}$ for $x\in P$ in $\Oh(\lg_\Mem n)$ rounds using
$\Oh(n+|P|\tau)$ space.  Since all contexts have the same length $3\tau$, the
lexicographic order of the descriptors is the lexicographic order of the strings
of length $3\tau+1$ obtained by appending each tie-breaker to its context as one
extra (integer) symbol.  We sort these $|P|$ strings of total length
$\Oh(|P|\tau)$ using \cref{thm:general_string_sorting}, and the lexicographic names $t_j$ of
\cref{problem:stringsort} serve as names.  As $|P|\tau\le(n+1)n$, this takes
$(\lg_\Mem(n+|P|\tau))^{\Oh(1)}=(\lg_\Mem n)^{\Oh(1)}$ rounds and
$\Oh(n+|P|\tau)$ space.
\end{proof}

\paragraph{Recursive text induced by a synchronizing set}
By \cref{lm:one-level-sa-reduction}, suffixes starting in $\widehat S$ compare like
their descriptor sequences; the following definition and lemma adapt \cite[Section~4.2]{KK19}.

\begin{definition}[Recursive text]\label{def:recursive-text}
Let $S$ be a $\tau$-synchronizing set of a string $T$ of length $n$, and let
$\widehat S=\{s_0<\cdots<s_{b-1}\}$.  The \emph{recursive text induced by $S$} is
a string $\Trec{S}$ of length $b=|\widehat S|$ defined by
\[
    \Trec{S}[j]
    \coloneqq
    \mathsf{name}\bigl(\desc{S}{\tau}{s_j}\bigr),
    \qquad\text{for }j\in\fragmentco{0}{b},
\]
where $\mathsf{name}$ assigns integers to descriptors preserving their
lexicographic order.
\end{definition}

\begin{lemma}\label{lm:recursive-text-order}
Let $S$ be a $\tau$-synchronizing set of a string $T$ of length $n$, with
$\widehat S=\{s_0<\cdots<s_{b-1}\}$, and let $s_b\coloneqq n$.  For all
$r,t\in\fragmentcc{0}{b}$,
\[
    \Trec{S}\fragmentco{r}{b} < \Trec{S}\fragmentco{t}{b}
    \quad\text{if and only if}\quad
    T\fragmentco{s_r}{n} < T\fragmentco{s_t}{n}.
\]
\end{lemma}

\begin{proof}
If $r=t$, neither comparison holds, so assume $r\ne t$; then both pairs of
suffixes consist of distinct strings.  Let $\ell$ be the length of the longest
common prefix of $\Trec{S}\fragmentco{r}{b}$ and $\Trec{S}\fragmentco{t}{b}$.
Since equal names mean equal descriptors and $\suc{\widehat S}{s_j}=s_{j+1}$
for $j\in\fragmentco{0}{b}$, $\ell$ applications of
\cref{lm:one-level-sa-reduction}\ref{it:one-level-eq} show that $T\fragmentco{s_r}{n}$ and
$T\fragmentco{s_t}{n}$ are ordered as $T\fragmentco{s_{r+\ell}}{n}$ and
$T\fragmentco{s_{t+\ell}}{n}$.

If neither recursive suffix has length exactly $\ell$, their symbols at offset $\ell$
differ, so the descriptors at $s_{r+\ell}$ and $s_{t+\ell}$ differ.  By \cref{lm:one-level-sa-reduction}\ref{it:one-level-diff}, the order of these descriptors, which
is the order of their names and hence of the recursive suffixes, is the order of
$T\fragmentco{s_{r+\ell}}{n}$ and $T\fragmentco{s_{t+\ell}}{n}$.  Otherwise, by
symmetry, assume that $\Trec{S}\fragmentco{r}{b}$ is the shorter recursive suffix.
Then, it has length $\ell$, so it is a proper prefix of $\Trec{S}\fragmentco{t}{b}$
and hence smaller.  Moreover, $r+\ell=b$, and $T\fragmentco{s_b}{n}=T\fragmentco{n}{n}$
is smaller than $T\fragmentco{s_{t+\ell}}{n}$ because $s_{t+\ell}<n$.  In both
cases, the two orders agree.
\end{proof}

\begin{lemma}[Recursive-text construction]\label{lm:recursive-text-construction}
Let $\tau$ and $\Mem$ be positive integers such that $\tau\leoh\Oh(\Mem)$, let $T$
be a string of length $n$, and let $S$ be a $\tau$-synchronizing set of $T$.
Given $T$, $\tau$, and $S$ in the $\Mem$-MPC model, the recursive text
$\Trec{S}$ can be constructed in $(\lg_\Mem n)^{\Oh(1)}$ communication rounds
using $\Oh(n+|S|\tau)$ space.
\end{lemma}

\begin{proof}
Apply \cref{cor:sort-descriptors} with $P=\widehat S$ to obtain
$\mathsf{name}(\desc{S}{\tau}{s})$ for all $s\in\widehat S$ in
$(\lg_\Mem n)^{\Oh(1)}$ rounds using $\Oh(n+|\widehat S|\tau)=\Oh(n+|S|\tau)$ space.
    It remains
to place these names in text order.  We sort the constant-size pairs
$(s,\mathsf{name}(\desc{S}{\tau}{s}))$ by $s$ using \cref{lm:simple-sorting},
and \cref{lm:pref-sums} gives each $s_j$ its rank $j$; then,
$\Trec{S}[j]=\mathsf{name}(\desc{S}{\tau}{s_j})$ for $j\in\fragmentco{0}{b}$.
Both steps take $\Oh(\lg_\Mem n)$ rounds and $\Oh(n)$ space.
\end{proof}

\subsection{Single-Synchronizing-Set Recursion}\label{ssec:sa-one-set}
To build intuition, we first make precise the recursion of
\cref{sec:tech_over} with a single synchronizing set per level;
\cref{ssec:sa-logstar} improves its round bound, and later sections do not use
it.

\begin{proposition}\label{prop:single-set-recursion}
There is a deterministic algorithm in the $\Mem$-MPC model with
$\Mem=\Omega(\lg n)$ that, given a text $T$ of length $n$ and an integer space
ratio $p\ge2$, constructs the suffix array of $T$ in
\[
    \left(\max\left\{1,\lg\lg\Mem-\lg\lg p\right\}\right)
    \cdot
    (\lg_\Mem n)^{\Oh(1)}
\]
communication rounds using $\Oh(pn)$ total space.
\end{proposition}

\paragraph{Algorithm description}
Let $c\ge 1$ be the constant of \cref{lm:deterministic-synch-set}; increasing
it if necessary, assume that $c\in \mathbb{Z}$.
We henceforth assume $n>4(c+1)\Mem$; otherwise, we solve the instance locally.

We set
\[
    \tau
    \coloneqq
    2(c+1)\min\!\left\{p,\Mem\right\}
\]
and construct a $\tau$-synchronizing set $S$ using
\cref{lm:deterministic-synch-set} (the inequalities that make this invocation
valid are verified in the complexity analysis).
We then apply \cref{cor:sort-descriptors} with $P=\fragmentco{0}{n}$ to
assign order-preserving names $\mathsf{name}(\desc{S}{\tau}{x})$, equal for
equal descriptors, to all positions $x\in\fragmentco{0}{n}$, and
\cref{lm:descriptor-construction}\ref{it:succ-tb} to compute the successors $\suc{\widehat S}{x}$.
\Cref{lm:recursive-text-construction} then constructs the recursive text
$\Trec{S}$, on which we recurse with the space ratio
\[
    p^{\mathsf{rec}}
    \coloneqq
    p\cdot \min\!\left\{p,\Mem\right\}.
\]
The current-level data, in particular the text $T$, the set $S$, the names, and the successors, remain stored during the recursive call.

Write $\eS=\{s_0<\cdots<s_b\}$, so that $s_b=n$.
After the recursive call returns, we translate the recursive suffix ranks from
indices of $\Trec{S}$ to positions of $T$ by defining, for every
$j\in\fragmentcc{0}{b}$,
\[
    \rho(s_j)
    \coloneqq
    \mathsf{rank}\bigl(\Trec{S}\fragmentco{j}{b}\bigr),
\]
where $\rho(s_b)=0$ and, for $j<b$, $\rho(s_j)$ is the zero-based rank of
$\Trec{S}\fragmentco{j}{b}$ returned by the recursive call, plus one.
For every text position $x\in\fragmentco{0}{n}$, we define its \emph{key} as
\[
    \bigl(\mathsf{name}(\desc{S}{\tau}{x}),\rho(\suc{\widehat S}{x})\bigr).
\]
Since $\suc{\widehat S}{x}\in\eS$ for every $x\in\fragmentco{0}{n}$,  $\rho(\suc{\widehat S}{x})$ is defined; each $x$ retrieves it using
\cref{lm:routing}, with $\rho$ as messages and the successors as queries.
Finally, we sort the $n$ constant-size keys using \cref{lm:simple-sorting}.  The resulting sorted list is returned as
the suffix array of $T$, as justified below.

\paragraph{Correctness analysis}
We prove correctness by induction on the recursion depth; the base case is
solved locally.  In a non-base instance, the recursive call sorts the suffixes
of $\Trec{S}$ correctly by the induction hypothesis, so, by
\cref{lm:recursive-text-order}, $\rho(s)$ is the rank of $T\fragmentco{s}{n}$
among the suffixes starting in $\eS$ for every $s\in\eS$; here, $n$
represents the empty suffix.

Now, take any two positions $x,y\in\fragmentco{0}{n}$ with
$T\fragmentco{x}{n}<T\fragmentco{y}{n}$; since suffixes starting at distinct
positions differ, it suffices to show that the key of $x$ is smaller than the
key of $y$.
If $\desc{S}{\tau}{x}\ne \desc{S}{\tau}{y}$, then
\cref{lm:one-level-sa-reduction}\ref{it:one-level-diff} implies that
$\desc{S}{\tau}{x}<\desc{S}{\tau}{y}$, and hence
$\mathsf{name}(\desc{S}{\tau}{x})<\mathsf{name}(\desc{S}{\tau}{y})$.
If the descriptors are equal, so are their names, and \cref{lm:one-level-sa-reduction}\ref{it:one-level-eq} implies
$T\fragmentco{\suc{\widehat S}{x}}{n}<T\fragmentco{\suc{\widehat S}{y}}{n}$, so
$\rho(\suc{\widehat S}{x})<\rho(\suc{\widehat S}{y})$.
Hence, sorting all keys gives exactly the suffix array of the current instance.

\paragraph{Complexity analysis}
Let $n_t$ and $p_t$ be the text length and the space ratio at level $t$ of the
recursion, with $n_0=n$ and $p_0=p\ge 2$; as
$p_{t+1}=p_t\min\{p_t,\Mem\}$, we have $p_t\ge 2$ at every level.  A level $t$
with $n_t>4(c+1)\Mem$ uses $\tau_t\coloneqq2(c+1)\min\{p_t,\Mem\}$, which
satisfies $1\le\tau_t\le2(c+1)\Mem<n_t/2$ and, in particular,
$\tau_t\leoh\Oh(\Mem)$.  Thus, \cref{lm:deterministic-synch-set} applies and
returns a set $S_t$ with
\[
    n_{t+1}=|\widehat S_t|
    \le
    \frac{(c+1)n_t}{\tau_t}
    \le
    \frac{n_t}{2\min\{p_t,\Mem\}}.
\]

We next verify the space preconditions of the toolbox calls at level $t$ and
bound the amount of data that must be retained by this level.
The descriptors have size $\Oh(\tau_t)\leoh\Oh(\min\{p_t,\Mem\})$, so
\cref{cor:sort-descriptors} applies with $P=\fragmentco{0}{n_t}$ because
$\tau_t\leoh\Oh(\Mem)$, and it takes
$\Oh(n_t+n_t\tau_t)\leoh\Oh(n_t p_t)$ space.  Moreover, the call to
\cref{lm:recursive-text-construction} takes
$\Oh(n_t+(|S_t|+1)\tau_t)\leoh\Oh(n_t)$ space, and the routing step
and the sorting of the $n_t$ constant-size keys take $\Oh(n_t)$ space.

The data retained by level $t$ during the recursive call---the text, the
synchronizing set, the recursive text, the names, and the successors---has
total size $\Oh(n_t)$, and the transient workspace used before and after the
recursive call has size $\Oh(n_t p_t)$.  When the computation is at level $r$,
the total live space is therefore bounded by a constant multiple of
$\sum_{t=0}^{r} n_t p_t$.  Moreover,
\[
    n_{t+1}p_{t+1}
    \le
    \frac{n_t\cdot p_t\cdot \min\{p_t,\Mem\}}
         {2\min\{p_t,\Mem\}}
    =
    \frac{n_t p_t}{2},
\]
so this series decays geometrically, and the total space is
$\Oh(n_0p_0)=\Oh(np)$.

For the round complexity of one level,
\cref{lm:deterministic-synch-set,lm:descriptor-construction,cor:sort-descriptors,lm:recursive-text-construction}
take $(\lg_\Mem n_t)^{\Oh(1)}\leoh(\lg_\Mem n)^{\Oh(1)}$ rounds, and the
routing step and the final sort take $\Oh(\lg_\Mem n)$ rounds by
\cref{lm:routing,lm:simple-sorting}.
Thus, all non-recursive work per level takes $(\lg_\Mem n)^{\Oh(1)}$ rounds.

It remains to bound the recursion depth.  At an uncapped level, where
$p_t\le\Mem$, we have $p_{t+1}=p_t^2$, so after $r$ uncapped levels the space
ratio is at least $p^{2^r}$.  Hence, the number of uncapped levels is
\[
    \Oh\!\left(
    \max\left\{1,\lg\lg\Mem-\lg\lg p\right\}
    \right).
\]
Once the cap is active, $p_t>\Mem$ and $n_{t+1}\le n_t/(2\Mem)$, so the base
case is reached after at most $\Oh(\lg_\Mem n)$ further levels.  Multiplying
the per-level bound $(\lg_\Mem n)^{\Oh(1)}$ by the number of levels yields the
round bound of \cref{prop:single-set-recursion}.

\subsection{Iterated-Logarithm Recursion}\label{ssec:sa-logstar}
The next recursion applies the one-level reduction at several exponentially
growing scales before making the recursive call.

\paragraph{Algorithm description}
A recursive instance consists of a text $T$ of length $n$ and an integer
parameter $p\ge 1$; the intended space bound for the instance is $\Oh(np)$.

Let $c\ge 1$ be the constant from \cref{lm:deterministic-synch-set}.
If $n\le 8(c+1)\Mem$,
we collect the text on one machine and compute its suffix
array locally.
We thus henceforth assume that $n>8(c+1)\Mem$.

We choose
\[
    k \coloneqq
    \left\lceil1+\lg (c+1) + \min\!\left\{p,\lg\Mem\right\}\right\rceil.
\]
Set $\tau_i\coloneqq 2^i$ for $i\in\fragmentcc{0}{k}$, and set
$S_0\coloneqq\fragmentco{0}{n}$.
For all $i\in\fragmentcc{1}{k}$ in parallel, construct a
$\tau_i$-synchronizing set $S_i$ using
\cref{lm:deterministic-synch-set}, each on its own copy of $T$ created by
routing (\cref{lm:routing}); the parameter inequalities are verified in
the complexity analysis.  We write
$\widehat S_i\coloneqq S_i\cup\{n-2\tau_i+1\}$ for $i\ge1$,
$\widehat S_0=S_0$, and $\eS_i\coloneqq\widehat S_i\cup\{n\}$ for $i\in\fragmentcc{0}{k}$;
the position $n$ represents the empty suffix.

Next, for all $i\in\fragmentcc{1}{k}$ in parallel, apply
\cref{lm:descriptor-construction} with $P\coloneqq \eS_{i-1}$ to construct all
descriptors $\desc{S_i}{\tau_i}{x}$ and successors $\suc{\widehat S_i}{x}$ needed at
this level.  The descriptors are then sorted and renamed as in
\cref{cor:sort-descriptors}.  Equal descriptors receive the same identifier,
and distinct identifiers preserve descriptor order.  Let $D_i(x)$ be the
identifier assigned to $\desc{S_i}{\tau_i}{x}$.

Next, apply \cref{lm:recursive-text-construction} to construct the recursive
text $\Trec{S_k}$.  The recursive call is the same suffix-array construction
applied to $\Trec{S_k}$ with parameter
\[
    p^{\mathsf{rec}}
    \coloneqq
    p\cdot\min\{2^p,\Mem\}.
\]
The current-level data, including all synchronizing sets, successors,
descriptor identifiers, and the recursive text, remain stored during the
recursive call; the space bound is justified in the complexity analysis.
Write
$\eS_k=\{s_0<\cdots<s_b\}$, so that $s_b=n$.  After the recursive call
returns, let
\[
    \rho(s_j)
    \coloneqq
    \mathsf{rank}\bigl(\Trec{S_k}\fragmentco{j}{b}\bigr),
    \qquad\text{for }j\in\fragmentcc{0}{b},
\]
where $\rho(s_b)=0$ and, for $j<b$, $\rho(s_j)$ is the zero-based rank of
$\Trec{S_k}\fragmentco{j}{b}$ returned by the recursive call, plus one.
By \cref{lm:recursive-text-order}, $\rho(s_j)$ is the rank of
$T\fragmentco{s_j}{n}$ among suffixes starting in $\eS_k$.

For a starting position $x\in\fragmentco{0}{n}$, define its synchronizing chain
\[
    x_0=x,\qquad
    x_i=\suc{\widehat S_i}{x_{i-1}}\quad\text{for }i=1,\ldots,k.
\]
Then, $x_i\in\eS_i$ for every $i$; if the chain reaches $n$, all later
successors remain equal to $n$.
The key assigned to the suffix starting at $x$ is
\[
    K(x) \coloneqq
    \bigl(D_1(x_0),D_2(x_1),\ldots,D_k(x_{k-1}),\rho(x_k)\bigr).
\]
After the recursive call returns, we assemble all keys $K(x)$ using
\cref{lm:key-assembly} below with $U_i\coloneqq\widehat S_i$ for
$i\in\fragmentcc{0}{k}$, labels $L_i\coloneqq D_{i+1}$ for
$i\in\fragmentco{0}{k}$, and $L_k\coloneqq\rho$, and sort the resulting
$n$ keys, viewed as strings of length $k+1$, using
\cref{thm:general_string_sorting}.  The resulting order is returned as the
suffix array of~$T$, as justified below.

\begin{lemma}[Key assembly]\label{lm:key-assembly}
Consider $n\in\Zp$ and sets $U_0,U_1,\ldots,U_k\subseteq\fragmentco{0}{n}$, where
$k=\Oh(\Mem^{1/3})$ and $U_0=\fragmentco{0}{n}$.  For
$x\in\fragmentco{0}{n}$, let $x_0\coloneqq x$ and
$x_i\coloneqq\suc{U_i}{x_{i-1}}$ for $i\in\fragmentcc{1}{k}$.  There is an
algorithm in the $\Mem$-MPC model that, in $\Oh(\lg_\Mem(n(k+1)))$
communication rounds and $\Oh(n(k+1))$ space, given a constant-size label
$L_i(s)$ for every $i\in\fragmentcc{0}{k}$ and $s\in U_i\cup\{n\}$, computes the
key $(L_0(x_0),\ldots,L_k(x_k))$ of every $x\in\fragmentco{0}{n}$.
\end{lemma}

\begin{proof}
If $n(k+1)\le\Mem$, all labels and keys fit on one machine, so we assemble the
keys locally.  Otherwise, we sort the $\Oh(n(k+1))$ given labels by position
(\cref{lm:simple-sorting}) and distribute them into consecutive blocks
$I_0,\ldots,I_{q-1}$ of $\Theta(\Mem/(k+1))$ positions each, with position $n$
in $I_{q-1}$.  Thus, $q=\Oh(n(k+1)/\Mem)$, and the $\Oh(\Mem)$ labels of a block,
as well as the keys assembled for it later, fit on one machine.  This takes
$\Oh(\lg_\Mem(n(k+1)))$ rounds.

We process a chain from left to right; its state $i\in Q=\fragmentcc{0}{k}$
is the level of its next element~$x_i$, the leftmost element of $U_i\cup\{n\}$
not yet passed.  The summary of a block $I_m$ is the function
$F_m:Q\to\mathcal{W}\times(Q\cup\{\bot\})$, where $\mathcal{W}$ is the set of
strings of at most $k+1$ labels.  Here, $F_m(i)=(W,j)$ means that processing
$I_m$ from state $i$ outputs the labels $W$ and leaves $I_m$ in state $j$,
whereas $F_m(i)=(W,\bot)$ means that the chain reaches level $k$ inside $I_m$.
The machine holding $I_m$ computes $F_m(i)$ starting from the leftmost element
of $U_i\cup\{n\}$ in $I_m$ (if there is none, $F_m(i)=(\varepsilon,i)$): at an
element $x_j$, it outputs $L_j(x_j)$ and, unless $j=k$, moves to
$x_{j+1}=\suc{U_{j+1}}{x_j}$ if this position lies in~$I_m$, and otherwise
leaves $I_m$ in state $j+1$; the labels stored in $I_m$ show which of its
positions belong to $U_{j+1}$.  Each of the $k+1$ values takes $\Oh(k+1)$ time
and space, so $F_m$ has size $\Oh((k+1)^2)$.

For summaries $F$ of an interval and $G$ of the adjacent interval to its
right, the product $G\cdot F$ processes the left interval with $F$ and then,
unless $F$ has finished, the right interval with $G$:
\[
    (G\cdot F)(i)=
    \begin{cases}
        (W,\bot), & \text{if }F(i)=(W,\bot),\\
        (WW',r), & \text{if }F(i)=(W,j)\text{ and }G(j)=(W',r).
    \end{cases}
\]
This product is associative (by a routine case analysis), with identity
$i\mapsto(\varepsilon,i)$, and the product of the summaries of adjacent
intervals is the summary of their union.
For every block $I_m$, we need the product
$F_{>m}\coloneqq F_{q-1}\cdot F_{q-2}\cdots F_{m+1}$ of the blocks to its right,
which is the identity for $m=q-1$.  These are the prefix products of the reversed sequence
$F_{q-1},\ldots,F_1$, computed by \cref{lm:pref-sums}; one more round sends
each of them from $I_{m+1}$ to $I_m$.  The elements have
size $\Oh((k+1)^2)=\Oh(\Mem^{2/3})$, so \cref{lm:pref-sums} applies with
$\eta=1/3$; their total size is $\Oh(q(k+1)^2)=\Oh(n(k+1)^3/\Mem)\le\Oh(n(k+1))$,
which also absorbs the additive $\Oh(\Mem)$ workspace because $n(k+1)>\Mem$.
Hence, this step takes $\Oh(\lg_\Mem(n(k+1)))$ rounds.

Finally, the machine holding $I_m$ assembles the key of each
$x\in I_m\setminus\{n\}$.  It follows the chain of $x$ inside $I_m$ from
state~$0$.  If level $k$ is reached, the key is complete.  Otherwise, the chain
leaves $I_m$ in some state $j$ after producing a string $W$, and the key is $W$
followed by the string of $F_{>m}(j)$; this product finishes, that is, reaches
level~$k$, because no chain leaves the last block: chain elements never exceed
$n\in I_{q-1}$.  Every key has
length $k+1$, and the total output size is $\Oh(n(k+1))$.
\end{proof}

\paragraph{Correctness analysis}
We prove correctness by induction on the recursion depth.  The base case
$n\le 8(c+1)\Mem$ is solved locally.  In a non-base instance, the recursive call
sorts $\Trec{S_k}$ correctly by the induction hypothesis; by
\cref{lm:recursive-text-order}, the translated ranks $\rho$ are the
ranks of the suffixes of $T$ starting in $\eS_k$.
Thus, the assumption of \cref{lm:key-order} below is satisfied, and sorting the keys
$K(x)$ gives exactly the suffix array of the current text.

\begin{lemma}[Correctness of the keys]\label{lm:key-order}
Assume that, for every $x\in \eS_k$, $\rho(x)$ is the rank
of $T\fragmentco{x}{n}$ among suffixes starting in $\eS_k$.
Then, for all $x,y\in\fragmentco{0}{n}$, we have
$T\fragmentco{x}{n}<T\fragmentco{y}{n}$ if and only if $K(x)<K(y)$ in the
lexicographic order.
\end{lemma}

\begin{proof}
Since suffixes starting at distinct positions differ, it suffices to show
that $T\fragmentco{x}{n}<T\fragmentco{y}{n}$ implies $K(x)<K(y)$.  Let
$x_0\coloneqq x$, $y_0\coloneqq y$, $x_i\coloneqq\suc{\widehat S_i}{x_{i-1}}$, and
$y_i\coloneqq\suc{\widehat S_i}{y_{i-1}}$ for $i\in\fragmentcc{1}{k}$.  Let $h\in\fragmentcc{1}{k}$ be the first level with
$D_h(x_{h-1})\ne D_h(y_{h-1})$, or $h\coloneqq k+1$ if there is none.  For every
$i<h$, the equal identifiers give
$\desc{S_i}{\tau_i}{x_{i-1}}=\desc{S_i}{\tau_i}{y_{i-1}}$, so, by \cref{lm:one-level-sa-reduction}\ref{it:one-level-eq},
$T\fragmentco{x_{i-1}}{n}<T\fragmentco{y_{i-1}}{n}$ implies
$T\fragmentco{x_i}{n}<T\fragmentco{y_i}{n}$; thus,
$T\fragmentco{x_{h-1}}{n}<T\fragmentco{y_{h-1}}{n}$.  If $h\le k$, the
descriptors at $x_{h-1}$ and $y_{h-1}$ differ, so
\cref{lm:one-level-sa-reduction}\ref{it:one-level-diff} implies
$\desc{S_h}{\tau_h}{x_{h-1}}<\desc{S_h}{\tau_h}{y_{h-1}}$, and
$D_h(x_{h-1})<D_h(y_{h-1})$ because the identifiers preserve descriptor order.
Otherwise, $T\fragmentco{x_k}{n}<T\fragmentco{y_k}{n}$ with $x_k,y_k\in\eS_k$,
so $\rho(x_k)<\rho(y_k)$.  In both cases, $K(x)<K(y)$.
\end{proof}

\paragraph{Complexity analysis}
Let $n_t$ be the text length at recursive depth $t$, with $n_0=n$, and let
$p_t$ be the value of the space parameter at that depth, with $p_0=p$.
Whenever the recursion continues, the next instance receives
\[
    p_{t+1}
    \coloneqq
    p_t\min\{2^{p_t},\Mem\}.
\]
Thus, $p_t\ge 1$ at every depth.

Consider a non-base instance at depth $t$, so $n_t>8(c+1)\Mem$.  Its number of
levels is
\[
    k_t =
    \left\lceil1+\lg (c+1)+\min\!\left\{p_t,\lg\Mem\right\}\right\rceil,
\]
and $\tau_i=2^i$ for $i\in\fragmentcc{0}{k_t}$.  For every
$i\in\fragmentcc{1}{k_t}$,
\[
    \tau_i\le \tau_{k_t}
    \le 4(c+1)\Mem
    < n_t/2,
\]
and hence $\tau_i\leoh\Oh(\Mem)$ as well.  Thus, all applications of
\cref{lm:deterministic-synch-set} are valid.  They return sets satisfying
$|\widehat S_i|\le (c+1)n_t/\tau_i$ for all $i\ge 1$, while $|S_0|=n_t$.

We next verify that the data and transient workspace at depth $t$ have size
$\Oh(n_t p_t)$.
Each synchronizing-set construction takes $\Oh(n_t)$ space and the algorithm runs $k_t$ such constructions in parallel, for a total of $\Oh(n_t k_t)$ space.
At level $i$, the total size of the
descriptors constructed for positions in $\eS_{i-1}$ is
\[
    |\eS_{i-1}|\tau_i=\Oh(n_t).
\]
For $i=1$, this follows from $|\eS_0|=\Oh(n_t)$ and $\tau_1=2$; for
$i>1$, it follows from $|\widehat S_{i-1}|\le (c+1)n_t/\tau_{i-1}$ and
$\tau_i=2\tau_{i-1}$.  The terminal position contributes only
$\Oh(\tau_i)\leoh\Oh(\Mem)\leoh\Oh(n_t)$ space in a non-base instance.
Consequently, descriptor construction and renaming over all levels use
$\Oh(n_t k_t)$ total space.  Since $p_t\ge 1$ and $k_t=\Oh(p_t)$, this is
$\Oh(n_t p_t)$.

The construction of the recursive text uses
    $\Oh(n_t+|S_{k_t}|\tau_{k_t})\leoh\Oh(n_t)$
space.  The records needed for key assembly and the final keys themselves have
total size $\Oh(n_t(k_t+1))\leoh\Oh(n_t p_t)$.
Hence, the current-level data
retained during the recursive call---the text, all synchronizing sets,
successors, descriptor identifiers, and the recursive text---have total size
$\Oh(n_t p_t)$; the transient workspace used before and after the recursive
call satisfies the same bound.

It remains to account for the simultaneous live data across recursive depths.
The recursive text has length
\[
    n_{t+1}=|\widehat S_{k_t}|
    \le
    \frac{(c+1) n_t}{2^{k_t}}.
\]
Since $2^{k_t}\ge 2(c+1)\min\{2^{p_t},\Mem\}$, we have
\[
    n_{t+1}
    \le
    \frac{n_t}{2\min\{2^{p_t},\Mem\}}.
\]
Combining this with the definition of $p_{t+1}$ gives
\[
    n_{t+1}p_{t+1}
    \le
    \frac{n_t}{2\min\{2^{p_t},\Mem\}}\cdot
    p_t\min\{2^{p_t},\Mem\}
    =
    \frac{n_t p_t}{2}.
\]
Thus, at any time, the retained data over all ancestors of the active
recursive call and the transient workspace at the active depth are bounded by a
geometrically decreasing sum dominated by ${n_0p_0=np}$.  The total space
complexity is therefore $\Oh(np)$.

The preceding bounds also establish the preconditions of the toolbox calls.
For every level~$i$, \cref{lm:descriptor-construction} applies with
$P=\eS_{i-1}$ because $|\eS_{i-1}|\tau_i=\Oh(n_t)$ and
$\tau_i\leoh\Oh(\Mem)$.  The descriptor renaming step is exactly the operation
covered by \cref{cor:sort-descriptors}, again using $\Oh(n_t)$ space per
level.  \cref{lm:recursive-text-construction} applies by the bound on
$|S_{k_t}|\tau_{k_t}$, and \cref{lm:key-assembly} applies because
$k_t=\Oh(\lg\Mem)$ and hence $k_t=\Oh(\Mem^{1/3})$.  The final keys are
strings of total length $\Oh(n_t(k_t+1))\leoh\Oh(n_t p_t)$, so
\cref{thm:general_string_sorting} applies there as well.

We now bound the non-recursive round complexity of depth $t$.  The
synchronizing-set construction contributes
$(\lg_\Mem n_t)^{\Oh(1)}$ rounds, and
\cref{lm:descriptor-construction,cor:sort-descriptors,lm:recursive-text-construction}
contribute $(\lg_\Mem n_t)^{\Oh(1)}$ rounds.  By
\cref{lm:key-assembly}, the key assembly step takes
$\Oh(\lg_\Mem(n_t(k_t+1)))$ rounds.  The final sort takes
$(\lg_\Mem(n_t(k_t+1)))^{\Oh(1)}$ rounds by
\cref{thm:general_string_sorting}.  Since
$n_t>8(c+1)\Mem$ and $k_t=\Oh(\lg\Mem)$, we have
$n_t(k_t+1)\leoh \Oh(n_t^2)$, and hence all these bounds are
$(\lg_\Mem n_t)^{\Oh(1)}\le(\lg_\Mem n)^{\Oh(1)}$.  The $k_t$ scales are
processed in parallel, so the non-recursive work at depth
$t$ costs $(\lg_\Mem n)^{\Oh(1)}$ rounds.

It remains to bound the depth of the recursion.  Consider first an uncapped
step, where ${p_t<\lg\Mem}$.  Then,
$p_{t+1}=p_t\cdot 2^{p_t}\ge 2^{p_t}$.  Hence, after $r$ consecutive uncapped steps,
$p_t$ is at least the result of applying $x\mapsto 2^x$ to $p_0=p\ge 1$
iteratively~$r$ times.  The uncapped regime ends once
$p_t\ge\lg\Mem$, unless the base case occurs earlier.  Thus, the number of
uncapped steps is
\[
    \Oh\!\left(\max\left\{1,\lg^* \Mem-\lg^* p\right\}\right).
\]

Once the cap is active, $p_t\ge\lg\Mem$ and
$n_{t+1}\le n_t/(2\Mem)$.  The recursion stops as soon as
$n_t\le 8(c+1)\Mem$, so the number of capped steps is at most
\[
    \Oh(\lg_\Mem n),
\]
which is absorbed by the polynomial factor $(\lg_\Mem n)^{\Oh(1)}$.
Multiplying the per-depth round bound by the number of recursive depths yields
the round bound stated below.

\begin{proposition}\label{prop:logstar-recursion}
Consider positive integers $\Mem$, $n$, and $p \ge 1$ such that $\Mem = \Omega(\lg n)$.
There is an algorithm in the $\Mem$-MPC model that, given a string $T$ of
length $n$ and $p$, constructs the suffix array of $T$ in
\[
    \left(\max\left\{1,\lg^* \Mem-\lg^* p\right\}\right)
    \cdot
    (\lg_\Mem n)^{\Oh(1)}
\]
communication rounds using $\Oh(pn)$ total space.
\end{proposition}

\subsection{Inverse-Ackermann Recursion}\label{ssec:sa-alpha}
We now refine the recursion of \cref{ssec:sa-logstar}, reducing its
iterated-logarithm factor to an inverse-Ackermann factor.  As its recursive
calls sort fragments of bounded length, we phrase it in terms of sorting
length-$\lambda$ fragments; suffix sorting is the case $\lambda=n$.
\Cref{prp:reduce} reduces sorting a sparse set of fragments to sorting all
fragments of a shorter text, \cref{lm:recurse} combines such reductions for
growing fragment lengths, and \cref{thm:dense_fs} chooses these lengths via the
Ackermann function.

\newcommand{\FFS}{\textsc{Fragment Sorting}\xspace}
\newcommand{\SFFS}{\textsc{Sparse Fragment Sorting}\xspace}

\begin{problem}[\SFFS]
Given a text $T$ of length $n$, a fragment length $\lambda\in\Zp$, and a set
$P\subseteq\fragmentcc{0}{n}$ of size $m$, solve the \AuSS problem
(\cref{problem:stringsort}) for the fragments
$T\fragmentco{i}{\min\{i+\lambda,n\}}$ with $i\in P$.
\end{problem}

\begin{problem}[\FFS]
The \FFS problem is a special case of \SFFS with $P=\fragmentcc{0}{n}$.
\end{problem}

In both problems, $\lambda$ may exceed $n$, and the fragments are suffixes of
$T$ whenever $\lambda\ge n$.

As truncating fragments to a common length preserves their order, the following
lemma decreases the fragment length of an \SFFS instance without sorting again.

\begin{lemma}\label{lm:shorten-sffs}
Consider two \SFFS instances with the same text~$T$ and the same set $P$ of size
$m$, and with fragment lengths $\lambda\le\widehat\lambda$.  There is an
algorithm in the $\Mem$-MPC model that, in $\Oh(\lg_\Mem m)$ communication
rounds and $\Oh(m)$ space, transforms a solution of the instance with
$\widehat\lambda$ into a solution of the instance with $\lambda$.
\end{lemma}
\begin{proof}
For $p\in P$, let
$\widehat F_p\coloneqq T\fragmentco{p}{\min\{n,p+\widehat\lambda\}}$; as
$\lambda\le\widehat\lambda$, its first $\min\{\lambda,|\widehat F_p|\}$
characters form $F_p\coloneqq T\fragmentco{p}{\min\{n,p+\lambda\}}$.  Consider
positions $p,p'\in P$ with $\widehat F_p\le\widehat F_{p'}$.  If the first
mismatch between $\widehat F_p$ and $\widehat F_{p'}$ is at a position below
$\lambda$, then it is also the first mismatch between $F_p$ and $F_{p'}$;
otherwise, $F_p$ is a prefix of $F_{p'}$.  In both cases, $F_p\le F_{p'}$, so
the given nondecreasing order of the fragments $\widehat F_p$ is also a
nondecreasing order of the fragments~$F_p$.  Moreover,
$\widehat\ell\coloneqq\operatorname{lcp}(\widehat F_p,\widehat F_{p'})\le
\min\{|\widehat F_p|,|\widehat F_{p'}|\}$ yields
$\operatorname{lcp}(F_p,F_{p'})=\min\{\widehat\ell,\lambda\}$, so each record
updates its predecessor LCP locally.  Finally, \cref{obs:lcp-to-names} with
the lengths $|F_p|=\min\{\lambda,n-p\}$ assigns the lexicographic names
of the fragments $F_p$ within the claimed~bounds.
\end{proof}

Next, we present a reduction for \SFFS.
First, for an input integer parameter $t$, we compute a synchronizing set $S$ with $\tau = \Theta(n/t)$.
Then, the order of the input fragments can be inferred from the order of the descriptors of their starting positions and the order of their projections on $\Trec{S}$; hence, it suffices to solve an instance of \FFS on $\Trec{S}$.

\begin{proposition}\label{prp:reduce}
Consider an instance of \SFFS with a text of length $n$, fragment length
$\lambda$, and a set $P$ of size $m$, where $\Mem=\Omega(\lg n)$, and let
$t\in\fragmentcc{0}{n}$ satisfy $n/(t+1)=\Oh(\Mem)$.  This instance can be
solved in $(\lg_\Mem n)^{\Oh(1)}+\mathsf{R}$ rounds using
$\Oh(n+\frac{nm}{t+1})+\mathsf{S}$ space, provided that \FFS for texts of
length $t$ and fragment length $\lambda$ can be solved in $\mathsf{R}$ rounds and $\mathsf{S}$
space in the $\Mem$-MPC model.
\end{proposition}
\begin{proof}
Let $P=\{x_0,\ldots,x_{m-1}\}$, and for each $j\in\fragmentco{0}{m}$, let
$\ell_j\coloneqq\min\{\lambda,n-x_j\}$ and $F_j\coloneqq T\fragmentco{x_j}{x_j+\ell_j}$.
Let $c\ge1$ be the integer constant of \cref{lm:deterministic-synch-set}.
If $t\le8(c+1)$, the premise $n/(t+1)=\Oh(\Mem)$ gives $n=\Oh(\Mem)$, so we
solve the instance locally; this includes $n=0$.

Otherwise, if $t=n$, we solve the \FFS problem for $T$ and $\lambda$, which sorts all
fragments $T\fragmentco{i}{\min\{i+\lambda,n\}}$ with $i\in\fragmentcc{0}{n}$ and
builds the LCP array $\mathsf{LCP}\fragmentcc{0}{n}$ of this order.  After sorting the output by starting position
(\cref{lm:simple-sorting}), we retrieve the rank $\mathsf{r}_j$ of each $F_j$
in the full order by routing (\cref{lm:routing}) and sort the fragments $F_j$
by these ranks (\cref{lm:simple-sorting}).  The LCP of two consecutive
fragments in this order, with ranks $\mathsf{r}<\mathsf{r}'$, is $\min\mathsf{LCP}\fragmentoc{\mathsf{r}}{\mathsf{r}'}$, so one batch of at most $m$ range-minimum
queries (\cref{lm:rmq}) yields all the required LCPs.  Then,
\cref{obs:lcp-to-names} with the lengths $\ell_j$ assigns the names.  This takes $(\lg_\Mem n)^{\Oh(1)}+\mathsf{R}$ rounds and
$\Oh(n+m)+\mathsf{S}$ space.

Hence, we may assume that $8(c+1)<t<n$.
We set $\tau\coloneqq\floor{4(c+1)n/t}$.  Then, $\tau\le n/2$ because $t>8(c+1)$,
$\tau\ge2(c+1)n/t$ because $4(c+1)n/t\ge1$, and $\tau=\Oh(n/(t+1))=\Oh(\Mem)$
by the premise.  The first and the last property are required by
\cref{lm:deterministic-synch-set,lm:descriptor-construction,cor:sort-descriptors,lm:recursive-text-construction},
and the second one yields $b\le t/2$ below.  We construct a
$\tau$-synchronizing set $S$ (\cref{lm:deterministic-synch-set}), so that
$b\coloneqq|\widehat S|\le(c+1)n/\tau\le t/2$, and the recursive text $\Trec{S}$
(\cref{lm:recursive-text-construction}).  Write
$\widehat S=\{s_0<\cdots<s_{b-1}\}$ and $s_b=n$.  For every $j\in\fragmentco{0}{m}$, we construct
$\desc{S}{\tau}{x_j}$ and $\suc{\widehat S}{x_j}$ (\cref{lm:descriptor-construction})
and order-preserving names of the descriptors (\cref{cor:sort-descriptors}).
These steps take $(\lg_\Mem n)^{\Oh(1)}$ rounds and $\Oh(n+(m+|S|)\tau)$ space,
which is $\Oh(n+nm/t)$ because $\tau=\Oh(n/t)$ and $|S|\tau\le cn$.

For each $j\in\fragmentco{0}{m}$, let $a_j$ be the index of $\suc{\widehat S}{x_j}$ in
$\eS$, and let
$G_j\coloneqq\Trec{S}\fragmentco{a_j}{\min\{b,\allowbreak a_j+\lambda\}}$.  We prepend
$t-b$ arbitrary characters to $\Trec{S}$, obtaining a text $T'$ of length $t$.
Since $\Trec{S}$ is a suffix of $T'$, every fragment of $\Trec{S}$, including
those truncated at its end, reappears in $T'$ shifted by $t-b$; thus,
$G_j=T'\fragmentco{t-b+a_j}{\min\{t,t-b+a_j+\lambda\}}$, and the solution of
the \FFS problem for $T'$ and $\lambda$ contains every $G_j$.  We sort the output of this \FFS call by starting
position (\cref{lm:simple-sorting}) and, for each $j\in\fragmentco{0}{m}$,
retrieve the lexicographic name $\mathsf{name}(G_j)$ and the rank $\mathsf{r}_j$
of the fragment starting at $t-b+a_j$, that is, of $G_j$, by routing
(\cref{lm:routing}).  This takes $(\lg_\Mem(t+m))^{\Oh(1)}+\mathsf{R}$ rounds and
$\Oh(t+m)+\mathsf{S}$ space.

For each $j\in\fragmentco{0}{m}$, form the constant-size key
$K_j\coloneqq(\mathsf{name}(\desc{S}{\tau}{x_j}),\mathsf{name}(G_j))$.
We claim that sorting these keys, with equal keys ordered arbitrarily, puts
the fragments $F_j$ in lexicographically nondecreasing order.  It suffices
to show that $F_j<F_{j'}$ implies $K_j<K_{j'}$.  Since each $F_j$ has length
$\lambda$ unless it extends to the end of $T$, such a strict fragment comparison
has the same order as the comparison of the suffixes starting at $x_j$ and
$x_{j'}$.  If their descriptors differ, the first key components
have this order by \cref{lm:one-level-sa-reduction}\ref{it:one-level-diff}.  Suppose that the
descriptors are equal.  \Cref{lm:one-level-sa-reduction}\ref{it:one-level-eq} says that the prefixes up to the
successor positions are equal, the successor offsets are the same, and the
comparison shifts to the suffixes starting at $s_{a_j}$ and $s_{a_{j'}}$.
By \cref{lm:recursive-text-order}, this is the order of the corresponding
suffixes of $\Trec{S}$.  Moreover, the comparison is decided within the first
$\lambda$ recursive symbols: every recursive symbol advances by at least one
position in $T$, so $\lambda$ equal recursive symbols would imply at least
$\lambda$ equal characters after the successor positions, which would make
$F_j$ and $F_{j'}$ equal.  Consequently, in the equal-descriptor case,
$F_j<F_{j'}$ implies $G_j<G_{j'}$, and the second key components have the
correct order.  The keys may distinguish fragments that are equal by looking
past their endpoints, but this does not affect the nondecreasing order.
The keys are sorted using \cref{lm:simple-sorting} in
$\Oh(\lg_\Mem m)$ rounds and $\Oh(m)$ space.

To compute LCPs, we evaluate the formula of
\cref{lm:one-level-sa-reduction}\ref{it:one-level-diff} on pairs of descriptors.

\begin{claim}\label{claim:lce-from-descriptors}
Let $Y\subseteq\fragmentcc{0}{n}$, suppose that $\desc{S}{\tau}{y}$ is stored for
every $y\in Y$, and consider $q$ pairs $(y,y')\in Y^2$ with
$\desc{S}{\tau}{y}\ne\desc{S}{\tau}{y'}$.  Then, $\operatorname{LCE}_T(y,y')$ can
be computed for all these pairs in $\Oh(\lg_\Mem(n+q\tau))$ rounds using
$\Oh(n+(|Y|+q)\tau)$ space.
\end{claim}
\begin{proof}
We distribute the $q$ pairs so that each machine handles at most
$\max\{1,\floor{\Mem/\tau}\}=\Oh(\Mem/\tau)$ of them, ranking the pairs by
prefix sums (\cref{lm:pref-sums}).  The machine handling a pair $(y,y')$
retrieves $\desc{S}{\tau}{y}$ and $\desc{S}{\tau}{y'}$ one machine word at a
time, using \cref{lm:routing} with the stored descriptors as messages and the
word offsets as keys, so each machine receives $\Oh(\Mem)$ words.  It then
evaluates the formula of
\cref{lm:one-level-sa-reduction}\ref{it:one-level-diff} locally and returns
$\operatorname{LCE}_T(y,y')$ to the pair's original record.  Routing processes
$\Oh((|Y|+q)\tau)$ words; since $|Y|\le n+1$ and $\tau\le n$, it takes
$\Oh(\lg_\Mem(n+q\tau))$ rounds.
\end{proof}

It remains to compute the LCP of every two fragments $F_j$ and $F_{j'}$ adjacent in
this order; let $r\coloneqq\min\{\ell_j,\ell_{j'}\}$.  If the descriptors of
$x_j$ and $x_{j'}$ differ, \cref{claim:lce-from-descriptors} yields the LCP of
the corresponding suffixes, which we cap at $r$.  Otherwise, let
$d\coloneqq\Dl{S}{\tau}{x_j}=\Dl{S}{\tau}{x_{j'}}$; the LCP is $r$ whenever $r\le d$.
For $r>d$, we need $g\coloneqq\operatorname{lcp}(G_j,G_{j'})$, which is the
minimum of the LCP array of the sorted fragments of $T'$ over
$\fragmentoc{\min\{\mathsf{r}_j,\mathsf{r}_{j'}\}}{\max\{\mathsf{r}_j,\mathsf{r}_{j'}\}}$;
all these values are obtained with one batch of range minima (\cref{lm:rmq})
(if $a_j=a_{j'}$, then $g=|G_j|$).  By repeated applications of
\cref{lm:one-level-sa-reduction}\ref{it:one-level-eq}, the $g$ equal recursive symbols represent
equal text fragments of length $D\coloneqq s_{a_j+g}-s_{a_j}=s_{a_{j'}+g}-s_{a_{j'}}$,
so the suffixes agree on their first $d+D$ characters, and the LCP is $r$
whenever $r\le d+D$.  For $r>d+D$, neither projected fragment has
ended and their next recursive symbols differ, so the descriptors at
$s_{a_j+g}$ and $s_{a_{j'}+g}$ differ, and \cref{claim:lce-from-descriptors}, applied to $Y=\widehat S$ with the
descriptors from \cref{lm:descriptor-construction} for $P=\widehat S$, yields
$\delta\coloneqq\operatorname{LCE}_T(s_{a_j+g},s_{a_{j'}+g})$.  The LCP is then
$\min\{r,d+D+\delta\}$.  These steps take $(\lg_\Mem n)^{\Oh(1)}$ rounds and
$\Oh(n+m\tau)=\Oh(n+nm/t)$ space.  Finally, \cref{obs:lcp-to-names} with the
lengths $\ell_j$ assigns the names.

Overall, the algorithm takes $(\lg_\Mem n)^{\Oh(1)}+\mathsf{R}$ rounds,
as $t,m\le n+1$, and $\Oh(n+nm/t)+\mathsf{S}=\Oh(n+\frac{nm}{t+1})+\mathsf{S}$
space.
\end{proof}

\Cref{prp:reduce} reduces sorting fragments starting at the positions of
one synchronizing set to \FFS on a shorter text.  The following lemma combines
such reductions at scales $\lambda_0\le\cdots\le\lambda_{k+1}$: level $i$ sorts
fragments of length $\lambda_{i+1}$ starting at $\Oh(n/\lambda_i)$ positions,
keys assembled by \cref{lm:key-assembly} chain the levels, and all recursive \FFS
instances run in parallel.

\begin{lemma}\label{lm:recurse}
Consider a text $T$ of positive length $n$, where $\Mem=\Omega(\lg n)$, a
fragment length $\lambda\in\Zp$, and a nondecreasing integer sequence
$(\lambda_i)_{i=0}^{k+1}$ with $0\le k\le\Mem^{1/3}$, $\lambda_0=1$,
$\lambda_{k+1}=\lambda$, and $3\le\lambda_i\le\Mem^{1/3}$ for
$i\in\fragmentcc{1}{k}$.  \FFS for $T$ and $\lambda$ can be solved in
\[
    (\lg_\Mem n)^{\Oh(1)}+\max_{i=0}^{k}\mathsf{R}_i
    \text{ rounds}\qquad\text{using}\qquad
    \Oh(n(k+1))+\sum_{i=0}^{k}\mathsf{S}_i\text{ space,}
\]
provided that, for each $i\in\fragmentcc{0}{k}$, \FFS for texts of length
$n_i\coloneqq\floor{n/(4\lambda_i)}$ and fragment length $\lambda_{i+1}$ can be
solved in $\mathsf{R}_i$ rounds and $\mathsf{S}_i$ space in the $\Mem$-MPC model.
\end{lemma}
\begin{proof}
If $n\le\Mem$, we solve the instance locally, so we henceforth assume $n>\Mem$.

\emph{Setup.}
We give each level $i\in\fragmentcc{0}{k}$ its own copy of $T$ by routing (\cref{lm:routing}), so
that the levels run in parallel.  For
$i\in\fragmentcc{1}{k}$, let $\tau_i\coloneqq\floor{\lambda_i/3}$; since
$3\le\lambda_i\le\Mem^{1/3}<n$, we have $1\le\tau_i<n/2$ and
$3\tau_i\le\lambda_i\le5\tau_i$.  Set $\widehat S_0\coloneqq\fragmentco{0}{n}$
and $\eS_0\coloneqq\fragmentcc{0}{n}$, and for $i\in\fragmentcc{1}{k}$, construct a
$\tau_i$-synchronizing set $S_i$ (\cref{lm:deterministic-synch-set}) with
$\widehat S_i\coloneqq S_i\cup\{n-2\tau_i+1\}$ and $\eS_i\coloneqq \widehat S_i \cup\{n\}$ as in \cref{ssec:sa-toolbox}.  Every level has
$m_i\coloneqq|\eS_i|=\Oh(n/\lambda_i)$; for $i\ge1$, this follows from
$|\widehat S_i|\le(c+1)n/\tau_i$, $\lambda_i\le5\tau_i$, and $\lambda_i<n$.

\emph{Level instances.}  For every $i\in\fragmentcc{0}{k}$ in parallel, we solve
the \SFFS instance for text $T$, fragment length $\lambda_{i+1}$, and position set
$\eS_i$, which asks to sort the fragments
\[
    B_{i,s}\coloneqq T\fragmentco{s}{\min\{n,s+\lambda_{i+1}\}}
    \qquad\text{for }s\in\eS_i.
\]
We use \cref{prp:reduce} with $t\coloneqq n_i$ and the assumed \FFS
algorithm for texts of length $n_i$ and fragment length $\lambda_{i+1}$; its premise holds because
$n_i\le n$ and $n/(n_i+1)<4\lambda_i=\Oh(\Mem)$.  Since
$nm_i/(n_i+1)<4\lambda_im_i=\Oh(n)$, this takes
$(\lg_\Mem n)^{\Oh(1)}+\mathsf{R}_i$ rounds and
$\Oh(n)+\mathsf{S}_i$ space.

\emph{Level identifiers.}  At the terminal level $k$, let $\id_k(s)$ be the
lexicographic name of $B_{k,s}$, a length-$\lambda$ fragment truncated at $n$; there is no
successor or period computation at level $k$.  For $i<k$, let $\id_i(s)$ be an order-preserving name of the
descriptor $\desc{S_{i+1}}{\tau_{i+1}}{s}$. Since $3\tau_{i+1}\le\lambda_{i+1}$,
\cref{lm:shorten-sffs} converts the solution for the fragments $B_{i,s}$ into a
solution of the \SFFS instance for fragment length $3\tau_{i+1}$ and position set $\eS_i$, which asks to sort
the contexts $E_{i,s}\coloneqq T\fragmentco{s}{\min\{n,s+3\tau_{i+1}\}}$; this
yields their names and LCP array in $\Oh(\lg_\Mem n)$ rounds using $\Oh(m_i)$
space.  For distinct positions, the order and the LCP values of the truncated contexts agree with those of their sentinel-padded versions,
because the sentinel is smaller than every text character.  \Cref{lm:descriptor-construction}\ref{it:succ-tb} yields the successors in $\widehat S_{i+1}$ and
the tie-breakers in $\Oh(\lg_\Mem n)$ rounds using $\Oh(n)$ space, and sorting the
constant-size pairs of the context name and the tie-breaker
(\cref{lm:simple-sorting}) yields $\id_i(s)$.  For the LCP computation below, we retain, for each $s\in\eS_i$, the rank
$\mathsf{r}_i(s)$ of $E_{i,s}$ (or of $B_{k,s}$ if $i=k$) in the sorted order, and the LCP
array $\mathsf{LCP}_i$ of these fragments in the sorted order.

\emph{Keys.}
For every $x\eqqcolon x_0\in\fragmentco{0}{n}$, let
$x_{i+1}\coloneqq\suc{\widehat S_{i+1}}{x_i}$ for $i\in\fragmentco{0}{k}$, and let
\[
    K(x)\coloneqq\bigl(\id_0(x_0),\id_1(x_1),\ldots,\id_k(x_k),x\bigr),
\]
where the last coordinate breaks ties.  We assemble the keys using
\cref{lm:key-assembly} with $U_i\coloneqq\widehat S_i$ for
$i\in\fragmentcc{0}{k}$ and labels $L_i(s)$ consisting of $\id_i(s)$, the rank
$\mathsf{r}_i(s)$, and, if $i<k$, the successor gap and the tie-breaker.  As
$k\le\Mem^{1/3}$, this takes $\Oh(\lg_\Mem n)$ rounds; we then append $x$ to
each key. Using \cref{thm:general_string_sorting}, we sort the $n$
keys in $(\lg_\Mem n)^{\Oh(1)}$ rounds and
$\Oh(n(k+1))$ space; then, we prepend the empty fragment at $x=n$,
with length, rank, name, and predecessor LCP all zero.

\emph{Correctness.} Let $F_z\coloneqq T\fragmentco{z}{\min\{n,z+\lambda\}}$ for
$z\in\fragmentco{0}{n}$; it suffices to show that $F_x<F_y$ implies $K(x)<K(y)$ for all
$x,y\in\fragmentco{0}{n}$.  Since each $F_z$ has length $\lambda$ unless it
extends to the end of the text, $F_x<F_y$ implies $T\fragmentco{x}{n}<T\fragmentco{y}{n}$.  Let $h$ be the first index
with $\id_h(x_h)\ne\id_h(y_h)$, or $h\coloneqq k+1$ if there is none.  For every
$i<\min\{h,k\}$, the equal names give
$\desc{S_{i+1}}{\tau_{i+1}}{x_i}=\desc{S_{i+1}}{\tau_{i+1}}{y_i}$, so by
\cref{lm:one-level-sa-reduction}\ref{it:one-level-eq}, $T\fragmentco{x_i}{x_{i+1}}=T\fragmentco{y_i}{y_{i+1}}$
and the comparison shifts to $T\fragmentco{x_{i+1}}{n}$ and $T\fragmentco{y_{i+1}}{n}$.  Let
$\Delta\coloneqq x_{\min\{h,k\}}-x=y_{\min\{h,k\}}-y$; then $\Delta<\lambda$,
since otherwise $F_x=F_y$. If $h<k$, the differing descriptors order the
remaining suffixes, and hence $F_x$ and $F_y$, as $\id_h(x_h)$ and $\id_h(y_h)$,
again by \cref{lm:one-level-sa-reduction}\ref{it:one-level-diff}.  If $h=k$, the comparison of $F_x$ and
$F_y$ is decided within the next $\lambda-\Delta$ characters or at the end of
the shorter suffix, both retained in $B_{k,x_k}$ and $B_{k,y_k}$, whose order is
that of $\id_k(x_k)$ and $\id_k(y_k)$.  If $h=k+1$, then $B_{k,x_k}=B_{k,y_k}$,
so $F_x=F_y$, a contradiction.  Equal fragments may receive different keys;
their equality is recovered from the LCPs below.

\emph{LCPs.}  For two adjacent keys of $x$ and $y$, which are routed to a common
machine together with their extra fields, let $r\coloneqq\min\{\lambda,n-x,n-y\}$,
and define $h$ and $\Delta$ as above.  If $h=k+1$, then $F_x=F_y$, so $\operatorname{lcp}(F_x,F_y)=r$.
Otherwise, $\Delta$ is the sum of the first $h$ stored successor gaps, and we
compute $v\coloneqq\operatorname{lcp}(B_{k,x_k},B_{k,y_k})$ if $h=k$ and
$v\coloneqq\operatorname{LCE}_T(x_h,y_h)$ if $h<k$; since
$T\fragmentco{x}{x_h}=T\fragmentco{y}{y_h}$ and $r\le\lambda$, we have
$\operatorname{lcp}(F_x,F_y)=\min\{r,\Delta+v\}$ in both cases.  Let $\mathsf{r}<\mathsf{r}'$ be the stored
ranks $\mathsf{r}_h(x_h)$ and $\mathsf{r}_h(y_h)$ in increasing order, and let
$g\coloneqq\min\mathsf{LCP}_h\fragmentoc{\mathsf{r}}{\mathsf{r}'}$; these range
minima are answered in one batch per level (\cref{lm:rmq}).  If $h=k$, then
$v=g$.  If $h<k$, then $g=\operatorname{lcp}(E_{h,x_h},E_{h,y_h})$, and these
contexts are equal if and only if $g=3\tau_{h+1}$, as $x_h\ne y_h$.  By
\cref{lm:one-level-sa-reduction}\ref{it:one-level-diff}, $v=g$ if $g<3\tau_{h+1}$, and otherwise $v$
is given by the stored tie-breakers.  The first nonempty fragment has
predecessor LCP zero.  Finally, \cref{obs:lcp-to-names} with the lengths
$\min\{\lambda,n-x\}$ assigns the names.

\emph{Complexity.}  Outside the recursive \FFS instances, all steps take
$(\lg_\Mem n)^{\Oh(1)}$ rounds.  Each of the $k+1$ levels uses $\Oh(n)$ space
for its synchronizing set, successors, tie-breakers, identifiers, ranks, and
LCP arrays; the keys and block summaries take $\Oh(n(k+1))$ space.  The
\FFS instances of different levels run in parallel on disjoint machines,
contributing $\max_{i=0}^{k}\mathsf{R}_i$ rounds and
$\sum_{i=0}^{k}\mathsf{S}_i$ space.
\end{proof}

By the definition of the inverse Ackermann function, for every fragment length $\lambda$
and space ratio $p\in\Zp$, we have
\[
    \alpha(p2^\lambda,2^\lambda)
    =
    \min\setof{a\ge 1}{ A(a,p) \ge \lambda}.
\]
Note that $A(a + 3, p) \ge 2^{A(a, p)}$ is easy to verify by induction.
Consequently,
\begin{equation}\label{eq:alpha-reduce}
    \alpha(p2^\lambda,2^\lambda) \le \alpha(p \lambda, \lambda) + 3
\end{equation}
holds.
Other standard normalizations of the Ackermann hierarchy change this inverse
by at most an additive constant.

In \cref{thm:dense_fs}, the space ratio $p$ affords up to $p+1$ levels of
\cref{lm:recurse}, each in $\Oh(n)$ space: the level-$i$ text has length
$\Oh(n/\lambda_i)$, so it can use space ratio $\lambda_i$.  With the scales
$\lambda_i\coloneqq A(a,i-1)$, where $\lambda\le A(a,p)$, the level-$i$
fragment length $\lambda_{i+1}$ is at most $A(a-1,\lambda_i)$, so induction on $a$ solves all levels
in parallel, with $\alpha(p2^\lambda,2^\lambda)$ steps of
$(\lg_\Mem n)^{\Oh(1)}$ rounds each.  This requires $\lambda\le\Mem^{1/3}$;
for longer fragments, \cref{lm:recurse} with the scale $\floor{\Mem^{1/3}}$
shrinks the text by a factor of $\Omega(\Mem^{1/3})$.

\begin{theorem}[\FFS]\label{thm:dense_fs}
There is a deterministic algorithm in the $\Mem$-MPC model with
$\Mem=\Omega(\lg n)$ that, given a text $T$ of positive length $n$, a
fragment length $\lambda\in\Zp$, and a space ratio $p\in\Zp$, solves \FFS for
$T$ and $\lambda$ in
\[
    \alpha(p\lambda,\lambda)
    \cdot
    (\lg_\Mem n)^{\Oh(1)}
\]
communication rounds using $\Oh(pn)$ total space.
\end{theorem}
\begin{proof}
If $n\le\Mem$, we solve the instance locally, so we henceforth assume $n>\Mem$.
Since $\Mem=\Omega(\lg n)$, any values $\Mem=\Oh(1)$ concern only input
lengths $n=\Oh(1)$, which can likewise be handled locally.  We may therefore assume $\Mem\ge 27$, that is,
$\floor{\Mem^{1/3}}\ge3$.  We first solve the case of short fragments, with
$\lambda\le\Mem^{1/3}$, and then reduce the case of long fragments, with
$\lambda>\Mem^{1/3}$, to it.

\emph{Short fragments.}  We fix constants $C_{\mathrm{sp}}$, $C_{\mathrm{rd}}$,
and $e$, chosen large enough as described below, and prove the following claim
by induction on $a$.

\begin{claim}\label{claim:short-fragments}
For all $a,p\in\Zp$, \FFS for every text of length $n>\Mem$ and every
fragment length $\lambda\le\min\{A(a,p),\Mem^{1/3}\}$ can be solved in at most
$C_{\mathrm{rd}}\cdot a\cdot(\lg_\Mem n)^e$ rounds using at most
$C_{\mathrm{sp}}\cdot np$ space.
\end{claim}

Applied with the smallest $a\ge1$ such that $\lambda\le A(a,p)$, namely
$a=\alpha(p2^\lambda,2^\lambda)$, \cref{claim:short-fragments} solves \FFS for
$\lambda\le\Mem^{1/3}$ in $\alpha(p2^\lambda,2^\lambda)\cdot(\lg_\Mem n)^{\Oh(1)}$
rounds using $\Oh(pn)$ space.

\begin{proof}[Proof of \cref{claim:short-fragments}]
\emph{Base case.}  If $a=1$, then $\lambda\le A(1,p)=p+2$, so the $n+1$
fragments to be sorted have total length $\Oh(n\lambda)=\Oh(np)$.  We spread
their starting positions evenly across $\Theta(n\lambda/\Mem)$ machines and
retrieve the characters of the fragments by routing (\cref{lm:routing}), with
one query per character.  Then, \cref{thm:general_string_sorting} solves the
instance.  Both steps take $(\lg_\Mem(n\lambda))^{\Oh(1)}=(\lg_\Mem n)^{\Oh(1)}$
rounds (as $\lambda<n$) and $\Oh(np)$ space, within the claimed bounds if $C_{\mathrm{sp}}$,
$C_{\mathrm{rd}}$, and $e$ are large enough.

\emph{Inductive step.}  Let $a\ge2$, and assume the claim for $a-1$.  Let
$k\in\fragmentcc{0}{p}$ be the smallest integer with $\lambda\le A(a,k)$, which
exists because $\lambda\le A(a,p)$, and set $\lambda_0\coloneqq1$,
$\lambda_i\coloneqq A(a,i-1)$ for $i\in\fragmentcc{1}{k}$, and
$\lambda_{k+1}\coloneqq\lambda$.  As $\lambda_0=1$ and
$A(a,\cdot)$ is increasing, the sequence is nondecreasing up to $\lambda_k$.  If
$k>0$, then $A(a,x)\ge x+2$ for $x\in\Zz$ and the minimality of $k$ give
$k+1\le A(a,k-1)=\lambda_k<\lambda\le\Mem^{1/3}$; as also
$\lambda_1=A(a,0)\ge A(2,0)=3$, we have $3\le\lambda_i\le\Mem^{1/3}$ for
$i\in\fragmentcc{1}{k}$.  Hence, the sequence is nondecreasing and satisfies the conditions of
\cref{lm:recurse}.
Moreover, since $A(a,0)=A(a-1,1)$ and $A(a,i)=A(a-1,A(a,i-1))$ for $i\ge1$, we
have $\lambda_{i+1}=A(a-1,\lambda_i)$ for $i\in\fragmentco{0}{k}$ and
$\lambda_{k+1}\le A(a,k)=A(a-1,\lambda_k)$; together with
$\lambda_{i+1}\le\lambda\le\Mem^{1/3}$, this gives
\begin{equation}\label{eq:scale-bound}
    \lambda_{i+1}\le\min\{A(a-1,\lambda_i),\Mem^{1/3}\}
    \qquad\text{for }i\in\fragmentcc{0}{k}.
\end{equation}

For each $i\in\fragmentcc{0}{k}$, let $n_i\coloneqq\floor{n/(4\lambda_i)}$.
If $n_i\le\Mem$, then \FFS for texts of length $n_i$ and parameter
$\lambda_{i+1}$ is solved locally in $\Oh(1)$ rounds using $\Oh(n_i)$ space.
Otherwise, by \eqref{eq:scale-bound}, the induction hypothesis with
$p\coloneqq\lambda_i$ solves it in
$C_{\mathrm{rd}}\cdot(a-1)\cdot(\lg_\Mem n_i)^e$ rounds using
$C_{\mathrm{sp}}\cdot n_i\lambda_i$ space.  As $n_i\le n$ and $n>\Mem$,
\cref{lm:recurse} applies with
$\mathsf{R}_i\coloneqq C_{\mathrm{rd}}\cdot(a-1)\cdot(\lg_\Mem n)^e$ and
$\mathsf{S}_i\coloneqq C_{\mathrm{sp}}\cdot n_i\lambda_i$, provided that
$C_{\mathrm{rd}}$ and $C_{\mathrm{sp}}$ are large enough.  Since
$n_i\lambda_i\le n/4$ and $k+1\le p+1\le2p$, we have
$\sum_{i=0}^{k}\mathsf{S}_i\le C_{\mathrm{sp}}(k+1)n/4\le\frac12C_{\mathrm{sp}}\cdot np$.
The remaining $\Oh(n(k+1))=\Oh(np)$ space of \cref{lm:recurse} is at most
$\frac12C_{\mathrm{sp}}\cdot np$, and its remaining $(\lg_\Mem n)^{\Oh(1)}$
rounds are at most $C_{\mathrm{rd}}\cdot(\lg_\Mem n)^e$, if $C_{\mathrm{sp}}$,
$C_{\mathrm{rd}}$, and $e$ are large enough.  In total, this takes at most
$C_{\mathrm{rd}}\cdot a\cdot(\lg_\Mem n)^e$ rounds and
$C_{\mathrm{sp}}\cdot np$ space, which completes the induction.
\end{proof}

\emph{Long fragments.}  If $\lambda>\Mem^{1/3}$, we apply \cref{lm:recurse}
with $k=1$ and the scales $\lambda_0=1$, $\lambda_1=\floor{\Mem^{1/3}}$, and
$\lambda_2=\lambda$, where $3\le\lambda_1\le\Mem^{1/3}<\lambda$.  This
makes two recursive \FFS calls, indexed by $i\in\{0,1\}$, on texts of length
$n_i=\floor{n/(4\lambda_i)}$ with parameter $\lambda_{i+1}$.  For $i=0$, the
parameter is $\lambda_1\le\Mem^{1/3}$, so the short-fragment case solves this
call in
$\alpha(p2^{\lambda_1},2^{\lambda_1})\cdot(\lg_\Mem n)^{\Oh(1)}\le
\alpha(p2^{\lambda},2^{\lambda})\cdot(\lg_\Mem n)^{\Oh(1)}$ rounds using
$\Oh(pn)$ space; the inequality holds because $\alpha(p2^\lambda,2^\lambda)$ is
nondecreasing in $\lambda$.  For $i=1$, the parameter is still $\lambda$, but
$n_1\le n/(4\lambda_1)=\Oh(n/\Mem^{1/3})$, so we handle this call recursively,
until the text length is at most $\Mem$ and the instance is solved locally.
Hence, the recursion has depth $\Oh(\lg_\Mem n)$.  By
\cref{lm:recurse}, each step adds $(\lg_\Mem n)^{\Oh(1)}$ rounds to the
maximum over its two calls, so the recursion takes
$\alpha(p2^\lambda,2^\lambda)\cdot(\lg_\Mem n)^{\Oh(1)}$ rounds.
A step on a length-$N$ text uses $\Oh(pN)$ space, including its call for
$i=0$ but not for $i=1$; this sums to $\Oh(pn)$ as the lengths
decrease geometrically.

In both cases, \eqref{eq:alpha-reduce} gives
$\alpha(p2^\lambda,2^\lambda)\le\alpha(p\lambda,\lambda)+3\le4\alpha(p\lambda,\lambda)$,
which yields the claimed bound.
\end{proof}

We now derive our main result.  For $\lambda=n$, the fragments
$T\fragmentco{i}{\min\{i+\lambda,n\}}$ with $i\in\fragmentcc{0}{n}$ are exactly
the suffixes of $T$, including the empty suffix at $n$, so \cref{thm:dense_fs}
sorts all suffixes of $T$.

\begin{corollary}[Suffix sorting]\label{thm:sa}
There is a deterministic algorithm in the $\Mem$-MPC model with
$\Mem=\Omega(\lg n)$ that, given a text $T$ of positive length $n$ and a space
ratio $p\in\Zp$, constructs the suffix array and the LCP array of $T$ in
\[
    \alpha(pn,n)
    \cdot
    (\lg_\Mem n)^{\Oh(1)}
\]
communication rounds using $\Oh(pn)$ total space.
\end{corollary}
\begin{proof}
Apply \cref{thm:dense_fs} with $\lambda=n$, which takes the claimed
numbers of rounds and space.  Its first record represents the empty suffix at
$n$; we remove this record and number the remaining ones from zero.  Their
predecessor LCPs form the LCP array; in particular, $\textsf{LCP}_T[0]=0$ because
the predecessor of the first nonempty suffix is the empty suffix.
\end{proof}

When $\lg_\Mem n=\Oh(1)$, the two trade-offs in \cref{the:main-informal}
follow by taking $p=\max\{1,\ceil{\lg^* n}\}$ and $p=1$, respectively,
giving $\alpha(pn,n)\le4$ and $\alpha(n,n)=\alpha(n)$.

Finally, we prove \cref{thm:sparse-sa}, restated below, which sorts only the
suffixes starting at $m$ given positions.  \Cref{prp:reduce} reduces this task
to \FFS on a text of length $t=\max\{m,\ceil{n/\sqrt\Mem}\}$, which
\cref{thm:dense_fs} solves with the larger space ratio $\ceil{pn/t}$.

\sparsesa*

\begin{proof}
The suffixes $T\fragmentco{x}{n}$ with $x\in P$ form an \SFFS instance with
fragment length $n$ and position set $P$, whose solution contains the sparse
suffix array and the sparse LCP array.  We apply \cref{prp:reduce} with
$t\coloneqq\max\{m,\ceil{n/\sqrt\Mem}\}$; its premise holds as
$t\ge n/\sqrt\Mem$ gives $n/(t+1)<\sqrt\Mem=\Oh(\Mem)$, and $t\le n$ because
$m\le n$.  As $t\ge m$, we have $nm/(t+1)<n$, so the reduction itself takes
$(\lg_\Mem n)^{\Oh(1)}$ rounds and $\Oh(n)$ space.  For texts of length
$t\le n$, the fragments of length $n$ are the suffixes, as are those of length~$t$, so we solve \FFS using \cref{thm:dense_fs} with fragment length $t$ and
space ratio $q\coloneqq\ceil{pn/t}$; this takes $\Oh(qt)=\Oh(pn+t)=\Oh(pn)$
space and $\alpha(qt,t)\cdot(\lg_\Mem n)^{\Oh(1)}$ rounds.  If $t=m$, then
$q\ge\floor{pn/m}$ yields
\[
    \alpha(qt,t)=\min\setof{a\ge1}{A(a,q)\ge\lg m}
    \le\min\setof{a\ge1}{A(a,\floor{pn/m})\ge\lg m}=\alpha(pn,m).
\]
Otherwise, $t=\ceil{n/\sqrt\Mem}>m$, so $q\ge n/t=\Omega(\sqrt{\lg n})$.  By
the inequality preceding \eqref{eq:alpha-reduce}, $A(3,q)\ge2^{A(0,q)}>2^q$,
which exceeds $\lg t$ for large $n$; hence, $\alpha(qt,t)\le3$ for large $n$, and
$\alpha(qt,t)=\Oh(1)$ in general.  In both cases, $\alpha(qt,t)=\Oh(\alpha(pn,m))$ since
$\alpha(pn,m)\ge1$, which yields the claimed bounds.

In particular, let $p=1$ and $m=\Oh(n/\lg^{*(c)}n)$, where $\lg^{*(c)}$ denotes
$\lg^{**\cdots*}$ with a constant number $c$ of stars, so that
$\floor{n/m}=\Omega(\lg^{*(c)}n)$.  Induction on $j\in\Zz$ shows that
$A(j+3,x)\ge N$ for all $x\in\Zz$ and $N\in\mathbb{R}_{\ge 1}$ with $x\ge\lg^{*(j)}N$, where $\lg^{*(0)}\coloneqq\lg$.  For $N=\lg n\ge\lg m$
and $j=c+1$, this yields $\alpha(n,m)\le c+4$ whenever
$\floor{n/m}\ge\lg^{*(c+1)}n$, which holds for sufficiently large $n$ as
$\lg^{*(c+1)}n=o(\lg^{*(c)}n)$.  Thus, $\alpha(n,m)=\Oh(1)$.
\end{proof}

\section{Synchronizing Sets}\label{sec:sss}

In this section, we show how to construct synchronizing sets of Kempa and Kociumaka~\cite{KK19} in the MPC model.
Recall the definition.

\syncsetdefinition*

Kempa and Kociumaka~\cite[Section 8.2]{KK19} construct a $\tau$-synchronizing set of size $\Oh(n / \tau)$.
However, their construction is inherently non-local.
We discuss two approaches: a simpler local randomized algorithm inspired by~\cite[Section 8.2]{KK19} that works with high probability and a more complicated deterministic one based on deterministic coin tossing~\cite{CV86} and recompression~\cite{Jez2015}.
For faster sequential constructions, see Ellert and Kociumaka~\cite{EK26}.
Throughout the rest of this section we fix a text $T$ of length $n$ and a positive integer $\tau \le \frac{1}{2} n$.

\subsection{Randomized Construction}

In this section, we adapt the randomized construction of synchronizing sets of~\cite[Section 8.2.2]{KK19} to the MPC setting.
To this end, we make several modifications to the algorithm of~\cite{KK19}.
First, we relax some non-essential conditions, such as bijectivity, imposed on the random functions that we cannot guarantee in the distributed setting.
Second, the construction of~\cite{KK19} uses truly random functions.
To use such a function, the machines would need to agree on a large number of random bits, which would take too many rounds of communication.
To circumvent this issue, we use the approximately min-wise
    independent hash functions of~\cite{Indyk01}.
Finally, the guarantee on the size of the synchronizing set in~\cite[Section 8.2.2]{KK19} is in expectation.
We evaluate several independent instances and pick a valid one of minimum size to boost the success probability. Their local computations can be performed sequentially, while their counts are aggregated together.
The following is the main theorem of this section.

\begin{theorem}\label{lm:randomized-synch-set}
    Consider positive integers $\Mem$, $n$, and $\tau$ such that
    $\tau \le \frac12 n$, $\tau = \Oh(\Mem)$, and $\Mem = \Omega(\lg n)$.
    There is a randomized algorithm in the $\Mem$-MPC model that, in
    $\Oh(\lg_\Mem n)$ communication rounds and $\Oh(n)$ space, given a text $T$ of length $n$
    and a parameter $\tau$, computes a $\tau$-synchronizing set $S$ of $T$ of size at most
    $27 n/\tau$ or reports failure.
    The probability of failure is at most $n^{-10}$.
\end{theorem}

Before proving \cref{lm:randomized-synch-set}, we introduce some notation and prove some helper lemmas.
Let $\Q \coloneqq \setof{i \in \fragmentcc{0}{n-\tau}}{\per(T\fragmentco{i}{i+\tau}) \le \frac13 \tau}$.
We have
\begin{equation}\label{obs:qr}
    \R = \setof{i \in \fragmentcc{0}{n-3\tau+1}}{\fragmentco{i}{i+2\tau} \subseteq \Q}.
\end{equation}

For a function $\id \colon \fragmentcc{0}{n-\tau} \to \mathbb{Z}_{\ge 0}$, define the following set $\S(\id)$ as
\[\S(\id) \coloneqq \setof{i\in \fragmentcc{0}{n-2\tau}}{\fragmentcc{i}{i+\tau}\setminus \Q \neq \emptyset \text{ and } \min\{\id(j) : j\in \fragmentcc{i}{i+\tau}\setminus \Q\} \in \{\id(i),\id(i+\tau)\}}.\]

We call $\id$ a \emph{weak identifier function} if for all $i, j \in \fragmentcc{0}{n-\tau}$ (1) whenever $T\fragmentco{i}{i+\tau} = T\fragmentco{j}{j+\tau}$, we have $\id(i)=\id(j)$; and (2) whenever $\id(i)=\id(j)$ and $|i-j| \le \tau$, we have $T\fragmentco{i}{i+\tau} = T\fragmentco{j}{j+\tau}$.
The following lemma shows that weak identifier functions generate synchronizing sets.

\begin{lemma}[Slight Generalization of {\cite[Lemma 8.2]{KK19}}]\label{lm:wif-sunc}
    If $\id$ is a weak identifier function, then $\S(\id)$ is a $\tau$-synchronizing set.
\end{lemma}

\begin{proof}
    The consistency condition of a $\tau$-synchronizing set holds trivially due to the first condition of a weak identifier function.
    For the density condition, first assume that $i \in \R$.
    By \cref{obs:qr}, we have $\fragmentco{i}{i + 2 \tau} \subseteq \Q$, and thus $\S(\id) \cap \fragmentco{i}{i+\tau} = \emptyset$.
    Otherwise, if $i \notin \R$, choose $j\in \fragmentco{i}{i+2\tau} \setminus \Q$ with the minimum identifier. (The set is not empty due to \cref{obs:qr}.)
    If $j < i + \tau$, we have $j \in \S(\id)$. Otherwise, $j - \tau \in \S(\id)$.
    In both cases, $\S(\id) \cap \fragmentco{i}{i+\tau} \neq \emptyset$ holds.
\end{proof}

What remains is to choose a weak identifier function $\id$ in such a way that $\S(\id)$ is small.
Since using true randomness for the construction of $\id$ as in
\cite{KK19} is too expensive in our application, we combine polynomial
fingerprinting with the small approximately min-wise independent family
of~\cite{Indyk01}. The following consequence records the collision,
minimum, and space guarantees needed here.

\begin{lemma}[Approximately min-wise hashing with ties]\label{lm:min-wise-hash}
    There is an absolute integer $C\ge2$ such that, for every prime $p$,
    there is a family $\mathscr H_p$ of $p^{\Oh(1)}$ functions from
    $\fragmentco{0}{p}$ to $\fragmentco{0}{p}$ with the following properties.
    For a uniformly chosen $h\in\mathscr H_p$ and distinct $x,y$,
    $\Pr[h(x)=h(y)]=1/p$. For every nonempty
    $Z\subseteq\fragmentco{0}{p}$ with $|Z|\le p/C$ and every $z\in Z$,
    \[
       \Pr[h(z)=\min_{y\in Z}h(y)]\le\frac{2}{|Z|}.
    \]
    Each function is represented by $\Oh(\log p)$ bits and can be
    evaluated using $\Oh(\log p)$ bits of workspace.
\end{lemma}
\begin{proof}
By~\cite[Theorem~1.1]{Indyk01} with error $1/2$, there are absolute
integers $\ell\ge2$ and $C\ge\max\{2,\ell\}$ such that every
$\ell$-wise independent family of hash functions on $\fragmentco{0}{p}$ satisfies
\[
 \Pr[h(z)<\min_{y\in Z\setminus\{z\}}h(y)]\le\frac{3}{2|Z|}
\]
when $2\le|Z|\le p/C$.
Take $\mathscr H_p$ to be the polynomials over $\mathbb F_p$ of degree
less than $\min\{\ell,p\}$, with outputs ordered as integers in
$\fragmentco{0}{p}$. This family is pairwise independent, giving the
collision probability $1/p$, and is $\ell$-wise independent whenever
$p\ge\ell$.

For $|Z|=1$, the minimum bound is immediate. Otherwise, fix $z\in Z$ and
define
\[
    g(z)\coloneqq(h(z)-1)\bmod p\qquad\text{and}\qquad g(y)\coloneqq h(y)\quad\text{for }y\ne z.
\]
The induced family remains $\ell$-wise independent, since the change at
$z$ is a permutation of its output alphabet. If $h(z)>0$, any minimum of
$h$ at $z$, including a tie, becomes a strict minimum of $g$. Applying
Indyk's bound to $g$ therefore gives
\[
 \Pr[h(z)=\min h(Z)]
 \le\frac{3}{2|Z|}+\Pr[h(z)=0]
 =\frac{3}{2|Z|}+\frac1p\le\frac2{|Z|},
\]
where the last inequality uses $|Z|\le p/C\le p/2$.
\end{proof}

To construct a weak identifier function, we define
\[
    \B \coloneqq \setof{i \in \fragmentcc{0}{n-\tau} \setminus \Q}{\per(T\fragmentco{i}{i+\tau-1}) \le
    \tfrac13\tau\text{ or }\per(T\fragmentco{i+1}{i+\tau}) \le \tfrac13\tau}.
\]

(If $\tau=1$, set $\B \coloneqq \emptyset$.)
We list some facts about the set $\B$ from \cite{KK19}.

\begin{fact}[{\cite[Fact 8.7]{KK19}}]\label{fct:b-boundary}
    If $\fragmentcc{\ell}{r}\cap \Q\neq \emptyset$ and $\fragmentcc{\ell}{r}\not\subseteq\Q$ for
    two positions $\ell,r\in \fragmentcc{0}{n-\tau}$, then $\fragmentcc{\ell}{r}\cap \B\neq \emptyset$.
\end{fact}

\begin{fact}[{\cite[Lemma 8.8]{KK19}}]\label{fct:b-bound}
    For all $i \in \fragmentco{0}{n}$, we have $|\B \cap \fragmentco{i}{i+\tau/3}| \le 2$.
    In particular, $|\B| \le \frac{6n}{\tau}$ holds.
\end{fact}

Set $U\coloneqq80Cn^3$, where $C$ is the
constant from \cref{lm:min-wise-hash}.
Pick an arbitrary prime $p\in\fragmentoo{U/4}{U/2}$, which exists by Bertrand's postulate. Since $n\ge2$, this gives $p>20Cn^3$ and $n<p/C$.
Consider some element $r \in \fragmentco{0}{p}$ and a function $h \in \mathscr{H}_p$.
We define a function $f^{T, p, h, r} \colon \fragmentcc{0}{n-\tau} \to \fragmentco{0}{U}$ as follows:

\[
    f^{T, p, h, r}(i) \coloneqq \begin{cases}
        h((\sum_{j=0}^{\tau-1} T\position{i + j} r^j) \bmod p), & \text{if $i \in \B$;}\\
        h((\sum_{j=0}^{\tau-1} T\position{i + j} r^j) \bmod p) + U/2, & \text{otherwise.}
    \end{cases}
\]

We drop the superscripts in $f^{T, p, h, r}$ when they can be inferred from the context. We now show that a randomly chosen function $f$ generates a small $\tau$-synchronizing set $\S(f)$ with constant probability.

\begin{lemma}\label{lem:sync-set-size-expectation}
    Let $r \in \fragmentco{0}{p}$ and $h \in \mathscr{H}_p$ be chosen uniformly at random.
    With probability at least $1/30$, the function $f$ is a weak identifier
    function and $|\S(f)|\le27n/\tau$.
\end{lemma}

\begin{proof}
    Note that whether an index $i \in \fragmentcc{0}{n-\tau}$ belongs to $\Q$ and $\B$ can be decided purely based on $T\fragmentco{i}{i+\tau}$.
    Therefore, the value $f(i)$ is determined by $T\fragmentco{i}{i+\tau}$.
    The first condition of a weak identifier function follows immediately.

    We next prove that $f$ does not satisfy the second condition of a weak identifier function with probability at most $0.1$.
    Assume that we have $T\fragmentco{i}{i+\tau} \neq T\fragmentco{j}{j+\tau}$ and $f(i)=f(j)$.
    Therefore, either the polynomial fingerprint or $h$ produces a collision for $i$ and $j$.
    \cref{lm:min-wise-hash} claims that $h$ produces a collision with probability $1/p$, and by the Schwartz--Zippel lemma \cite{Schwartz80}, the polynomial fingerprint produces a collision with probability at most $\tau / p$.
    There are at most $(n-\tau+1)^2\le n^2$ ordered pairs of starts.
    The union bound therefore bounds the probability of any collision on unequal fragments by
    $n^2(\tau+1)/p\le n^3/p<1/20<0.1$.
    In particular, $f$ is a weak identifier with probability at least $0.9$.

    We now bound the expected size of $\S(f)$ conditioned on $f$ being a weak identifier function.
    Fix a candidate position $i\in\fragmentcc{0}{n-2\tau}$.
    If $\fragmentcc{i}{i+\tau}$ meets $\B$ and $i\in\S(f)$, then
    $i\in\B$ or $i+\tau\in\B$: positions of $\B$ have identifiers
    below $U/2$, while all other identifiers are at least $U/2$.
    Thus, at most $2|\B|\le12n/\tau$ selected positions have this property,
    by \cref{fct:b-bound}. If the window avoids $\B$,
    \cref{fct:b-boundary} says that it either lies wholly in $\Q$ or
    avoids $\Q$. In the former case, $i\notin\S(f)$ by definition.
    In the remaining case the window $\fragmentcc{i}{i+\tau}$ is disjoint
    from both $\B$ and $\Q$. Equal length-$\tau$ fragments starting at
    $j<j'$ give period $j'-j$ to $T\fragmentco{j}{j'+\tau}$, so here their
    starts must be more than $\tau/3$ apart. Each fragment can therefore
    occur at most three times among these $\tau+1$ starts, so the window
    contains at least $\tau/3$ distinct length-$\tau$ fragments.

    Write $W$ for the event that $f$ is a weak identifier, and first fix $r$. If two unequal fragments in this window have the
    same polynomial fingerprint, then $W$ is impossible: their starts are
    at distance at most $\tau$, and all positions in the window use the
    same offset $U/2$ in $f$. Otherwise, the fixed fingerprint set $Z_r$ has
    at least $\tau/3$ elements and at most $\tau+1\le n<p/C$ elements,
    satisfying the size premise of \cref{lm:min-wise-hash}.
    Before conditioning on $W$, the union bound
    and \cref{lm:min-wise-hash} bound the probability that either endpoint
    attains its minimum by $4/|Z_r|\le12/\tau$. Averaging over $r$ gives
    \[
       \Pr[i\in\S(f)\mid W]
       \le\frac{\Pr[i\in\S(f)\text{ and }W]}{\Pr[W]}
       \le\frac{12}{0.9\tau}\le\frac{14}{\tau}.
    \]
    Hence, $\mathbb E[|\S(f)|\mid W]\le(12+14)n/\tau=26n/\tau$.
    Markov's inequality yields
    \[
       \Pr[W\text{ and }|\S(f)|\le27n/\tau]
       \ge0.9\left(1-\frac{26}{27}\right)
       =\frac1{30}.
    \]
\end{proof}

It remains to convert \cref{lem:sync-set-size-expectation} into an MPC algorithm that computes a $\tau$-synchronizing set of bounded size in $\Oh(\lg_\Mem n)$ communication rounds with high probability.

\begin{proof}[Proof of \cref{lm:randomized-synch-set}]
    First, we distribute the text $T$ in a convenient way.
    Let $fr_i \coloneqq \max\set{0, i \Mem}$ and $to_i \coloneqq \min\set{n, (i + 1) \Mem}$ and send $T\fragmentco{fr_i}{to_i}$ to machine $i$ for every $i \in \fragmentco{0}{\ceil{n / \Mem}}$.
    We say that the $i$-th machine is \emph{responsible} for the fragment $T\fragmentco{fr_i}{to_i}$.
    In a single additional round of communication between neighboring machines we ensure that the $i$-th machine has access to the fragment $T\fragmentco{fr_{i}}{\min\set{to_i+2\tau, n}}$.

    The $0$-th machine chooses $r_k \in \fragmentco{0}{p}$ and $s_k \in \fragmentco{0}{|\mathscr{H}_p|}$ uniformly and independently at random for all $k\in \fragmentco{0}{K}$, with $K \coloneqq \ceil{300 \ln n}$, and broadcasts them alongside $\tau$ to all other machines using routing (\cref{lm:routing}).
    Each pair $(r_k, h_{s_k})$ defines a function $f_k \colon \fragmentcc{0}{n - \tau} \to \fragmentco{0}{U}$.
    Note that the $i$-th machine can locally compute for every $k \in \fragmentco{0}{K}$ the intersection of $\S(f_k)$ with $\fragmentco{fr_i}{to_i}$.
    Furthermore, $f_k$ automatically satisfies the first condition of a weak identifier function, and if it does not satisfy the second condition, some machine can catch that.
    We then compute a value $\alpha_{k, i}$ for every machine $i \in \fragmentco{0}{\ceil{n / \Mem}}$ and every $k \in \fragmentco{0}{K}$, which we set to $28n$ if the $i$-th machine discovered that $f_k$ is not a weak identifier function and to $|\S(f_k) \cap \fragmentco{fr_i}{to_i}|$ otherwise.
    Each machine evaluates the trials sequentially, retaining their seeds and
    one count per trial. There are $K=\Oh(\log n)=\Oh(\Mem)$ such words per
    machine and $K\ceil{n/\Mem}=\Oh(n+\Mem)$ count records in total.
    Thus, this evaluation uses $\Oh(\Mem)$ local memory and $\Oh(n)$ space.
    We aggregate $\sum_i \alpha_{k, i}$ for every $k$ on the $0$-th machine using sorting and prefix sums (\cref{lm:simple-sorting,lm:pref-sums}).
    The $0$-th machine then picks $k$ satisfying $\sum_i\alpha_{k,i}\le27n/\tau$.
    If no such $k$ exists, we immediately report failure.
    Otherwise, the $0$-th machine broadcasts the corresponding value of $k$ to all machines.
    If no failure is reported, each machine reproduces the restriction of $\S(f_k)$ onto the fragment of $T$ it is responsible for.

    The algorithm's communication complexity is dominated by a constant number of calls to the algorithms of \cref{lm:simple-sorting,lm:pref-sums,lm:routing}.
    Thus, the number of communication rounds is bounded by~$\Oh(\lg_\Mem n)$.

    If $f_k$ is not a weak identifier function, we have $\sum_i\alpha_{k,i}\ge28n$, and thus such $k$ can never be chosen.
    Therefore, if we do not report failure, the function $f_k$ is a weak identifier function, and we indeed compute a $\tau$-synchronizing set of size at most $27n/\tau$ due to \cref{lm:wif-sunc}.

    It remains to prove that the probability of failure is bounded by $n^{-10}$.
    The algorithm succeeds if for at least one of $k \in \fragmentco{0}{K}$, the function $f_k$ and the set $\S(f_k)$ satisfy the required conditions.
    By \cref{lem:sync-set-size-expectation}, the probability that it happens for a specific value of $k$ is at least $1/30$.
    We thus conclude that the algorithm fails with probability at most
    \[\left(1-\frac1{30}\right)^{\ceil{300\ln n}}\le n^{-10},\] as claimed.
    \end{proof}

\subsection{Deterministic Construction}

In this section, we describe a deterministic but more involved algorithm for computing a $\tau$-synchronizing set based on deterministic coin tossing and recompression.
The following is the main theorem of this section.

\deterministicsynchset*

Before proving \cref{lm:deterministic-synch-set}, we introduce the concept of deterministic coin tossing.

\begin{lemma}[Universe Reduction] \label{lm:sequence-universe-reduction}
    Given $U \ge 2$ and a sequence $A = (a_0, a_1, \ldots, a_{n-1}) \in \fragmentco{0}{U}^n$ of integers such that no two consecutive values are equal, there is a sequence $B = (b_0, b_1, \ldots, b_{n-1}) \in \fragmentco{0}{2 \ceil{\log U}}^n$ of integers such that no two consecutive values in $B$ are equal, and $b_i$ can be computed based on $a_i$ and $a_{i+1}$ (the latter unless $i=n-1$) and not on the index $i$ itself.
\end{lemma}

\begin{proof}
    For a position $i$, let $x_i$ be the index of the lowest bit in which the binary representations of $a_i$ and $a_{i+1}$ differ and $y_i$ be the value of the $x_i$-th bit in $a_i$.
    (Here we set $a_n \coloneqq (a_{n-1} + 1) \bmod U$.)
    We define $b_i \coloneqq 2 x_i + y_i$.
    It is clear that either $x_i \neq x_{i+1}$ or $y_i \neq y_{i+1}$ for all $i<n-1$, and thus no two consecutive values in the new sequence are equal.
    Furthermore, we have $b_i < 2 \ceil{\log U}$.
\end{proof}

\begin{lemma}[Deterministic Coin Tossing, \cite{CV86}] \label{lm:coin-tossing}
    Given $U\ge2$ and a sequence $A = (a_0, a_1, \ldots, a_{n-1}) \in \fragmentco{0}{U}^n$ such that no two consecutive values are equal, there is a set $X \subseteq \fragmentco{0}{n - 1}$ of size at least $\floor{n / 16}$ such that no two consecutive indices belong to $X$ and for every $i \in \fragmentco{0}{n-1}$ we can decide whether $i \in X$ based solely on $a_{i}, a_{i+1}, \ldots, a_{i+\Oh(\log^* U)}$ (truncated at $a_{n-1}$) and not on the index $i$ itself.
    Furthermore, $X \cap \fragmentco{i}{i+15} \neq \emptyset$ for every $i \in \fragmentcc{0}{n-16}$.
\end{lemma}

\begin{proof}
    Starting with $A$ and repeatedly applying \cref{lm:sequence-universe-reduction} $O(\log^* U)$ times, we build a sequence $B = (b_0, b_1, \ldots, b_{n-1}) \in \fragmentco{0}{8}^n$.
    We include $i \in \fragmentcc{0}{n - 3}$ in $X$ if and only if $b_i < b_{i+1}$ and $b_{i+2} < b_{i+1}$.
    Clearly, no two consecutive indices belong to $X$.
    Furthermore, among every $16$ consecutive values there is always an
    internal strict local maximum, so $|X|\ge\floor{n/16}$.
\end{proof}

We now turn our attention to the proof of \cref{lm:deterministic-synch-set}.
Throughout the proof, we assume that $\tau\ge1200$.
We take care of the constant-$\tau$ case at the end of the proof.
We first describe a sequential nondeterministic construction, prove its correctness, and later explain how to get rid of nondeterminism and implement the algorithm in the MPC model.

\subsubsection{Sequential Nondeterministic Construction}
The algorithm starts by iteratively compressing the text $T$.
At every iteration $t$, the text is decomposed into phrases $\row{A^t}{0}{m_t-1}$.
Initially, we have $m_0 = |T|$, and every phrase $A^0_i$ consists of a single symbol of $T$.
The phrases at iteration $t+1$ are obtained as concatenations of phrases at iteration $t$.
Roughly speaking, the iterative compression process stops when $m_t$ becomes bounded by $\Oh(n / \tau)$.
We then build the synchronizing set guided by $A^\beta$ where $\beta$ is the total number of iterations.
The algorithm is inspired by the synchronizing set construction of~\cite{KRRW24} and adapted to the local nature of the MPC model.

\newcommand{\lbl}{\operatorname{label}}
\newcommand{\opbr}{\textcolor{orange}{\bm\langle}}
\newcommand{\clbr}{\textcolor{orange}{\bm\rangle}}
For every phrase $A^t_i$, define its \emph{label} $\lbl(A^t_i)$ as follows:
\begin{itemize}
    \item If $t = 0$, set $\lbl(A^t_i) \coloneqq A^t_i$;
    \item If $t \ge 1$ and $A^t_i$ is obtained from a single phrase $A^{t-1}_j$, set $\lbl(A^t_i) \coloneqq \lbl(A^{t-1}_j)$;
    \item If $t \ge 1$ and $A^t_i$ is a concatenation of $A^{t-1}_j, \ldots, A^{t-1}_k$ for $j < k$, set \\$\lbl(A^t_i) \coloneqq t \opbr\lbl(A^{t-1}_j)\clbr\cdots\opbr\lbl(A^{t-1}_k)\clbr$.
\end{itemize}
A label has $\Oh(|A^t_i|)$ tokens: its parse tree has $|A^t_i|$
leaves and every internal node has at least two children. Each token occupies
$\Oh(\log n)$ bits, including iteration numbers and delimiters.
Use one fixed injective integer encoding of these token strings and one
common universe bound $2^{\Oh(n\log n)}$ for all potential labels.
Equal labels mean that the corresponding fragments have the same symbols
and the same parsing history.

Each iteration of the compression process is either a \emph{run-length encoding step} (even iterations) or a \emph{pairing step} (odd iterations).
Let $\alpha \coloneqq 32 / 31$.
For an iteration $t$, let $\ell_t \coloneqq \alpha^{\floor{t/2}}$ and say that a phrase $A^t_i$ is \emph{heavy} if $\len(A^t_i) > \ell_t$ and \emph{light} otherwise.
In the run-length encoding step, we replace every maximal run of equal-label light phrases in $A^t$ with a new phrase.
In the pairing step, we merge some pairs of neighboring light phrases of $A^t$.

We now describe how a pairing step decides which light phrase pairs to merge in more detail.
In total, we have $\beta \coloneqq 2 \floor{\log_{\alpha} (\tau / 1200)}$ iterations.
Choose $F=\Oh(\log^* n)$ large enough to bound the context of
\cref{lm:coin-tossing} on the common label universe.
While $\ell_t \le \tau / (200 F)$, we use the pairing step of the first type, which we call deterministic.
The remaining pairing steps are of the second type, which we call nondeterministic.
The two pairing step types are implemented as follows.
\begin{itemize}
\item \textbf{Deterministic Pairing Step.}
    For every maximal substring of light phrases of $A^t$, run the deterministic coin-tossing algorithm of \cref{lm:coin-tossing} over the labels of the phrases interpreted as integers, and for every picked index $i$, merge $A^t_i$ and $A^t_{i+1}$.
\item \textbf{Nondeterministic Pairing Step.}
    Let $U_0$ be the common label universe bound, let $U_{r+1}\coloneqq 2\ceil{\log U_r}$ for $r\ge0$, and let $U\coloneqq U_5=\Oh(\log\log\log\log n)$.
    For every maximal substring of light phrases of $A^t$, apply the universe reduction of \cref{lm:sequence-universe-reduction} over the labels of the phrases five times, which maps them into $\fragmentco{0}{U}$.
    Interpret the next $U$ bits of the nondeterministic hint as a subset $X$ of $\fragmentco{0}{U}$.
    Pair $A^t_i$ and $A^t_{i+1}$ if and only if both phrases are light, and after the universe reduction, the reduced value of $\lbl(A^t_i)$ belongs to $X$ while the reduced value of $\lbl(A^t_{i+1})$ does not.
\end{itemize}

At the end of the compression procedure, let $\P \subseteq \fragmentco{0}{n}$ be the set of all phrase starting indices of $A^\beta$.
Define the $\tau$-synchronizing set $\S$ consisting of all positions $i \in \fragmentcc{0}{n-2 \tau}$ such that one of the following three conditions holds:
\begin{enumerate}
    \item $i + \tau \in \P$ and $\per(T\fragmentco{i}{i+2\tau}) > \tau / 3$;
    \item  $\per(T\fragmentco{i+1}{i+\tau+1}) \le \tau / 3$ and $\per(T\fragmentco{i}{i+\tau+1}) > \tau / 3$;
    \item  $\per(T\fragmentco{i+\tau - 1}{i+2 \tau - 1}) \le \tau / 3$ and $\per(T\fragmentco{i + \tau - 1}{i+2\tau}) > \tau / 3$.
\end{enumerate}

\subsubsection{Correctness Proof}
The applications of \cref{lm:sequence-universe-reduction,lm:coin-tossing} are valid because we run a run-length encoding step before every pairing step.
We now prove that $\S$ is a $\tau$-synchronizing set.

\paragraph{Consistency property of the synchronizing set}
Consider two indices $i$ and $j$ satisfying $T\fragmentco{i}{i+2\tau}=T\fragmentco{j}{j+2\tau}$ and $i \in \S$.
We prove that $j \in \S$.
If $i$ satisfies the second or the third condition from the definition of $\S$, the condition $i \in \S$ only depends on the content of $T\fragmentco{i}{i+2\tau}$, and $j \in \S$ follows.
Otherwise, we have $i + \tau \in \P$ and $\per(T\fragmentco{i}{i+2\tau}) > \tau / 3$.
It remains to prove that $j + \tau \in \P$.
Roughly speaking, at each iteration of the iterative compression, which phrase each position $k$ belongs to is a local property depending on a context of some size around $k$.
The context size grows but at the end stays below $\tau$.
As the contexts around positions $i+\tau$ and $j+\tau$ coincide, the claim follows.

We now formally prove this property.
A \emph{cut} of $A^t$ is the start of a phrase of $A^t$ or the position $n$.
The \emph{parse} of an interval $I\subseteq\fragmentcc{0}{n}$ at iteration $t$ consists of the cuts of $A^t$ in $I$ and, for each pair of consecutive such cuts $p<q$, the label of the phrase $T\fragmentco{p}{q}$.
We say that $I$ and $I+\Delta$ \emph{parse identically} at iteration $t$ if their cuts correspond under translation by $\Delta$ and the corresponding labels agree.

Let
\[
    \rho_t \coloneqq
    \begin{cases}
        2, & \text{if iteration $t$ is a run-length encoding step};\\
        F, & \text{if iteration $t$ is a deterministic pairing step};\\
        6, & \text{if iteration $t$ is a nondeterministic pairing step}.
    \end{cases}
\]
Let $R_t \coloneqq \sum_{i=0}^{t-1} \rho_i \ell_i$ be the \emph{compression context radius} of iteration $t$.
The property $j + \tau \in \P$ follows immediately from the following two lemmas.

\begin{lemma}\label{lm:lim-R}
    $R_\beta \le \tau / 2$.
\end{lemma}

\begin{proof}
    Let $2z+1$ be the last iteration with a deterministic pairing step.
    If none exists, set $z=-1$ and interpret empty sums as zero.
    We have
    \[R_\beta = 2 \sum_{i=0}^{\floor{(\beta - 1) / 2}} \ell_{2i} + F \sum_{i=0}^{z} \ell_{2i+1} + 6 \sum_{i=z+1}^{\floor{\beta/2}-1} \ell_{2i+1}.\]
    The last iteration with a deterministic pairing step (when $z\ge0$) satisfies $\ell_{2z+1} \le \tau / (200 F)$.
    Hence, for $z\ge0$, we have \[\sum_{i=0}^z \ell_{2i+1} \le \alpha \ell_{2z+1} / (\alpha - 1) \le \tau / (5 F).\]
    For $z=-1$, the sum is zero and satisfies the same final bound.
    Analogously,
    \[\sum_{i=0}^{\floor{(\beta-1) / 2}} \ell_{2i} \le \ell_\beta / (\alpha - 1) \le \tau / 37.\]
    Therefore, $R_\beta \le 2 \tau / 37 + F \tau / (5F) + 6 \tau / 37 \le \tau / 2$.
\end{proof}

\begin{lemma}\label{lm:id-parse}
     For $t\in\fragmentcc{0}{\beta}$ and $L\ge 2R_t$, let $I_t(x)\coloneqq\fragmentcc{x+R_t}{x+L-R_t}$.
     If $T\fragmentco{a}{a+L}=T\fragmentco{b}{b+L}$, then $I_t(a)$ and $I_t(b)$ parse identically at iteration~$t$.
     Moreover, the parse of $I_t(a)$ at iteration $t$, with cut positions relative to $a$, can be computed from $n$, $t$, $\tau$, the hint, and the fragment $T\fragmentco{a}{a+L}$.
\end{lemma}

\begin{proof}
    We prove both claims by induction on $t$.
    For $t=0$, every position in $\fragmentcc{a}{a+L}$ is a cut and the labels are the characters of $T\fragmentco{a}{a+L}$.

    Assume that the lemma holds for some $t<\beta$ and let $L\ge 2R_{t+1}$.
    We show how to compute the parse of $I_{t+1}(a)$ from the parse of $I_t(a)$ and the hint.
    Since compression only removes cuts, we first determine which cuts of $A^t$ in $I_{t+1}(a)$ survive.
    For each such cut $p$, we have $0<p<n$ and
    \[
        J\coloneqq\fragmentcc{p-\rho_t\ell_t}{p+\rho_t\ell_t}\subseteq I_t(a),
    \]
    since $R_{t+1}=R_t+\rho_t\ell_t$.
    Each phrase adjacent to $p$ is light exactly when its other cut is within $\ell_t$ positions of $p$.
    Thus, the parse of $J$ tells us which of these phrases are light and gives the label of each light phrase.
    If either phrase is heavy, $p$ survives.
    If both are light and $t$ is a run-length encoding step, $p$ survives if and only if their labels differ.

    Now, assume that both phrases are light and $t$ is a pairing step.
    The cut $p$ survives if and only if the two phrases are not paired.
    The deterministic test uses its fixed context of at most $F$ phrase
    positions. In the nondeterministic test, five reductions use the preceding
    phrase and at most six phrases starting at or to the right of $p$.
    Each light phrase has length at most $\ell_t$.
    For each $k\in\fragmentcc{1}{\rho_t}$, the $k$-th consecutive light phrase starting from $p$, if it exists, ends at or before $p+k\ell_t\le p+\rho_t\ell_t$.
    Thus, we can read the required labels or detect where the sequence of light phrases ends.
    Hence, the parse of $J$ and the hint suffice for either test.

    For any two consecutive surviving cuts in $I_{t+1}(a)$, the parse of $I_t(a)$ gives the labels of all phrases of $A^t$ between them.
    These determine the label of the resulting phrase.
    By the induction hypothesis, this computes the parse of $I_{t+1}(a)$ from the stated input.
    Since the computation uses positions only through their offsets from $a$, equal fragments yield identical parses.
\end{proof}

\paragraph{Density property of the synchronizing set}
Having proven that $\S$ satisfies the consistency property of a $\tau$-synchronizing set, we now prove the density condition.
If $i \in \R$, then all $j \in \fragmentco{i}{i+\tau}$ satisfy $\per(T\fragmentco{j}{j+2\tau}) \le \tau / 3$, and thus do not belong to $\S$ by definition.
Conversely, assume that $i \in \fragmentcc{0}{n - 3 \tau + 1}$ and $i \notin \R$.
First, we consider the case $\per(T\fragmentco{i+\tau - 1}{i+2\tau}) \le \tau / 3$.
Let $T\fragmentco{p}{q}$ be the longest extension of $T\fragmentco{i+\tau - 1}{i+2\tau}$ with the same period.
Note that, as $i \notin \R$, either $p > i$ or $q < i + 3 \tau - 1$.
If $p > i$, then $p - 1$ satisfies the second condition from the definition of $\S$ due to the periodicity lemma (\cref{lm:periodicity}).
Otherwise, if $q < i + 3 \tau - 1$, then $q - 2 \tau + 1$ satisfies the third condition from the definition of $\S$.

It remains to consider the case $\per(T\fragmentco{i+\tau - 1}{i+2\tau}) > \tau / 3$.
If there is some $j \in \fragmentco{i+\tau}{i+2\tau} \cap \P$, then $j-\tau \in \S$ because $\per(T\fragmentco{j-\tau}{j+\tau}) \ge \per(T\fragmentco{i+\tau - 1}{i+2\tau}) > \tau / 3$.
Otherwise, at the end of the iterative compression the whole segment $\fragmentco{i+\tau-1}{i+2\tau}$ is covered by a single phrase $A^\beta_k$.
We have $\len(A^\beta_k) \ge \tau + 1 > 2 \ell_{\beta}$.
Thus, $A^\beta_k$ is a heavy phrase.
Consider the iteration~$t$ at which phrase $A^\beta_k$ was created.
Iteration $t$ had to be a run-length encoding step because a pairing step cannot create a phrase of length above $2\ell_t$.
As we only perform run-length encoding on light phrases, we have $\per(T\fragmentco{i+\tau-1}{i+2\tau}) \le \ell_t \le \tau / 3$, which contradicts the condition $\per(T\fragmentco{i+\tau - 1}{i+2\tau}) > \tau / 3$.

\subsubsection{Proof of the Size Bound}

We start by bounding $|\P|$.

\begin{lemma}
    There is a nondeterministic hint such that
    $|\P| = \Oh(\frac{n}{\tau})$.
\end{lemma}

\begin{proof}
    Let $\P_t$ be the set of the starting positions of all phrases in $A^t$.
    We track how the number $|\P_t|$ changes over time.
    We prove by induction that there exists a nondeterministic hint such that $|\P_t| \le 33 n / \ell_t$ holds for all $t$.
    Initially, we have $|\P_0| \le n \le 33n= 33n/\ell_0$.
    Assume that $|\P_t| \le 33 n / \ell_t$ holds for some nondeterministic hint.
    We prove that $|\P_{t+1}| \le 33n / \ell_{t+1}$ also holds for some nondeterministic hint.

    If $t$ is a run-length encoding step, the left-hand side of the inequality can only decrease while the right-hand side stays unchanged.
    We now assume that $t$ is a deterministic pairing step.
    Let $h$ be the number of heavy phrases.
    The remaining light phrases form at most $h+1$ contiguous groups of sizes $k_1,\ldots,k_g$.
    Note that $h \le n/ \ell_{t}$ holds because each heavy phrase has length above $\ell_{t}$.
    Moreover, $\ell_{t+1}=\alpha\ell_t$ and
    $\ell_{t+1}\le \ell_\beta\le \tau/1200\le n/2400$.
    Due to the density condition of \cref{lm:coin-tossing}, we bound
    \begin{align*}
        |\P_{t+1}|
        &\le h + \sum_{j=1}^{g} (k_j - \floor{k_j / 16})
        \le h + \frac{15}{16}\sum_{j=1}^{g} k_j + \frac{15}{16}g\\
        &\le \frac{15}{16}|\P_t|+h+\frac{15}{16}
        \le \frac{15}{16}|\P_t|+\frac{33n}{31\ell_{t+1}}
        \le \frac{30}{31}\cdot\frac{33n}{\ell_{t+1}}
            +\frac{33n}{31\ell_{t+1}}
        = \frac{33n}{\ell_{t+1}}.
    \end{align*}

    The remaining case is that $t$ is a nondeterministic pairing step.
    If we pick a uniformly random set $X$, each adjacent pair of light phrases is paired with probability $1 / 4$.
    Therefore, we have
    \[
        \Exp [|\P_{t+1}|]
        \le h + \sum_{j=1}^{g} (k_j - (k_j - 1) / 4)
        \le \frac34|\P_t|+\frac12h+\frac14
        \le \frac{15}{16}|\P_t|+h+\frac{15}{16}
        \le \frac{33n}{\ell_{t+1}}
    \]
    by linearity of expectation, similarly to the deterministic case.
    Therefore, there exists a nondeterministic hint achieving $|\P_{t+1}| \le 33n / \ell_{t+1}$.

    At the end of the iterative compression, we have $|\P_\beta| = \Oh(n/ \ell_{\beta}) = \Oh(n/\tau)$.
\end{proof}

It remains to bound $|\S \setminus (\P - \tau)|$ where $\P - \tau \coloneqq \setof{p - \tau}{p \in \P}$.
Due to \cite[Fact 2.6]{KRRW24}, every two positions $i$ and $j$ satisfying the second condition from the definition of $\S$ are at least $\tau / 3$ positions apart.
The same holds for every two positions satisfying the third condition from the definition of $\S$.
Therefore, for every index $i \in \fragmentco{0}{n}$, there are at most $12$ elements of $\S \setminus (\P - \tau)$ in $\fragmentoc{i-2\tau}{i}$.
Hence, we obtain $|\S \setminus (\P - \tau)| \le \frac{12n}{\tau}$.
Consequently, there exists a nondeterministic hint such that $|\S|= \Oh(\frac{n}{\tau})$ holds.

\paragraph{MPC implementation of the algorithm}
We start by bounding the number of nondeterministic bits we use.
At the first nondeterministic pairing step we have $\ell_t > \tau / (200 F) = \Omega(\tau / \log^* n)$.
At the final iteration we have $\ell_\beta \le \tau / 1200$.
Therefore, there are $\Oh(\log \log^* n)$ nondeterministic pairing steps in total, each using $U=\Oh(\log\log\log\log n)$ nondeterministic bits.
The number of hints is
$2^{\Oh(\log\log\log\log n\cdot\log\log^* n)}=o(\log n)=o(\Mem)$.

We now proceed to explain how to implement the described algorithm in the MPC model without nondeterminism.
First, distribute the text $T$ in a convenient way.
Let $fr_i \coloneqq \max\set{0, i \Mem}$ and $to_i \coloneqq \min\set{n, (i + 1) \Mem}$ and send $T\fragmentco{fr_i}{to_i}$ to machine $i$ for every $i \in \fragmentco{0}{\ceil{n / \Mem}}$.
We say that the $i$-th machine is \emph{responsible} for the fragment $T\fragmentco{fr_i}{to_i}$.
In a single additional round of communication we ensure that the $i$-th machine has access to the fragment $T\fragmentco{fr_i}{\min\set{to_i+2\tau, n}}$.

Consider an arbitrary machine $i$.
For every choice of the nondeterministic bits, the machine computes $\S \cap \fragmentco{fr_i}{to_i}$.
For that, we first compute $\P \cap \fragmentco{fr_i+\tau}{to_i + \tau}$
restricted to positions in $\fragmentcc{\tau}{n-\tau}$
and then trivially convert it into $\S \cap \fragmentco{fr_i}{to_i}$.
By \cref{lm:id-parse} with $t=\beta$, $a=j-\tau$, and $L=2\tau\ge2R_\beta$, whether $j\in\P$ can be computed from $T\fragmentco{j-\tau}{j+\tau}$, since $j\in\fragmentcc{j-\tau+R_\beta}{j+\tau-R_\beta}$ by \cref{lm:lim-R}.
Processing the iterations $t\in \fragmentcc{0}{\beta}$ one by one and retaining only the current and the next one uses $\Oh(\tau)$ words: the label of each phrase $A^t_i$ consists of $\Oh(|A^t_i|\log n)$ bits, and the phrases contained in $T\fragmentco{j-\tau}{j+\tau}$ have total length at most $2\tau$. Process windows and hints sequentially, retaining one count
per hint. The $H=o(\log n)$ hints thus require $\Oh(\Mem)$ local memory
and $H\ceil{n/\Mem}=\Oh(n+\Mem)$ count records overall.
Therefore, each machine can compute the required portion of $\P$ and
then test the three defining conditions of $\S$ for its candidates in
$\fragmentcc{0}{n-2\tau}$.

We then aggregate the size $|S|$ for every choice of nondeterministic bits on the $0$-th machine using sorting and prefix sums (\cref{lm:simple-sorting,lm:pref-sums}).
Finally, the $0$-th machine uses routing (\cref{lm:routing}) to broadcast to all machines the nondeterministic bits that minimize the size, and after that each machine can recompute its portion of the selected $\tau$-synchronizing set.
The algorithm's communication complexity is dominated by a constant number of calls to the algorithms of \cref{lm:simple-sorting,lm:pref-sums,lm:routing}.
Thus, the number of communication rounds is bounded by $\Oh(\lg_\Mem n)$.

Throughout the proof we assumed that $\tau\ge1200$.
We now remove this assumption.
If $\tau<1200$, the required size bound is automatic, because $|\S|\le n<1200\,n/\tau$.
Hence, we can choose the $\tau$-synchronizing set $\S$ consisting of all positions $i \in \fragmentcc{0}{n-2 \tau}$ such that one of the following three conditions holds:
\begin{enumerate}
    \item $\per(T\fragmentco{i}{i+2\tau}) > \tau / 3$;
    \item $\per(T\fragmentco{i+1}{i+\tau+1}) \le \tau / 3$ and $\per(T\fragmentco{i}{i+\tau+1}) > \tau / 3$;
    \item $\per(T\fragmentco{i+\tau - 1}{i+2 \tau - 1}) \le \tau / 3$ and $\per(T\fragmentco{i + \tau - 1}{i+2\tau}) > \tau / 3$.
\end{enumerate}
Essentially, we take $\P = \fragmentco{0}{n}$.
Computation of $\S \cap \fragmentco{fr_i}{to_i}$ for each machine is now a trivial~task.

This concludes the proof of \cref{lm:deterministic-synch-set}.

\section{String Sorting}\label{sec:sorting}

\subsection{Sorting Large Objects}

Here, we describe an algorithm for sorting variable-size objects.
We define the \emph{identifier} of an object as the pair consisting of: (a) the identifier of the machine that initially stores the first word of the object's representation; and (b) the index where that word is stored therein.
At any time, each machine storing an object's first word also stores the object's identifier.
Whenever necessary, we resolve ties between objects consistently using their identifiers as secondary keys.

\largeobjectsorting*

\begin{proof}
    We first sort the objects and then compute their names from the sorted order.

    Fix a constant $C\ge1$ such that every object has size at most $C\sqrt{\Mem}$.
    If $\Mem\le 16C^2$, every object has size at most $4C^2=\Oh(1)$, so \cref{lm:simple-sorting} sorts the objects within the claimed bounds.
    For the remainder of the sorting step, we assume that $\Mem > 16C^2$.
    We say that a set of objects is \emph{nicely distributed} with respect to a partition of objects if each part of total size $w$ is stored on a contiguous range of $\Oh(1+w/\Mem)$ machines, with each object stored entirely on one machine, and boundary machines possibly shared between parts.
    If a part is a sorted list, we additionally require that it is stored in list order across its range and that every contiguous sublist of total size $w$ occupies $\Oh(1+w/\Mem)$ machines.

    We first place the objects on a contiguous range of $\Oh(1+\Tot/\Mem)$ machines, with each object stored entirely on one machine.
    This can be achieved in $\cO(\lg_\Mem \Tot)$ rounds using $\cO(\Tot)$ space by: (a) sorting each word of an object's representation with respect to the identifier of the object it corresponds to (using \cref{lm:simple-sorting}) as primary key and its order in that representation as secondary key;
    (b) routing the word with rank $\rho$ to the $\floor{\rho/\Mem}$-th machine; and
    (c) assigning each object that is split between two machines with consecutive identifiers to the one with the smaller identifier.
    Since $C\sqrt{\Mem}<\Mem/4$, each object crosses at most one machine boundary. Moving the suffix of a split object to the machine on its left adds fewer than $\Mem/4$ words to that machine.

    Now, each machine first sorts the objects it stores locally.
    We then iteratively apply the $r$-way merging procedure encapsulated in the following claim in a bottom-up fashion.

\begin{claim}\label{claim:multi_way_merge_general}
Suppose that we are given $r \leq \ceil{\sqrt[4]{\Mem}}$ sorted lists of objects of total size $\Tot$, where each object is of size at most $C\sqrt{\Mem}$.
Further, suppose that the objects in the union of the given lists are nicely distributed with respect to the partition induced by the lists.
Then, the given lists can be merged into a single sorted list in $(\lg_{\Mem} \Tot)^{\Oh(1)}$ rounds of communication using $\cO(\Tot)$ space so that the merged list is nicely distributed.
\end{claim}
\begin{claimproof}
    First, if $\Tot\le C\Mem$,
    we route all objects to a single machine in one round of communication and merge the lists locally.

    Henceforth, we assume that $\Tot>C\Mem$.
    Let $k \coloneqq \ceil{\sqrt[4]{\Mem}}$ and $q\coloneqq \ceil{k/2}$.
    Using prefix sums of the local object counts, we partition each of the given lists into consecutive blocks of $q$ objects and possibly one trailing block of fewer than $q$ objects.
    For every full block of $q$ objects, we select (sample) an object of minimum size, breaking ties arbitrarily.
    Each block has total size $\cO(q\sqrt{\Mem})=\cO(\Mem^{3/4})$, so the block is stored across $\Oh(1)$ machines, which can coordinate to pick a smallest object in $\Oh(1)$ rounds.

    In each input list, there are at most $2q-2\le k-1$ unsampled objects between two consecutive samples in the same list: at most $q-1$ after the first sample within its block and at most $q-1$ before the next sample within the next block.
    The same bound applies before the first sample and after the last sample, where the latter case also uses that, if no object is sampled from the trailing block, then the trailing block has at most $q-1$ objects.
    Consequently, the sampled objects partition each of the input lists into sublists of size at most $k-1$ each.
    At least one list contains a full block. Otherwise, each of the $r$ lists would contain at most $q-1$ objects, giving at most $r(q-1)\le k(k-1)/2<\sqrt{\Mem}$ objects in total. Since each object has size at most $C\sqrt{\Mem}$, this would contradict
$\Tot>C\Mem$.

    The total size of the sampled objects is $\Oh(\Tot/k)$.
    Indeed, the total size of each block is at least~$q$ times the size of its sample, so the sampled total size is at most $\Tot/q$.
    Summing over all full blocks of all lists gives sampled total size
    $\Oh(\Tot/q)=\Oh(\Tot/k)$.  The number of samples is also
    $\Oh(\Tot/k)$, since every object has positive size.  The sampled objects
    from each input list remain sorted, so they form at most $r$ sorted sample
    lists of total size $\Oh(\Tot/k)$; we merge these sample lists recursively.
    For the recursive call, we copy the sample lists to a fresh cluster of machines so that they are nicely distributed. Using prefix sums of the sample sizes in list order and routing, this takes $\Oh(\lg_\Mem \Tot)$ rounds and $\Oh(\Tot)$ total space.
    In each recursive call, the instance size shrinks by a factor of $\Omega(k) \ge \Omega(\sqrt[4]{\Mem})$.
    Thus, the depth of the recursion is $\cO(\lg_\Mem \Tot)$ and, since we use space proportional to the total size of the objects to be sorted in each level, the total memory usage is~$\cO(\Tot)$.

    After merging the samples, we build a $\ceil{\sqrt \Mem}$-ary B-tree on top of the sorted list of samples; the rank of each sample determines the nodes that store it. Each node occupies $\Oh(\Mem)$ words, and we pack the nodes into $\cO(\lceil\Tot/(k\Mem)\rceil)$ machines by sorting and prefix sums in $\cO(\lg_\Mem\Tot)$ rounds, using $\cO(\Tot/k)$ auxiliary space.
    The tree is searched level by level using \cref{lm:routing}.
    A machine storing an object keeps a constant-sized search state for it,
    consisting of the current tree node and an identifier of the best sample predecessor found
    so far.  In one search step, the object representation, whose size is
    $\Oh(\sqrt{\Mem})$, together with this state forms the key of a routing
    query.
    The message addressed by the query is the memory block containing the current tree node.
    The function in \cref{lm:routing} scans that node, compares the object with the separators stored there, and returns the next child and the updated predecessor; at a leaf, it returns the predecessor of the object among all samples.
    Since the total query size at every level is $\Oh(\Tot)$ and the tree height
    is $\Oh(\lg_\Mem\Tot)$, the entire B-tree search takes
    $(\lg_\Mem \Tot)^{\cO(1)}$ rounds of communication and does not
    asymptotically increase the space usage.
    The predecessor in the sample list identifies one of the buckets between consecutive samples, with two additional sentinel buckets before the first and after the last sample.

    Using sorting and prefix sums, we compute the total size of every nonempty bucket and assign it to machine $\floor{p/\Mem}$, where $p$ is the total size of the preceding buckets.
    Each object learns the machine assigned to its bucket with one query to \cref{lm:routing} and is sent there. A machine receives less than $\Mem$ words plus one bucket, so it now suffices to prove that each bucket has total size $\cO(\Mem)$.
    Fix an input list $L$ and a bucket between two consecutive samples in the
    global sample order, including the two sentinel buckets.  If $L$ has no
    sample, then it has fewer than $q=\Oh(k)$ objects.  Otherwise, within $L$,
    the density property proved above implies that the portion of $L$ assigned
    to any one bucket contains $\Oh(k)$ objects.
    Thus, every bucket receives $\Oh(k)$ objects from each input list.
    Hence, the total number of elements any bucket receives is
    $\cO(r \cdot k) \in \cO(\sqrt \Mem)$.
    Since each object is of size $\cO(\sqrt{\Mem})$, the total size of every bucket is indeed $\cO(\Mem)$.
    Hence, the packed bucket allocation uses $\cO(\Tot)$ total space and $\cO(\Tot/\Mem)$ machines.
    To complete the sorting step, each machine locally sorts all the objects assigned to it.

    Finally, using the prefix-sums primitive (\cref{lm:pref-sums}), we compute, for each machine, the total number of elements in machines with smaller identifiers.
    Each machine then adds this offset to the local rank of each of its sorted objects, thereby
    computing the global rank of each object after another $\cO(\lg_{\Mem} \Tot)$ rounds within the $\cO(\Tot)$ space bound.
\end{claimproof}

We apply \Cref{claim:multi_way_merge_general} repeatedly in a bottom-up fashion.
Let $r \coloneqq \ceil{\sqrt[4]{\Mem}}$.
At each level of the merge tree, we partition the available sorted lists into batches of (at most) $r$ lists and merge them in parallel.
At level~$j$ of the merge tree, each sorted list (apart from possibly the last one) has $\Omega(r^j \cdot \sqrt \Mem)$ elements.
The total height of the merge tree is thus in
\[ \cO\left(\log_r \left(\frac{\Tot}{\sqrt \Mem}\right)\right)  \in \cO(\lg_\Mem \Tot).\]
The stated number of communication rounds and total space usage for sorting the objects follow directly by \Cref{claim:multi_way_merge_general}.

After sorting, equal objects are stored consecutively.
We compare each object with its predecessor, mark the first object of every
equal-object run, and use \cref{lm:pref-sums} to assign to each object the
number of runs that start before its own run.  This value is precisely the
number of distinct objects strictly smaller than the current object.  The
procedure takes $\Oh(\lg_\Mem\Tot)$ additional rounds and is performed within
$\cO(\Tot)$ space.  The sorted order, together with these values, is exactly
the collection $(j,i_j,t_j)_{j=0}^{n-1}$ required in the \LOS problem statement.
\end{proof}

\subsection{String Sorting}

\augmstringsorting*

\begin{proof}
Let the input strings be $S_0,\ldots,S_{n-1}$.
We first compute the sorted order of the strings and their lexicographic names,
and then compute the LCP of each pair of adjacent strings in that order.

For each string, we store a constant-size record containing its identifier
and length. We say that a collection $X_0,\ldots,X_{m-1}$ of strings is \emph{nicely distributed} if the
character at each position $\rho$ of the concatenation $X_0\cdots X_{m-1}$
is stored on machine $\floor{\rho/\Mem}$, with positions numbered from zero.
Thus, every nonempty substring of length $w$ is distributed among
$\Oh(1+w/\Mem)$ consecutive machines.

We make the input collection nicely distributed by sorting all characters
by string identifier and then by offset within the string, and routing the
character of rank $\rho$ to machine $\floor{\rho/\Mem}$.
This takes $\Oh(\lg_\Mem(n+\Tot))$ rounds and $\Oh(n+\Tot)$ space,
including the $\Oh(n)$ space for the string records.

We now build a collection of reduced strings over an integer alphabet.  The
invariant is that, for all input indices $i,j$, we have $S_i < S_j$ if and only if $T_i < T_j$. Initially, $T_i=S_i$.
We use the classical renaming technique~\cite{KMR72}, following its use
for string sorting in the congested clique by Golan and
Kraus~\cite[Section~3]{DBLP:conf/cpm/0001K25}.

\begin{claim}\label{claim:rename}
Given a nicely distributed collection $T_0,\ldots,T_{n-1}$ of total length
$\Oh(\Tot)$ and maximum length $L$, we can replace it with a nicely distributed
collection $T'_0,\ldots,T'_{n-1}$ of total length $\Oh(\Tot)$ and maximum
length at most $\ceil{L/\sqrt{\Mem}}$ in $(\lg_\Mem (n+\Tot))^{\Oh(1)}$ rounds, while
preserving the lexicographic order of the current collection.
\end{claim}
\begin{claimproof}
Partition every nonempty string $T_i$ into consecutive blocks of length
$\ceil{\sqrt{\Mem}}$, except that the last block may be shorter.  Empty strings
produce empty block sequences.  Each block has size $\Oh(\sqrt{\Mem})$, so all
blocks can be sorted using \cref{lem:sort_objects}.  Let $r(B)$ be the name of
block $B$, that is, the number of distinct blocks strictly smaller than $B$.
Replace
\[
    T_i=B_{i,0}B_{i,1}\cdots B_{i,q_i-1}
    \qquad\text{by}\qquad
    T'_i\coloneqq r(B_{i,0})r(B_{i,1})\cdots r(B_{i,q_i-1}).
\]
Because the block names preserve the lexicographic order of blocks,
the first block on which two old strings differ determines the first symbol on
which the corresponding new strings differ, with the same comparison outcome.
If all corresponding blocks agree, then the string with fewer blocks is a
proper prefix of the other whenever the block counts differ, and the strings
are equal otherwise.
Hence, lexicographic order is preserved.
The total number of new symbols is the number of blocks, hence $\Oh(\Tot)$,
and the maximum length is at most $\ceil{L/\sqrt{\Mem}}$.  We retain the
$\Oh(n)$ auxiliary string records, including the records of empty strings.
We make the reduced collection nicely distributed by sorting the new symbols
by string identifier and block number and routing the symbol of rank $\rho$
to machine $\floor{\rho/\Mem}$. This takes $\Oh(\lg_\Mem(n+\Tot))$ rounds
and $\Oh(n+\Tot)$ space.
\end{claimproof}

We iteratively apply \cref{claim:rename} until every reduced string has length at most
$\ceil{\sqrt{\Mem}}$, which takes $\Oh(\lg_\Mem (n+\Tot))$ iterations.  We then sort
the reduced strings using \cref{lem:sort_objects}, representing every string
by the words of the reduced string plus one constant-size record.
Thus, empty strings are represented explicitly, the largest object has size
$\Oh(\sqrt{\Mem})$, and the total object size is $\Oh(n+\Tot)$.
Since the invariant preserves the lexicographic order, the returned triples $(j,i_j,t_j)$ are also the correct sorted order and names for the original strings.

It remains to compute
$\ell_j=\operatorname{lcp}(S_{i_j},S_{i_{j-1}})$ for $j\in \fragmentco{1}{n}$.
For such $j$, let $h_j=\min\{|S_{i_{j-1}}|,|S_{i_j}|\}$.
Then, $\ell_j$ is the smallest $q\in\fragmentco{0}{h_j}$ such that
$S_{i_{j-1}}\position{q}\ne S_{i_j}\position{q}$, with $\ell_j=h_j$ if there is no such $q$.
Hence, we compare $S_{i_{j-1}}\position{q}$ with $S_{i_j}\position{q}$ for all
$j\in\fragmentco{1}{n}$ and $q\in\fragmentco{0}{h_j}$, create a record $(j,q)$ for
every mismatch and a record $(j,h_j)$ for every $j$, and set $\ell_j$ to the
smallest second coordinate among the records with first coordinate~$j$.

Every character of the original strings carries its string identifier and its
offset, the keys by which it was sorted when the collection was made nicely
distributed.  Using \cref{lm:routing}, we attach $|S_{i_j}|$ to every triple $(j,i_j,t_j)$.
A prefix-sum shift over the triples, ordered by $j$, then gives  $i_{j-1}$ and
$h_j$ for every $j\in\fragmentco{1}{n}$; we set $h_0\coloneqq0$.  Each machine retrieves
$j$, $h_j$, and $i_{j-1}$ with one query to \cref{lm:routing} (indexed by string identifier) for every string whose
characters it stores.  Then, for every character $S_{i_j}\position{q}$ with
$q<h_j$, the machine storing it retrieves $S_{i_{j-1}}\position{q}$ with another
query to \cref{lm:routing} (with the characters as messages, indexed by string
identifier and offset), compares the two characters, and creates the record $(j,q)$ if they differ.  Finally, we
sort all records (\cref{lm:simple-sorting}); a prefix-sum shift then identifies,
for every $j\in \fragmentco{1}{n}$, the leftmost record with first coordinate~$j$, and the second coordinate of this record gives $\ell_j$.

Each machine stores at most $\Mem$ characters, which belong to at most $\Mem$
strings, so it issues $\Oh(\Mem)$ constant-size queries.  There are at most
$n+\sum_j h_j\le n+\Tot$ records.  Hence, computing all values $\ell_j$ takes
$\Oh(\lg_\Mem(n+\Tot))$ rounds and $\Oh(n+\Tot)$ space.

Combining the sorted triples with these LCP values and $\ell_0=0$ gives the quadruples
required by the \AuSS problem statement.  The algorithm keeps only the original
strings, the current reduced collection, and linear-size auxiliary records, so
the total space is $\Oh(n+\Tot)$.  The number of renaming iterations and all
sorting, routing, and prefix-sum steps contribute $(\lg_\Mem (n+\Tot))^{\Oh(1)}$
communication rounds.
\end{proof}

\section{Simple Randomized Algorithms for Palindromes and Pattern Matching}\label{sec:pals}

In this section, we provide simple, fully scalable, randomized solutions for computing maximal palindromes and for exact pattern matching.

The algorithm of Pissis~\cite[Section~3]{Pissis2026}, restated in \cref{lm:pal-reduction} for any $\Mem \ge 2$, computes all maximal palindromes using two adaptive batches of $\Oh(n/\Mem)$ LCE queries on $X=T\$T^R$, $\Oh(n)$ total space, and $\Oh(\lg_\Mem n)$ rounds for routing. Pissis answers the required queries in $\Oh(1)$ rounds when $\Mem\ge\sqrt n$.
Here, we lift this constraint: we show how to answer $\Oh(n/\Mem)$ $\operatorname{LCE}_X$ queries in $(\lg_\Mem n)^{\Oh(1)}$ communication rounds, for any $\Mem \ge 2$.
This result can be plugged into the proof of \Cref{thm:single-pattern-matching} to obtain the same bounds for pattern matching, for any $\Mem \ge 2$.

We will focus on computing maximal palindromes, and then get the result for pattern matching along the way. For simplicity, we assume that each machine is responsible for a single $\operatorname{LCE}_X$ query. This requires only a constant-factor increase in the number of machines. The algorithm works for any string $X$; write $N=|X|$. In our applications, $X=T\$T^R$ or $X=P\#T$, and $N=\Oh(n)$. Empty batches and inputs fitting on one machine are handled locally, so assume $2\le\Mem\le N$. Our algorithm is \emph{simple} in the sense that it can be implemented using only a few standard primitives: Karp--Rabin fingerprints~\cite{DBLP:journals/ibmrd/KarpR87}, sorting (\Cref{lm:simple-sorting}), and prefix sums/maxima (\Cref{lm:pref-sums}).

\paragraph{Karp--Rabin Fingerprints}
For a prime number \( p \) and an integer \( x \in \mathbb{F}_{p}^{*} \), the Karp--Rabin (KR) fingerprint~\cite{DBLP:journals/ibmrd/KarpR87} of a string \( S \) of length \( n \) is
\[
\phi(S) = \left( \sum_{i=0}^{n-1} S[i] \cdot x^{i} \right) \bmod p.
\]
All powers used below can be computed locally by repeated squaring in constant-word space.
The KR fingerprints for~\( S \) are \emph{collision-free} for equal-length comparisons if
\[
\phi(S[i \dd j]) = \phi(S[i' \dd j']) \implies S[i \dd j] = S[i' \dd j'].
\]
Only equal-length fragments are compared. Rank-compress the alphabet of $X$ to $[1\dd N]$ using sorting and prefix sums. For any fixed positive integer $\gamma$, choose a prime $2N^{\gamma+5}<p<4N^{\gamma+5}$ and choose $x$ uniformly in $\mathbb F_p^*$. An unequal equal-length fragment pair gives a nonzero difference polynomial of degree less than $N$, so its collision probability is at most $(N-1)/(p-1)$~\cite{Schwartz80}. There are at most $N^4$ pairs of nonempty fragments. Hence, with probability at least $1-N^{-\gamma}$, all equal-length fragment comparisons are correct simultaneously, including those chosen adaptively.

\subsection{Preprocessing}

In the MPC model, a designated leader can locally compute the prime $p$ and the base $x$,
and then broadcast both to all other machines in $\Oh(\lg_\Mem n)$ communication rounds using \Cref{lm:pref-sums}.

Recall that the queried string $X$ has length $N$. The prime and base occupy a constant number of words.
We want to compute the KR fingerprint of every prefix of $X$. Each symbol owner locally computes $X[i]x^i\bmod p$. Apply scalar prefix sums under addition modulo $p$ to these values in index order. This can be solved in $\Oh(\lg_\Mem n)$ rounds using \Cref{lm:pref-sums}. We implement this as a distributed array $D=D[0 \dd N)$ of $N$ KR fingerprints. We can then compute the KR fingerprint $\phi(X[i \dd j])$ of any arbitrary fragment $X[i \dd j]$ in $\Oh(1)$ time locally, provided we have $D[j]=\phi(X[0 \dd j])$ and $D[i-1]=\phi(X[0 \dd i-1])$ and the normalization factor $x^{-i}$. Set $D[-1]=0$ for the empty prefix, available locally without a request. Each query owner locally computes and caches the inverse powers for its two suffix positions. The fragment fingerprint is then $(D[j]-D[i-1])x^{-i}\bmod p$. We will use this primitive to check whether any two length-$\ell$ fragments $X[i \dd i+\ell-1]$ and $X[j \dd j+\ell-1]$ are equal.

\subsection{Main Algorithm}

\paragraph{Phases}
We process every $\operatorname{LCE}_X$ query in a sequence of phases.
Note that any LCP length $L$ (i.e., the answer to any $\operatorname{LCE}_X$ query) is at most $N$.
We use the local memory bound $\Mem$ as the base for our representation.
The number of phases (i.e., digits) required to represent $L$ is thus $k \coloneqq \lceil \log_{\Mem} (N+1) \rceil$.
For each phase $m \in [0\dd k)$, the algorithm computes the digit $L_m \in [0\dd \Mem)$. In particular, we have the following representation:
\[
    L = L_{k-1}\Mem^{k-1} + L_{k-2}\Mem^{k-2} + \dots + L_0\Mem^0.
\]

\begin{example}
    Let $N=512$, $L=151$, and $\Mem=5$. Then, $k=4$, and we have:
    \[
        L = L_{3}5^{3} + L_{2}5^{2} + L_1 5^1 + L_0 5^0 = 1\cdot 125 + 1\cdot 25 + 0\cdot 5 + 1\cdot 1 = 151.
    \]
\end{example}

The phases are processed for $m=k-1,k-2,\ldots,0$.
Each machine responsible for an $\operatorname{LCE}_X$ query maintains the partial LCP length $L' \le L$ (initially zero) and the current block size $\Mem^m$.
The machine defines the entire set of checkpoints necessary to resolve the digit $L_m$. Since prefix equality is monotonic, checking prefixes sequentially from longest to shortest is sufficient.
Specifically, the machine prepares checkpoint requests for $c=1$ to $\Mem-1$: $L_{\texttt{target}}(c) = L' + c\Mem^m$ (note that for $c=0$, we simply have $L_{\texttt{target}}(0) = L'$).
For each checkpoint $L_{\texttt{target}}(c)$, the machine generates two index requests to fetch the required prefix KR fingerprints:
\begin{itemize}
    \item Request 1: index $R_c = i + L_{\texttt{target}}(c) - 1$, to fetch $D[R_c] = \phi(X[0 \dd R_c])$,
    \item Request 2: index $R'_c = j + L_{\texttt{target}}(c) - 1$, to fetch $D[R'_c] = \phi(X[0 \dd R'_c])$.
\end{itemize}
If $L_{\texttt{target}}(c)>\min\{N-i,N-j\}$, the checkpoint is treated as failed and no request is sent for it. The zero checkpoint always succeeds and requires no request.

We also need to fetch the prefix KR fingerprints for the indices $i-1$ (if $i > 0$) and $j-1$ (if $j > 0$): $D[i-1] = \phi(X[0 \dd i-1])$ and $D[j-1] = \phi(X[0 \dd j-1])$. Thus, each $\operatorname{LCE}_X$ query $(i, j)$ generates the following set of requests per phase $m$, omitting failed out-of-range checkpoints:
\[
    \{R_c : c \in [1\dd \Mem)\} \cup \{R'_c : c \in [1\dd \Mem)\} \cup \underbrace{\{i-1\}}_{\text{if } i>0} \cup \underbrace{\{j-1\}}_{\text{if } j>0}.
\]

These amount to at most $2(\Mem-1)+2 = \Oh(\Mem)$ requests per $\operatorname{LCE}_X$ query. Across the $\Oh(n/\Mem)$ $\operatorname{LCE}_X$ queries, this yields a total of $\Oh(n/\Mem) \cdot \Oh(\Mem) = \Oh(n)$ requests.

\paragraph{Sort-Propagate-Sort}
In each phase $m$, we perform a routine, called \textsf{Sort-Propagate-Sort}, so that each machine fetches its requested $\Oh(\Mem)$ prefix KR fingerprints from the distributed array $D$:
\begin{enumerate}
    \item For every requested index $R$ (the key) from a machine with ID $q$, we construct a tuple $(q, R, \star)$, where $\star$ is a placeholder for the answer, assumed to be smaller than any actual KR fingerprint.
    \item Sort all $\Oh(n)$ tuples globally in increasing order based on the second coordinate (the key $R$). This takes $(\lg_\Mem n)^{\Oh(1)}$ rounds using \Cref{lm:simple-sorting}.
    \item For each block of identical keys (requests for the same index $R$), the machine storing $D[R] = \phi(X[0 \dd R])$ replaces the placeholder $\star$ with the true value $\phi(X[0 \dd R])$ in the third coordinate of \emph{only} the leftmost tuple in the block.
    Because each element of $D$ is copied to at most one tuple, the communication for the machine holding $D[R]$ is bounded by the $\Oh(\Mem)$ elements it holds locally. Determining which machine holds $D[R]$ is straightforward since $D$ is distributed evenly. Identify each leftmost tuple by comparing adjacent keys, including across machine boundaries. Its holder sends the index and return address to the owner of $D[R]$, which replies to that address. Both transfers take a constant number of rounds: a data owner receives at most one request per local entry, and a tuple holder sends and receives at most one per local tuple.
    \item To propagate the retrieved values to the remaining tuples, we compute prefix maxima over the tuples with respect to the $(R, \text{value})$ pairs in lexicographic order.
    This correctly propagates $D[R] = \phi(X[0 \dd R])$ from the leftmost tuple to all other tuples requesting $D[R]$, because: (i) in Step 2, tuples were sorted in increasing order of $R$; and (ii) the placeholder $\star$ is smaller than any valid KR fingerprint. Consequently, a KR fingerprint $\phi(X[0 \dd R])$ propagates from $(q, R, \phi(X[0 \dd R]))$ to $(q', R', \star)$ if and only if $R = R'$. This step takes $(\lg_\Mem n)^{\Oh(1)}$ rounds using \Cref{lm:pref-sums}.
    \item Sort the tuples globally in increasing order based on the first coordinate $q$, in $(\lg_\Mem n)^{\Oh(1)}$ rounds using \Cref{lm:simple-sorting}. Then, send each tuple to machine $q$; this takes a constant number of rounds since each sender and each query owner handles $\Oh(\Mem)$ words. This completes the communication for phase $m$.
\end{enumerate}

\paragraph{Local Computation}
In each phase $m$, every machine uses the $\Oh(\Mem)$ fetched KR fingerprints to check prefix equality locally. It checks the step sizes $c$ sequentially downwards from $\Mem-1$ to $1$. The machine finds the largest $c \in [1\dd \Mem-1]$ for which the respective KR fingerprint equality holds. If no positive checkpoint succeeds, set $c=0$. This $c$ becomes the digit $L_m$. The machine then updates its known LCP length for the next phase: $L' \coloneqq L' + L_m \Mem^m$. After all $k$ phases are executed, we have $L \coloneqq L' = L_{k-1}\Mem^{k-1} + \dots + L_0\Mem^0$, successfully answering the query.

Condition on the simultaneous collision-free event. Before phase $m$, the invariant is $L'\le L<L'+\Mem^{m+1}$; it holds initially since $L\le N<\Mem^k$. A valid checkpoint succeeds exactly when its target length is at most $L$, and an out-of-range checkpoint cannot satisfy that inequality. The selected digit is therefore $\lfloor(L-L')/\Mem^m\rfloor$, leaving a remainder smaller than $\Mem^m$. Induction gives $L'=L$ after phase zero.

\paragraph{Analysis}
We bound the total number of communication rounds and the total space used. The number of phases is $k = \Oh(\lg_{\Mem} n)$. Within each phase, the \textsf{Sort-Propagate-Sort} procedure uses $(\lg_\Mem n)^{\Oh(1)}$ rounds. Therefore, the overall round complexity is bounded by $(\lg_{\Mem} n)^{\Oh(1)}$.
The total amount of data stored and moved in any round is $\Oh(n)$, distributed over $\Oh(n/\Mem)$ machines. Discard the requests before the next phase. For a general LCE input $T$, take $X=T$ and $N=n$. This yields the following lemma.

\begin{lemma}\label{lm:batched-LCE-rand}
There is an algorithm in the $\Mem$-MPC model for every $\Mem\ge2$ that answers a batch of $\Oh(n/\Mem)$ $\operatorname{LCE}_T$ queries on a string $T$ of length $n$ in $(\lg_{\Mem} n)^{\Oh(1)}$ communication rounds. The algorithm uses $\Oh(n)$ total space and succeeds with high probability.
\end{lemma}

Apply \cref{lm:pal-reduction}, answering its two adaptive batches using \cref{lm:batched-LCE-rand}. Reuse the same fingerprints on $T\$T^R$; their simultaneous guarantee covers all comparisons in both batches. We obtain the following result.

\begin{theorem}
There is an algorithm in the $\Mem$-MPC model for every $\Mem\ge2$ that, given a string $T$ of length $n$, computes all maximal palindromes of $T$ in $(\lg_{\Mem} n)^{\Oh(1)}$ communication rounds using $\Oh(n)$ total space. The algorithm succeeds with high probability.
\end{theorem}

Now, plugging~\Cref{lm:batched-LCE-rand} into the proof of
\Cref{thm:single-pattern-matching} gives also the following result. Answer each of the adaptive batches of that proof in turn; an empty pattern is handled by reporting all text boundaries.

\begin{theorem}
    There is an algorithm in the $\Mem$-MPC model for every $\Mem\ge2$ that, given a text $T$ of length $n$ and a pattern $P$ of length
    $m\le n$, reports all occurrences of $P$ in $T$ in
    $(\lg_\Mem n)^{\Oh(1)}$ communication rounds using $\Oh(n)$ total space. The algorithm succeeds with high probability.
\end{theorem}

\section*{Declarations}

\paragraph{AI usage}
The authors used OpenAI GPT-5.5 via Chat and Codex interfaces while preparing this manuscript.
It was used, under author supervision, to convert high-level descriptions of
key ideas (such as notes and emails exchanged by the authors) into preliminary
\LaTeX{} drafts; further formalize the arguments based on definitions,
lemma statements, and proof outlines suggested by the authors; check and correct local proof details, including parameter choices and calculations; refactor the text to maintain notation consistency; improve the linguistic quality; and perform various low-level editorial tasks.  In particular,
AI assistance was used on large parts of the technical overview, all the recursive
algorithm descriptions and analyses, and for selected applications.  The authors substantially revised and independently verified all AI-generated text.
For the SODA camera-ready version and this full version, they also used OpenAI GPT-6 Astra, GPT-6.1 Sol, GPT-6.2 Astra, GPT-6.2 Sol, GPT-6.3 Astra, and GPT-6 Pro, and Anthropic Claude Fable 5.1, Fable 5.2, and Opus 5.5.

All mathematical statements, proofs, algorithms, references, and final wording were reviewed and approved by the authors.
The authors assume responsibility for all content.

\newcommand{\etalchar}[1]{$^{#1}$}

\end{document}